\documentclass[a4paper,11pt]{article}
\usepackage{jcappub} 
\usepackage[export]{adjustbox} 
\usepackage[utf8]{inputenc}
\usepackage{color}

\usepackage{graphicx}
\usepackage{amsmath,amsfonts,amssymb}
\usepackage{acronym}
\usepackage{xspace}
\usepackage{multirow}
\usepackage{tabularx}
\usepackage{orcidlink}
\usepackage{ragged2e}
\usepackage{enumitem}
\usepackage{setspace}
\usepackage{caption}
\usepackage{subcaption}
\usepackage{booktabs}
\usepackage{comment}
\definecolor{zima_blue}{HTML}{1393C1}\definecolor{st_comment}{HTML}{00695C}
\definecolor{darkgreen}{HTML}{006400} 
\usepackage{listings}
\usepackage[ruled,vlined]{algorithm2e}

\SetCommentSty{mycommfont}
\usepackage{tikz}
\usetikzlibrary{shapes.geometric,decorations.pathmorphing,arrows.meta,positioning,calc}

\hypersetup{
     colorlinks   = true,
     citecolor    = violet,
     urlcolor     = violet,
     linkcolor    = violet}

\newcommand{\Mc}{\mathcal{M}}
\newcommand{\Mcz}{\mathcal{M}_{z}}
\newcommand{\hc}{h_{c}}
\newcommand{\Ogw}{\Omega_{\rm GW}}
\newcommand{\Tobs}{T_{\rm obs}}
\newcommand{\SNR}{\rho}
\newcommand{\dd}{\mathrm{d}}
\newcommand{\Msun}{M_{\odot}}
\newcommand{\sigO}{\sigma_{\Omega}}
\newcommand{\fllr}{f_{\rm LLR}}
\newcommand{\fguest}{f_{\rm GUEST}}
\newcommand{\DL}{D_{L}}
\newcommand{\chisqinst}{\chi^2_{\rm inst}}
\newcommand{\Senv}{\mathcal{S}}
\usepackage{orcidlink}
\usepackage{fontawesome5}
\definecolor{rossocorsa}{rgb}{0.83, 0.0, 0.0}

\makeatletter
\newif\if@firstauthor\@firstauthortrue
\renewcommand{\author}[2][]{%
  \if@firstauthor\@firstauthorfalse\else\auth@toks=\expandafter{\the\auth@toks, }\fi
  \if!#1!\auth@toks=\expandafter{\the\auth@toks\mbox{#2}}%
  \else\auth@toks=\expandafter{\the\auth@toks\mbox{#2$^{#1}$}}\fi}
\renewcommand{\affiliation}[2][]{%
  \affiltrue
  \affil@toks=\expandafter{\the\affil@toks{\small\itshape $^{#1}$ #2\par}}}
\def\@github{}
\newcommand{\github}[1]{\gdef\@github{#1}}
\def\@animalmails{}
\newcommand{\animalmail}[2]{%
  \ifx\@animalmails\@empty\else\g@addto@macro\@animalmails{\quad}\fi
  \g@addto@macro\@animalmails{\mbox{#1\,\href{mailto:#2}{\texttt{#2}}}}}
\renewcommand\maketitle{%
  \pagestyle{empty}\thispagestyle{titlepage}\setcounter{page}{0}%
  \noindent{\small\sc\@fpheader}\par
  \vspace*{0.6cm}%
  \begin{center}
    {\LARGE\bfseries\@title\par}
    \vspace{1.1cm}%
    {\normalsize\the\auth@toks\par}
    \vspace{7mm}%
    \the\affil@toks
    \ifx\@animalmails\@empty\else\vspace{2mm}{\small E-mail: \@animalmails\par}\fi
    \ifemailadd\vspace{2mm}{\small E-mail: \the\email@toks\par}\fi
  \end{center}
  \bigskip
  \centerline{\bfseries Abstract}
  \begin{quote}\noindent\ignorespaces\@abstract\end{quote}
  \ifx\@github\@empty\else
    \medskip\vspace*{5pt}\noindent{\bfseries GitHub:} \@github\par
  \fi
  \if!\@keywords!\else
    \medskip\vspace*{5pt}\noindent{\small\textbf{Keywords:} \@keywords\par}
  \fi
  \ifnotoc\else
    \newpage\beforetochook\hrule\tableofcontents\afterTocSpace\hrule
  \fi
  \setcounter{footnote}{0}%
  \pagestyle{myplain}\pagenumbering{arabic}%
}
\makeatother

\title{Wish You Were Heard: Supermassive Black-Hole Binaries Hidden by their Own Gravitational-Wave Background in Lunar and Satellite Laser Ranging}

\author[a,\,\text{\faCrow}]{Y. Gouttenoire\textsuperscript{\orcidlink{0000-0003-2225-6704}}}
\author[b,\,\text{\faCat}]{A.J. Iovino\textsuperscript{\orcidlink{0000-0002-8531-5962}}}
\author[c,\,\text{\faFish}]{S. Trifinopoulos\textsuperscript{\orcidlink{0000-0002-0492-1144}}}
\author[d,\,\text{\faDragon}]{M. Vanvlasselaer\textsuperscript{\orcidlink{0000-0002-8527-7011}}}

\animalmail{\faCrow}{yann.gouttenoire@iap.fr}
\animalmail{\faCat}{a.iovino@nyu.edu}
\animalmail{\faFish}{sokratis.trifinopoulos@northwestern.edu}
\animalmail{\faDragon}{miguel.vanvlasselaer@ub.edu}

\affiliation[a]{Institut d'Astrophysique de Paris (IAP), CNRS,
Sorbonne Universit\'e, FR-75014 Paris, France}
\affiliation[b]{Center for Astrophysics and Space Science (CASS),
New York University Abu Dhabi, PO Box 129188, Abu Dhabi, UAE}
\affiliation[c]{High Energy Physics Division, Argonne National Laboratory,
Argonne, IL 60439, USA}
\affiliation[d]{Departament de F\'isica Qu\`antica i Astrof\'isica and
Institut de Ci\`encies del Cosmos (ICC), Universitat de Barcelona,
Mart\'i i Franqu\`es 1, Barcelona, Spain}

\abstract{ 
Gravitational-wave observations offer unprecedented access to phenomena across the Universe, with pulsar timing arrays (PTAs) already constraining the population of merging supermassive black holes (SMBHs) at nano-Hertz frequencies. Lunar laser ranging (LLR) and satellite laser ranging (SLR), here benchmarked on the proposed GUEST mission, could probe the micro-Hertz gap between PTAs and LISA, testing the hypothesis that the PTA signal originates from a population of SMBH binaries. Using representative astrophysical population models informed by PTA observations, we investigate the detectability of individual SMBH binaries and their stochastic gravitational-wave background. We find that the GW background may be detectable under optimistic assumptions, namely white ranging noise and a known initial orbit, while individual binaries generally remain buried beneath the unresolved GW background produced by the same population.

\medskip 
\vspace*{5pt} \noindent \noindent{\bf GitHub:}  The code {\tt smbh-microhertz-forecast} for computing the gravitational wave signal from supermassive black hole
binaries in the microhertz window~\href{https://github.com/YannGou/smbh-microhertz-forecast}{\faGithub\;smbh-microhertz-forecast}.
}

\begin{document}
 \maketitle
\clearpage

\flushbottom

\section{Introduction}\label{sec:intro}
Gravitational-wave (GW) astronomy has opened a new observational window on the Universe. Pulsar timing arrays (PTAs) search for GWs of nano-Hertz frequency through the correlated delays they induce in the arrival times of radio pulses from millisecond pulsars~\cite{Sazhin:1978myk,Detweiler:1979wn,Hellings:1983fr,Taylor:2021yjx}. NANOGrav~\cite{NANOGrav:2023gor,NANOGrav:2023hde,NANOGrav:2023ctt}, EPTA with InPTA~\cite{EPTA:2023sfo,EPTA:2023akd,EPTA:2023fyk}, PPTA~\cite{Zic:2023gta,Reardon:2023zen,Reardon:2023gzh} and CPTA~\cite{Xu:2023wog} reported evidence of varying strength for the Hellings--Downs correlation~\cite{Hellings:1983fr} that a stochastic gravitational-wave background (SGWB) imprints across pulsar pairs, with GW background parameters consistent across arrays~\cite{InternationalPulsarTimingArray:2023mzf}. MeerKAT~\cite{Miles:2024rjc,Miles:2024seg} and InPTA~\cite{Tarafdar:2022toa,Rana:2025ano,Tahbildar:2026sqj} have since released their own data sets and searches. Combining the data of five arrays has increased the sensitivity, although its significance remains below five standard deviations~\cite{Yu:2025dor}. The forthcoming third IPTA data release will combine longer baselines and more pulsars to improve sensitivity to the GW background and to individual binaries~\cite{Shaifullah:2026xcq}.

The nature of the signal is yet unknown. While a cosmological explanation is not ruled out~\cite{NANOGrav:2023hvm,EPTA:2023xxk,Dandoy:2023jot,Figueroa:2023zhu,Ellis:2023oxs}, the leading astrophysical interpretation attributes this signal to the collective emission of inspiralling supermassive black-hole binaries (SMBHBs)~\cite{Rajagopal:1994zj,Jaffe:2002rt,Wyithe:2002ep,Sesana:2004sp,Sesana:2008mz,Sesana:2012ak,Ravi:2014nua,Kelley:2017lek} with masses~$\mathcal{O}(10^9)\,\Msun$, formed when galaxies merge~\cite{Begelman:1980vb} and driven to coalescence by stellar scattering, gas and GW emission~\cite{Quinlan:1996vp,Milosavljevic:2002bn,Sesana:2006xw,Kocsis:2010xa,Kelley:2016gse}. 

Population models fitted to the PTA data~\cite{NANOGrav:2023hfp,EPTA:2023xxk,Middleton:2015oda,Middleton:2020asl,Chen:2018znx,Ellis:2023dgf,Ellis:2023oxs,Bi:2023tib} or built from descriptions of galaxy evolution~\cite{Barausse:2012fy,Izquierdo-Villalba:2021prf,Casey-Clyde:2021xro,Sykes:2022rzh,Siwek:2020adv,Becsy:2022pnr,Chen:2025wel,Bonoli:2025qml} can account for the signal, but several require black holes more massive or more numerous than local observations suggest~\cite{Izquierdo-Villalba:2021prf,NANOGrav:2023hfp,Sato-Polito:2023gym,Sato-Polito:2024lew}. Whether this tension is real remains debated~\cite{Mingarelli:2026pur,Mingarelli:2025skf,Lapi:2025wxt}.
PTA data constrain the GW background amplitude more tightly than the underlying black-hole mass distribution. Populations compatible with the same nano-Hertz signal can nevertheless predict different micro-Hertz signals, motivating observations at higher frequencies to distinguish them. A second question is whether these observations can identify individual binaries in addition to their collective GW background, which would be a smoking-gun signature of this scenario.

In this paper we address these questions using lunar laser ranging (LLR)~\cite{Blas:2021mpc,Blas:2021mqw,Blas:2025lzc,Foster:2025nzf,Foster:2025csl,Blas:2026xws,Turyshev:2026qus} and satellite laser ranging (SLR), taking as benchmark the proposed experiment GUEST (Gravitational Universe Exploration with Satellite Tracking)~\cite{Blas:2026xol}. LLR measures the travel time of laser pulses reflected from the Moon. The observations now span more than half a century, reach millimetre precision in normal points, the averages of the photon returns collected during a short observing run~\cite{Murphy:2007ed,Murphy:2013qya,Battat:2023upl}, and have enabled a broad programme of gravity tests~\cite{Williams:2004qba,Williams:2012nc,Merkowitz:2010kka,Hofmann:2018myc,Biskupek:2020fem,Viswanathan:2017vob}. New reflectors are designed to improve the ranging precision further~\cite{Currie:2013pfa}. LLR probes micro-Hertz GWs through the tidal acceleration they exert across the Earth--Moon separation. The orbit responds resonantly at twice the lunar orbital frequency, $\fllr\simeq0.85\,\mu$Hz~\cite{Blas:2021mpc,Blas:2021mqw,Foster:2025nzf,Foster:2025csl,Blas:2026xws}. In a similar way a laser-ranged satellite on an eccentric geocentric orbit responds at a combination of harmonics of its orbital frequency, $8.19\,\mu$Hz for the pair of passive satellites proposed by GUEST~\cite{Blas:2026xol}. Our GUEST forecasts depend only on this orbit, its sampling, the ranging precision and the observation time (Table~\ref{tab:detectors}), so that they apply to any SLR mission with similar parameters.

In the $\mu$Hz band, the spectrum is shaped primarily by the mass distribution of merging binaries, since environmental coupling and eccentricity are not expected to dominate above about $0.1\,\mu$Hz~\cite{Chen:2016kax,Ellis:2023dgf,Raidal:2024odr}. A binary of masses $m_1$ and $m_2$ is characterised by its chirp mass $\Mc=(m_1m_2)^{3/5}/(m_1+m_2)^{1/5}$, which sets both the amplitude of its waves and the rate at which their frequency grows, and a detector measures the redshifted, or detector-frame, chirp mass $(1+z)\Mc$. A binary feeds the GW background only until it roughly reaches its innermost stable circular orbit (ISCO), which for an equal-mass binary of total mass $M_{\rm tot}=4^{3/5}\Mc$ falls at the observed frequency
\begin{equation}
f_{\rm ISCO}=\frac{c^3}{6\sqrt6\,\pi G M_{\rm tot}(1+z)}
\qquad\Longrightarrow\qquad
\Mc(1+z)\lesssim1.9\times10^{9}\,\Msun\left(\frac{f}{1\,\mu{\rm Hz}}\right)^{-1},
\label{eq:iscoceiling}
\end{equation}
so that only systems with a redshifted chirp mass below about $2\times10^{9}\,\Msun$ are still inspiralling at the lunar resonance, and below about $2\times10^{8}\,\Msun$ at the GUEST fundamental. Both experiments therefore sit at the ISCO of the heaviest binaries of the population, and the merger and ringdown of a still heavier binary fall on the lunar resonance itself (see Section~\ref{sec:horizon}).
Therefore, LLR and GUEST would offer a complementary test of the SMBHB populations compatible with the PTA signal\footnote{Observations in different GW bands can distinguish interpretations that are difficult to separate within a single band. For example, combining PTA observations with ground-based searches can help distinguish cosmological from astrophysical explanations of the nano-Hertz GW background~\cite{Ellis:2020ena,Vaskonen:2020lbd,Blasi:2020mfx,DeLuca:2020agl,Vagnozzi:2020gtf,Franciolini:2022tfm,Franciolini:2023pbf,Franciolini:2023wjm,Gouttenoire:2023bqy,Gouttenoire:2023ftk,Gouttenoire:2025jxe}.}.

Our forecasts use four SMBH models, including three fitted to the data from NANOGrav 15-year collaboration (NG15), to predict their stochastic GW backgrounds and individual-source GW signals. Our analysis compares ensemble GW backgrounds with realisations of a finite number of sources and evaluates individual inspiral and merger--ringdown signals against instrumental noise and unresolved-source confusion. We find that the stochastic GW background may be detectable under optimistic assumptions, while confusion noise reduces the prospects for resolving individual binaries, and both results follow from the resonant response of the orbit. The orbit responds mainly to waves that stay close to its resonant frequencies, within the frequency resolution of the observation, so that all the binaries crossing a resonance during the observation fall in the same resolution cell, and each of them changes the orbital period once and leaves the same kind of signal, a drift of the orbital phase that grows from its crossing onwards. The ranging data therefore measure mainly the summed drift of all these binaries, which makes their GW background detectable as soon as they are loud enough together, while a single binary is resolved only if it stands out against the ranging noise and against all the other binaries of its cell together, so that the GW background is always detected first (Section~\ref{sec:bands}).

The paper is organised as follows. Section~\ref{sec:response} describes the tidal response and the experimental assumptions for LLR and GUEST, and Section~\ref{sec:population} introduces the SMBH models and the micro-Hertz GW backgrounds they predict. Our original results are presented in Section~\ref{sec:detect_results}, which gives the forecasts for the stochastic GW background and compares them with LISA, and in Section~\ref{sec:resolve}, which estimates the number of resolvable individual binaries, discusses the confusion noise from the unresolved sources, and compares the number of sources per resolution cell with other frequency bands. Section~\ref{sec:summary} concludes with an outlook on new-physics searches. Appendices~\ref{sec:model_details}--\ref{sec:fisherformalism} give the population prescriptions and the response formalism.

\section{The gravitational wave detector based on binary laser ranging}
\label{sec:response}

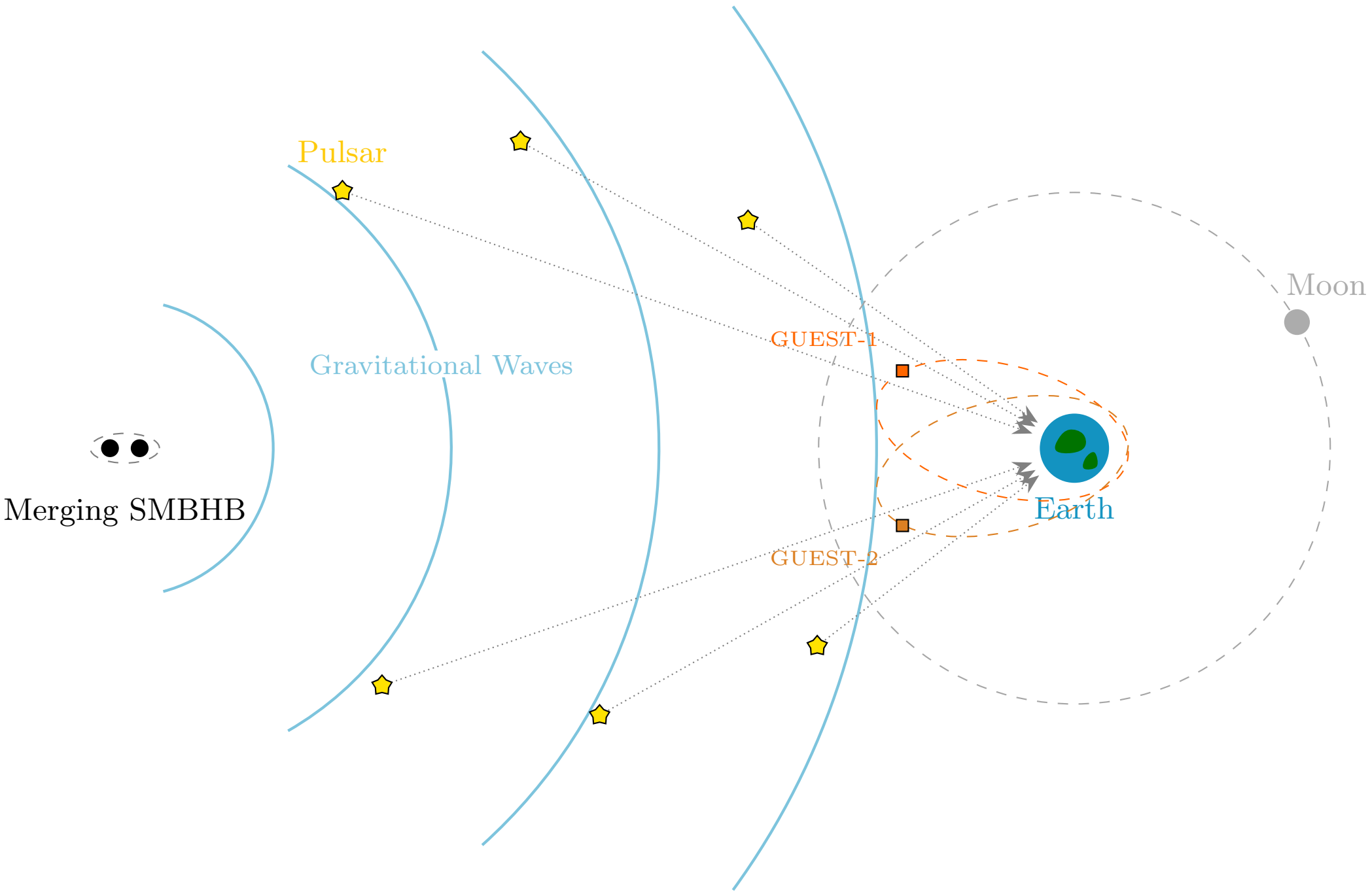
\begin{figure}[h!]
\centering
\begin{tikzpicture}[x=1cm,y=1cm]
\draw[dashed,gray] (2,3) ellipse (0.35 and 0.15);
\fill[black] (1.85,3) circle (0.09);
\fill[black] (2.15,3) circle (0.09);
\node[align=center,font=\footnotesize] at (2,2.35) {Merging SMBHB};

\foreach \r/\amax in {1.5/75,3.3/60,5.4/48,7.6/36}{
  \draw[zima_blue!55,thick] ($(2,3)+(-\amax:\r)$) arc (-\amax:\amax:\r);
}
\node[font=\scriptsize,fill=white,inner sep=1pt,text=zima_blue!55] at (5.2,3.85) {Gravitational Waves};

\foreach \i/\x/\y in {1/4.2/5.6,2/6.0/6.1,3/8.3/5.3,4/4.6/0.6,5/6.8/0.3,6/9.0/1.0}{
  \draw[densely dotted,-{Stealth[length=2mm]},gray,shorten >=0.45cm] (\x,\y) -- (11.6,3);
  \node[star,star points=5,draw=black,fill=yellow!85!orange,minimum size=6pt,inner sep=0pt] at (\x,\y) {};
}
\node[font=\footnotesize,text=yellow!60!orange] at (4.2,6.0) {Pulsar};

\fill[zima_blue] (11.6,3) circle (0.35);
\begin{scope}
  \clip (11.6,3) circle (0.35);
  \draw[green!45!black,fill=green!45!black] plot [smooth cycle,tension=0.7]
    coordinates {(11.45,3.10) (11.55,3.18) (11.68,3.14) (11.70,3.02) (11.58,2.96) (11.42,2.98)};
  \draw[green!45!black,fill=green!45!black] plot [smooth cycle,tension=0.7]
    coordinates {(11.72,2.90) (11.80,2.95) (11.82,2.82) (11.70,2.80)};
\end{scope}
\node[font=\footnotesize,text=zima_blue] at (11.6,2.4) {Earth};
\draw[dashed,gray!70,thin] (11.6,3) circle (2.5862);
\fill[gray!65] (13.85,4.275) circle (0.13);
\node[font=\footnotesize,text=gray!65] at (14.15,4.655) {Moon};
\begin{scope}[shift={(11.6,3)},rotate=-14]
  \draw[dashed,thin,orange!80!red] (-0.75,0) ellipse (1.30 and 0.66);
  \node[draw,fill=orange!80!red,minimum size=3.4pt,inner sep=0pt] at (-1.876,0.338) {};
\end{scope}
\begin{scope}[shift={(11.6,3)},rotate=14]
  \draw[dashed,thin,orange!45!brown] (-0.75,0) ellipse (1.30 and 0.66);
  \node[draw,fill=orange!45!brown,minimum size=3.4pt,inner sep=0pt] at (-1.876,-0.338) {};
\end{scope}
\node[font=\tiny,text=orange!80!red,anchor=south east] at (9.76,3.90) {GUEST-1};
\node[font=\tiny,text=orange!45!brown,anchor=north east] at (9.76,2.10) {GUEST-2};
\end{tikzpicture}
\caption{Sketch of the two signals sourced by the same SMBHB population, the nano-Hertz timing residuals of pulsars (dotted arrows) and the micro-Hertz perturbation of the Earth--Moon separation and of the two GUEST orbits, which share one eccentric shape and differ in orbital plane.}
\label{fig:cartoon}
\end{figure}

In what follows, \emph{binary laser ranging} denotes laser ranging to a body in a bound orbit (the Moon for LLR, an artificial satellite for GUEST), with the orbit itself serving as the detector. Precisely, binary laser ranging probes GWs through the perturbations they induce in the orbit of the Moon or of a satellite around the Earth. When the GW frequency matches a harmonic of the orbital frequency, these perturbations accumulate coherently over many revolutions, so that the range residuals, the differences between the measured ranges and those predicted by the orbit model, grow during the observation. We describe the tidal response and the experimental assumptions adopted for LLR and GUEST. Figure~\ref{fig:cartoon} sketches the two experiments together with the pulsar timing arrays that observe the same population.

\subsection{\texorpdfstring{The tidal response}{The tidal response}}
\label{sec:tidalresponse}

Binary laser ranging measures the round-trip light time between a station on Earth and a reflector on the Moon or on a satellite~\cite{Foster:2025nzf},
\begin{equation}
\Delta=\frac{2}{c}\,\frac{p}{1+e\cos\vartheta}+\Delta^{0},
\label{eq:lighttime}
\end{equation}
where $p$, $e$ and $\vartheta$ are the semilatus rectum, the eccentricity and the true anomaly of the orbit and $\Delta^{0}$ collects every additional contribution that is not orbital. In the long-wavelength limit a GW acts on the orbit through the tidal acceleration~\cite{Mashhoon:1981wn,Hui:2012yp,Blas:2021mpc}
\begin{equation}
a^i=\frac{1}{2}\,\ddot h_{ij}\,r^j,
\label{eq:tidal}
\end{equation}
with $r^j$ the separation vector and $h_{ij}$ the metric perturbation of the waves in the transverse-traceless gauge. Through the Gauss equations, Eq.~\eqref{eq:gauss}~\cite{Poisson_Will_2014}, this acceleration perturbs the osculating elements and hence the light time. The orbit's size and shape change through the radial, $\tfrac12 r\,\ddot h_{ij}\hat r^i\hat r^j$,  and azimuthal components, $\tfrac12 r\,\ddot h_{ij}\hat r^i\hat\theta^j$, with $\hat r$ and $\hat\theta$ the unit vectors of Eq.~\eqref{eq:triad}. With $\hat x$ along the pericentre, $\hat r=(\cos\vartheta,\sin\vartheta,0)$ and
\begin{align}
\ddot h_{ij}\hat r^i\hat r^j&=\tfrac12\big(\ddot h_{xx}+\ddot h_{yy}\big)+\tfrac12\big(\ddot h_{xx}-\ddot h_{yy}\big)\cos2\vartheta+\ddot h_{xy}\sin2\vartheta,
\nonumber\\
\ddot h_{ij}\hat r^i\hat\theta^j&=\ddot h_{xy}\cos2\vartheta-\tfrac12\big(\ddot h_{xx}-\ddot h_{yy}\big)\sin2\vartheta,
\label{eq:twotheta}
\end{align}
a pattern that repeats every half revolution. A wave of frequency $f$ therefore accumulates its effect when
\begin{equation}
f=n\,f_{\rm orb},
\label{eq:resonance}
\end{equation}
with $n=2$ for a near-circular orbit, where $\vartheta\simeq2\pi f_{\rm orb}t$, whereas on an eccentric orbit $\vartheta$ advances non-uniformly and $\cos2\vartheta$ contains every harmonic $n$~\cite{Blas:2021mpc,Foster:2025csl}.

\subsection{\texorpdfstring{The orbit and the Gauss equations}{The orbit and the Gauss equations}}
\label{sec:gauss}
\paragraph{Osculating elements.}
The orbit of the Moon, or of a satellite around the Earth, is described by six osculating elements, $\Upsilon^{\alpha}=(p,e,\iota,\Omega,\omega,\vartheta)$~\cite{Poisson_Will_2014}. The semilatus rectum $p$ and the eccentricity $e$ fix the size and the shape of the ellipse, with separation $r=p/D$ and $D\equiv1+e\cos\vartheta$, while the inclination $\iota$ and the longitude of the ascending node $\Omega$ (not to be confused with $\Ogw$) orient the orbital plane. The argument of pericentre $\omega$ then orients the ellipse within that plane, and the true anomaly $\vartheta$ gives the position of the orbiting body along the ellipse, measured from the pericentre. Without perturbations the first five elements stay frozen and only the true anomaly moves, at the rate
\begin{equation}
\dot\vartheta=\sqrt{\frac{GM}{p^{3}}}\,D^{2},
\qquad
P_{\rm orb}=2\pi\sqrt{\frac{p^{3}}{GM\left(1-e^{2}\right)^{3}}},
\label{eq:kepler}
\end{equation}
with $M$ the total mass of the Earth and the orbiting body, while the mean anomaly $\ell=2\pi t/P_{\rm orb}$ advances uniformly. Kepler's third law fixes the period through the semimajor axis $a=p/(1-e^2)$. We start the unperturbed orbit at pericentre, $\vartheta(0)=0$, and label its elements with a subscript $0$.

\paragraph{\texorpdfstring{GW tidal forcing.}{GW tidal forcing.}}
We read the tidal acceleration of Eq.~\eqref{eq:tidal} along the unit vectors of cylindrical coordinates centred on the Earth, with the $z$ axis perpendicular to the orbital plane, taken at the position of the orbiting body. With $\hat x$ along the pericentre they are
\begin{equation}
\hat r=(\cos\vartheta,\sin\vartheta,0),
\qquad
\hat\theta=(-\sin\vartheta,\cos\vartheta,0),
\qquad
\hat z=\hat r\times\hat\theta=(0,0,1).
\label{eq:triad}
\end{equation}
The radial direction $\hat r$ points from the Earth to the body. The azimuthal direction $\hat\theta$ is $\hat r$ turned by $90^\circ$ within the orbital plane, in the sense of the motion: the velocity of the body is $\dot r\,\hat r+r\dot\vartheta\,\hat\theta$, so that on a circular orbit, where $\dot r=0$, the body moves along $\hat\theta$. The out-of-plane direction $\hat z$ is perpendicular to the orbital plane and parallel to the angular momentum, $\vec r\times\dot{\vec r}=r^2\dot\vartheta\,\hat z$. With $(\mathcal{A}_r,\mathcal{A}_\theta,\mathcal{A}_z)=\tfrac12\,\ddot h_{ij}\,r^j\,(\hat r^i,\hat\theta^i,\hat z^i)$ the components of the acceleration along these three directions, the elements change according to the Gauss planetary equations~\cite{Poisson_Will_2014}
\begin{align}
\dot p&=2\sqrt{\frac{p^{3}}{GM}}\,\frac{\mathcal{A}_\theta}{D},
\qquad
\dot e=\sqrt{\frac{p}{GM}}\left[\sin\vartheta\,\mathcal{A}_r+\frac{2\cos\vartheta+e\left(1+\cos^{2}\vartheta\right)}{D}\,\mathcal{A}_\theta\right],
\nonumber\\
\dot\iota&=\sqrt{\frac{p}{GM}}\,\frac{\cos(\omega+\vartheta)}{D}\,\mathcal{A}_z,
\qquad
\dot\Omega=\sqrt{\frac{p}{GM}}\,\frac{\sin(\omega+\vartheta)}{D\,\sin\iota}\,\mathcal{A}_z,
\nonumber\\
\dot\omega&=\frac{1}{e}\sqrt{\frac{p}{GM}}\left[-\cos\vartheta\,\mathcal{A}_r+\frac{\left(2+e\cos\vartheta\right)\sin\vartheta}{D}\,\mathcal{A}_\theta\right]-\cot\iota\,\sqrt{\frac{p}{GM}}\,\frac{\sin(\omega+\vartheta)}{D}\,\mathcal{A}_z,
\nonumber\\
\dot \vartheta&=\sqrt{\frac{GM}{p^{3}}}\,D^{2}+\frac{1}{e}\sqrt{\frac{p}{GM}}\left[\cos\vartheta\,\mathcal{A}_r-\frac{\left(2+e\cos\vartheta\right)\sin\vartheta}{D}\,\mathcal{A}_\theta\right].
\label{eq:gauss}
\end{align}
The three components play distinct roles. Only the azimuthal push changes the angular momentum $\sqrt{GMp}$, hence the size and the period of the orbit. A radial push reshapes the ellipse through $e$, $\omega$ and $\vartheta$, and through $e$ it too changes the period. The out-of-plane push only tilts and twists the orbital plane, through $\iota$, $\Omega$ and $\omega$. The first five rates are proportional to the acceleration. The last one also contains the Keplerian rate of Eq.~\eqref{eq:kepler}, which depends on $p$, so a small change $\delta p$ changes the rate at which the true anomaly advances,
\begin{equation}
\delta\dot\vartheta=-\frac{3}{2}\,\frac{\delta p}{p}\,\sqrt{\frac{GM}{p^{3}}}\,D^{2}
\quad\Longrightarrow\quad
\delta\vartheta\simeq-3\pi\,\frac{\delta p}{p}\,\frac{t}{P_{\rm orb}}\quad(\delta p\ \text{constant},\ e\ll1).
\label{eq:clockdrift}
\end{equation}
The position error thus grows as $t$, and as $t^2$ at resonance where $\delta p\propto t$, Eq.~\eqref{eq:growthhierarchy}.

\subsection{\texorpdfstring{The two ranging experiments}{The two experiments}}
\label{sec:experiments}

\paragraph{\texorpdfstring{Lunar Laser Ranging.}{Lunar Laser Ranging.}}
Ranging to the Moon began in 1969 with the Apollo~11 array and has continued without interruption for almost six decades, using the five reflectors left by Apollo~11, 14 and 15 and by Lunokhod~1 and~2. The archive now holds more than $3\times10^{4}$ normal points~\cite{2022AGUFM.G25F0260P}, about half of them from Grasse~\cite{Murphy:2013qya}. Their precision has improved from a few decimetres to the millimetre level reached since 2006 by APOLLO at Apache Point~\cite{Murphy:2013qya,Battat:2023upl}.

For a GW search the limiting factor is not this precision but the model of the range from which the residuals are formed, which must follow effects spanning more than ten orders of magnitude~\cite{Murphy:2013qya}. The eccentricity of the orbit modulates the distance by $2.1\times10^{4}\,$km and the Sun by thousands of kilometres, the planets perturb it by up to a kilometre and the largest asteroids by millimetres, and the physical libration moves the reflectors by hundreds of metres. Tidal dissipation, the solar Shapiro delay, the atmosphere and the loading deformations of the Earth add effects from metres down to millimetres. In 2013 the best lunar model left residuals of about $2\,$cm, several times the APOLLO uncertainties~\cite{Murphy:2013qya}.

For our estimates we take the Earth--Moon orbit with $a\simeq3.85\times10^{5}\,$km, $e=0.054$ and a sidereal period of $27.32\,$d, and $260$ normal points per year at a one-way precision $d=3\,$mm, the yield and median uncertainty of APOLLO~\cite{Murphy:2013qya} adopted in Refs.~\cite{Foster:2025nzf,Foster:2025csl}. We identify $\Tobs$ with the span of the archive, which reaches $60\,$yr around 2029, and treat the archive as taken at the uniform precision $d$. This is optimistic for the early decimetre and centimetre data, while the number of normal points is about half that of the archive. Since $\sigO\propto d^{2}$, we also quote $d=1\,$mm, $1\,$cm and $10\,$cm.

\paragraph{\texorpdfstring{GUEST.}{GUEST.}}
The GUEST concept consists of two passive spheres on geocentric orbits with perigee and apogee heights of $6926$ and $86\,700\,$km~\cite{Blas:2026xol}, hence $e=0.75$ and, from Kepler's third law, a period of $33.9\,$h. The two satellites share this shape but differ in plane orientation (Table~\ref{tab:detectors}), which decorrelates their responses and widens the sky coverage~\cite{Blas:2026xol}. They are statistically equivalent for an isotropic GW background, and we forecast for one of them, which is conservative for the pair. We take $10$ ranging measurements per orbit over ten years at the reference precision $d=10\,$cm, the campaign of Ref.~\cite{Blas:2026xol}, and also $d=1\,$cm, which that reference regards as realistic. We place them at fixed orbital phases starting at perigee.
Table~\ref{tab:detectors} puts LLR and GUEST side by side.

\begin{table}[h!]
\centering
\small
\begin{tabular}{lcc}
\hline
 & LLR & GUEST \\
\hline
Orbit & $a\simeq3.85\times10^{5}\,$km & two satellites with the same shape: \\
 & & perigee $6926\,$km, apogee $86\,700\,$km \\
Orbital plane & $\iota=5.1^\circ$, $\Omega=125^\circ$ & $\iota=75^\circ$, $\Omega=0^\circ$ (GUEST-1) \\
 & & $\iota=50^\circ$, $\Omega=220^\circ$ (GUEST-2) \\
Eccentricity & $0.054$ & $0.75$ \\
Orbital period & $27.32\,$d (sidereal) & $33.9\,$h \\
Deepest response line & second harmonic & fundamental \\
Frequency of that line & $\fllr=$ $0.847\,\mu $Hz & $\fguest=$ $8.19\,\mu$Hz \\
Sampling & $260$ normal points per year & $10$ normal points per orbit, per satellite \\
Reference precision $d$ & $3\,$mm & $10\,$cm \\
$\Tobs$ of the $\sigO$ row  & $30\,$yr & $10\,$yr \\
$\sigO$ at the deepest line & $9.70\times10^{-13}$ & $1.31\times10^{-10}$ \\
\hline
\end{tabular}
\caption{The two detectors side by side, with the numbers of Eqs.~\eqref{eq:fllr} and~\eqref{eq:guest-period}. The GUEST orbits are those of Table~1 of Ref.~\cite{Blas:2026xol}, with perigee and apogee given as heights above the Earth's surface, from which Kepler's third law gives the period. The last row is the Fisher scale $\sigO$ of Eq.~\eqref{eq:fisheromega} at the deepest line, for the precision and observation time of the two rows above it. Unless stated otherwise, the LLR forecasts of Sections~\ref{sec:detect_results} and~\ref{sec:resolve} use $\Tobs=60\,$yr.}
\label{tab:detectors}
\end{table}

\paragraph{\texorpdfstring{Ranging noise and model error.}{Ranging noise and model error.}}
For both detectors, $d$ is the statistical uncertainty of a single normal point, or of a single ranging measurement for GUEST, which we treat as white Gaussian noise. Our forecasts thus assume that every effect above is modelled to better than $d$. A mismodelled effect would leave an error that is not white: a station offset is constant, a mismodelled tide is a line, and the tidal dissipation can even mimic the GW background~\cite{Foster:2025csl}. The parameters of these effects, from the initial orbit to the tides and rotation of the Moon and the station coordinates, are moreover fitted to the same data~\cite{Murphy:2013qya}, and the fit absorbs part of the signal.

GUEST has no lunar tides or rotation to model, but its spheres feel non-gravitational accelerations from the solar radiation pressure, the Earth albedo and the thermal re-radiation, which their small area-to-mass ratio is designed to suppress~\cite{Blas:2026xol}. Satellite geodesy handles such mismodelling by re-estimating the orbit on short arcs, and the conservative scenario of Ref.~\cite{Blas:2026xol} uses $7$-day arcs, which strongly suppress long-period signals, whereas our forecasts treat the whole observation as a single arc.

\paragraph{\texorpdfstring{The effective precision.}{The effective precision.}}
Our forecasts leave out three difficulties of a search on real data.
\begin{enumerate}
\item Model error: the residuals would be dominated by the mismodelled effects listed above, not by the precision of the normal points.
\item Signal absorption: fitting the parameters of these effects to the same data absorbs part of the signal. A change of the initial orbit can mimic a binary that crosses the resonance early in the observation, and the tidal dissipation leaves a drift of the same shape as the GW background~\cite{Foster:2025csl}.
\item Detection threshold: we declare a detection when the Fisher signal-to-noise ratio exceeds five, Eq.~\eqref{eq:psnr}, which assumes Gaussian statistics. At a resonance the GW background imprints only a few independent patterns on the residuals (Section~\ref{sec:confusion}), each with a random amplitude, so that its estimated power follows a skewed distribution and the same threshold gives a much larger false-alarm rate. A real search must calibrate it on simulations.
\end{enumerate}
We encapsulate all these uncertainties in the effective precision $d$ at a given observation time $\Tobs$, the white-noise level per normal point that would give the same sensitivity as the real analysis, possibly much larger than the precision of a single normal point. Since $\sigO\propto d^{2}$ at fixed $\Tobs$, a loss that multiplies $\sigO$ by a factor $F$ amounts to replacing $d$ by $\sqrt{F}\,d$. Hence we present our forecasts as functions of $d$.

Reaching a small effective precision on real data is left for future work. It requires modelling every effect above to the level of $d$ without absorbing the wave, which means fitting the lunar ephemeris jointly with the GW background rather than before it, fitting the noise of each station together with the signal, and calibrating the detection threshold on simulated data within a blind analysis of the archive. For GUEST, it requires models of the non-gravitational forces good enough to lengthen the arcs well beyond a week. A second resonator on another orbital plane, such as GUEST next to LLR, would also add independent patterns that no gain in lunar precision can supply.

\section{The SMBH binary population and its micro-Hertz GW background}
\label{sec:population}

The nano-Hertz GW background constrains the collective emission of SMBHBs, but astrophysical model uncertainties leave considerable freedom in their mass and redshift distributions. We explore this uncertainty using four SMBH models from the literature.

\subsection{Four SMBH models}
\label{sec:pop_summary}

\paragraph{\texorpdfstring{The merger rate.}{The merger rate.}}
In this paper, the population of SMBH binaries is modelled through the comoving merger-rate density per decade of source-frame chirp mass $\Mc$,
\begin{equation}
\dot n(\Mc,z;\theta)\equiv\frac{\dd^3N_{\rm mer}}{\dd V_c\,\dd t_r\,\dd\log_{10}\Mc},
\label{eq:rate-definition}
\end{equation}
with $\theta$ the parameters of an SMBH model and $t_r$ the time in the source frame. The corresponding rate of mergers seen by an observer is
\begin{equation}
\frac{\dd^2\dot N_{\rm obs}}{\dd z\,\dd\log_{10}\Mc}=\frac{1}{1+z}\,\dot n(\Mc,z;\theta)\,\frac{\dd V_c}{\dd z},
\label{eq:obsrate}
\end{equation}
where the comoving volume element and the luminosity distance $\DL$ are those of a flat $\Lambda$CDM cosmology with $H_0=70\,{\rm km\,s^{-1}Mpc^{-1}}$ and $\Omega_m=0.3$~\cite{Hogg:1999ad}, except for the analytical model, which is computed in the Planck 2018 cosmology (see Appendix~\ref{sec:app_analytical}). 

\paragraph{\texorpdfstring{The four models.}{The four models.}} To explore the dependence on population modelling, we therefore run four SMBH models with different physical content through an identical pipeline, summarised in Table~\ref{tab:landscape} and described in more detail in Appendix~\ref{sec:model_details}\footnote{These population prescriptions provide a representative, but non-exhaustive, set of benchmarks for our forecasts. The wider literature includes semi-analytic models of black-hole and galaxy co-evolution \cite{Barausse:2012fy,Barausse:2020mdt,Barausse:2023yrx}, the POMPOCO framework \cite{Toubiana:2024bil}, SHARK-based populations \cite{Curylo:2021pvf}, L-Galaxies-based populations \cite{Izquierdo-Villalba:2024bhc}, and populations derived from cosmological hydrodynamical simulations such as FABLE \cite{Buttigieg:2026xza}. Population-synthesis and signal-generation frameworks also include \texttt{holodeck} \cite{NANOGrav:2023hfp} and \texttt{fastropop} \cite{Cecchini:2026cru}.}:
\begin{itemize}
    \item \textbf{The agnostic model.} The most direct data-driven approach consists in considering a Schechter-like mass function~\cite{Schechter:1976iz} with power-law redshift evolution~\cite{Middleton:2015oda},
\begin{equation}
\dot n(\Mc,z;\theta)=\dot n_0\left(\frac{\Mc}{10^7\,\Msun}\right)^{-\alpha}\exp\!\left(-\frac{\Mc}{M_\star}\right)(1+z)^{\beta_z}\exp\!\left(-\frac{z}{z_0}\right),
\label{eq:rate}
\end{equation}
with the five parameters $\theta=(\log_{10}\dot n_0,\alpha,\log_{10}M_\star,\beta_z,z_0)$ fitted directly to the NG15 free spectrum, the independent posteriors of the timing-residual amplitude in each PTA frequency bin (Appendix~\ref{sec:ng15fit}). Nothing ties its high-mass end to galaxies or haloes, so that the data allow many light binaries, which makes it potentially the most optimistic model once extrapolated to micro-Hertz frequencies.
\item \textbf{The semi-empirical model.}
This model~\cite{Chen:2016kax,Chen:2018znx} builds the rate from the observed galaxy stellar-mass function, the fraction of galaxies in pairs and the time they take to merge~\cite{Conselice:2003,Lotz:2011,Rodriguez-Gomez:2015}, and assigns black-hole masses through a black-hole to bulge mass relation of the type measured in Refs.~\cite{Kormendy:2013dxa,McConnell:2012hz}, with bulge fractions fitted to Ref.~\cite{Bernardi:2012mm}, so that its high-mass cutoff is inherited from the galaxies. All its parameters are fitted to the NG15 data, seven of them with informative priors from galaxy observations.
\item \textbf{The analytical model.}
This model~\cite{Ellis:2023dgf,Raidal:2024odr,Raidal:2026ezm} anchors the rate in the abundance and merger rate of dark matter haloes, combining the linear power spectrum of Ref.~\cite{Eisenstein:1997ik} with a halo mass function and halo merger rate from the excursion-set formalism~\cite{Press:1973iz,Bond:1990iw,Lacey:1993fec,Sheth:1999mn,Sheth:1999su}, with a black-hole to halo mass relation~\cite{Reines:2015nyy,Girelli:2020goz} and with a single occupation amplitude.
\item \textbf{The astro-only model.}
The semi-empirical forward model~\cite{Chen:2018znx} evaluated on its astrophysical prior with no PTA likelihood, a prior-predictive check of what the data add. 
\end{itemize}

\begin{table}[t]
\centering
\renewcommand{\arraystretch}{1.25}
\begin{tabular}{@{}lp{6.4cm}cl@{}}
\toprule
SMBH model & Basis & Parameters & Reference \\
\midrule
Agnostic & Schechter-like merger rate fitted to the NG15 free spectrum & $5\,/\,8$ & \cite{Middleton:2015oda} \\
Semi-empirical & Galaxy stellar-mass function, pair fraction, merger time, $M_{\rm BH}$--$M_{\rm bulge}$ relation & $16\,/\,18$ & \cite{Chen:2018znx,Chen:2016kax} \\
Analytical & Halo mass function and merger rate, black-hole occupation & $1\,/\,4$ & \cite{Ellis:2023dgf,Raidal:2024odr,Raidal:2026ezm} \\
Astro-only & Semi-empirical model on its astrophysical prior, no PTA data & $16\,/\,18$ & \cite{Chen:2018znx} \\
\bottomrule
\end{tabular}
\caption{The four SMBH models. Parameter counts are for the circular/ecc$+$env variants.}
\label{tab:landscape}
\end{table}

Appendix~\ref{sec:model_details} gives the closed forms and the posterior medians of all the models.
Each SMBH model has a circular variant and an eccentric-plus-environment (ecc$+$env) variant, in which environmental hardening shortens the time a binary spends per logarithmic frequency interval and eccentricity redistributes its power among harmonics~\cite{Chen:2016kax,Ellis:2023dgf,Raidal:2024odr}. All four models use one two-parameter suppression of the residence time in a frequency bin,
\begin{equation}
\Senv(\Mc,z,f)=\frac{1}{1+\big[f_{\rm bend}(\Mc)/f_r\big]^{\kappa}},
\qquad
f_{\rm bend}(\Mc)=f_\star\left(\frac{\Mc}{10^9\Msun}\right)^{-2/5},
\qquad
f_r=(1+z)f,
\label{eq:Senv}
\end{equation}
together with a factor $E(f,\langle e_0\rangle)$ defined in Eq.~\eqref{eq:eharm}, used only in the agnostic and analytical models, that redistributes the power of eccentric binaries among harmonics~\cite{Peters:1963ux}. These corrections are described in Appendix~\ref{sec:eccenv}, where Figure~\ref{fig:circ_eccenv} shows the spectrum of every SMBH model in both variants. Counting both variants of the three fitted SMBH models and the astro-only prior gives the seven models of the forecasts below.

\paragraph{\texorpdfstring{The chirp-mass ceiling.}{The chirp-mass ceiling.}}
PTAs and LLR do not see the same binaries. At nano-Hertz frequencies every binary is still inspiralling, whereas at the lunar resonance only those lighter than about $2\times10^{9}\,\Msun$ in redshifted chirp mass are, the heavier ones having already merged, Eq.~\eqref{eq:iscoceiling}. Since each binary contributes to the GW background in proportion to $\Mc^{5/3}$, the same PTA amplitude can come from a few very heavy binaries, absent from the micro-Hertz band, or from many lighter ones, still present in it. Populations that fit the PTA data equally well can therefore predict very different micro-Hertz signals, depending on how many light binaries they contain.
\begin{figure}[t!]
\centering
\includegraphics[width=0.99\textwidth]{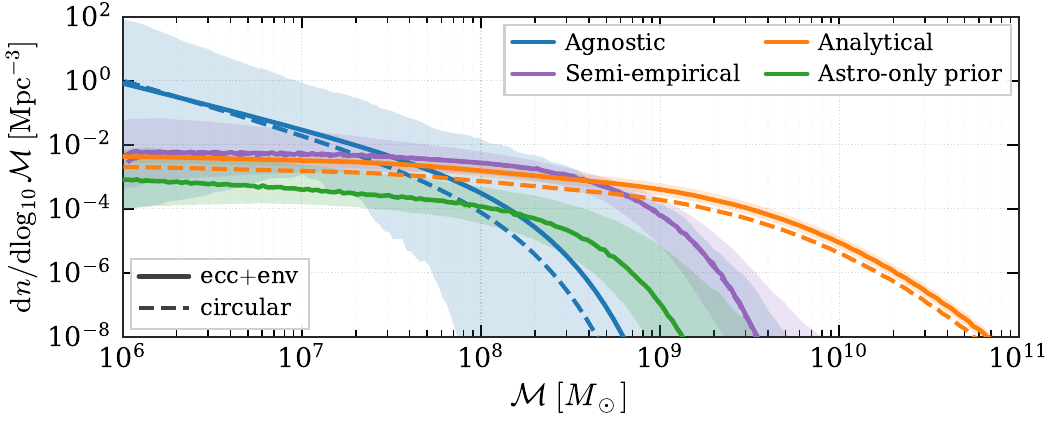}
\caption{Chirp-mass function over $0<z<1.5$ at the maximum-depth posterior draw of each model. Solid (dashed) lines are the ecc$+$env (circular) variants, and the bands the $1\sigma$ credible regions.}
\label{fig:cmf}
\end{figure}

Figure~\ref{fig:cmf} shows this mass distribution, as the number of mergers per comoving volume and per decade of chirp mass for $0<z<1.5$~\cite{EPTA:2023xxk}. The agnostic model has the most light binaries and few heavy ones, the semi-empirical model extends up to the ceiling, the analytical model extends far beyond it, and the astro-only prior has the fewest light binaries. Each parameter set allowed by the PTA data (by the prior, for the astro-only model) gives one curve, and Figure~\ref{fig:cmf} shows the most typical one. To find it, we take every pair of curves and look at the region of the plot between them. A curve with many other curves both above and below it lies inside many of these regions, while a curve above or below almost all the others lies inside few. We show the curve that lies inside the most regions, called the maximum-depth draw~\cite{LopezPintado:2009,Sun:2011}. This typical curve is not the one obtained by setting each parameter to its own median value. Because of degeneracies between the parameters, that combination can lie far from the bulk of the posterior and give an atypical curve (Appendix~\ref{sec:app_agnostic}). A few illustrative results nevertheless use these median parameters, but all the counts and detection probabilities average over random draws from the whole posterior.

\subsection{From the merger rate to the GW background}
\label{sec:sgwb_finitepop}

\paragraph{\texorpdfstring{The ensemble mean.}{The ensemble mean.}}
A circular binary of redshifted chirp mass $\Mcz=(1+z)\Mc$ at luminosity distance $\DL$, radiating at observed frequency $f$, has orientation-averaged squared strain
\begin{equation}
A^2(\Mc,z,f)\equiv\langle h^2\rangle=\frac{32}{5}\,\frac{(G\Mcz)^{10/3}}{c^8\DL^2}\,(\pi f)^{4/3},
\label{eq:ensembleamp}
\end{equation}
where the brackets represent an average over the orientation of the binary.
It spends a residence time
\begin{equation}
t_{\rm res}=\frac{f_r}{\dd f_r/\dd t_r}=\frac{5}{96\,\pi^{8/3}}\left(\frac{G\Mc}{c^3}\right)^{-5/3}f_r^{-8/3}
\label{eq:residence}
\end{equation}
per logarithmic interval of rest-frame frequency, so that the number of binaries present at any instant per unit redshift, decade of chirp mass and logarithmic frequency is $(\dd V_c/\dd z)\,\dot n\,t_{\rm res}$~\cite{Phinney:2001di,Sesana:2008mz}. Summing their strains, with the environmental suppression $\Senv$ of the residence time, Eq.~\eqref{eq:Senv}, and the factor $E$ that spreads the power of an eccentric binary over the harmonics of its orbital frequency, Eq.~\eqref{eq:eharm}, gives the ensemble-mean energy density, averaged over population realisations at fixed population parameters $\theta$
\begin{equation}
\big\langle\Ogw(f)\big\rangle_\theta=E\big(f,\langle e_0\rangle\big)\,\frac{2\pi^2f^2}{3H_0^2}\int_0^{5}\!\dd z\,\frac{\dd V_c}{\dd z}\int\!\dd\log_{10}\Mc\;\dot n(\Mc,z;\theta)\,t_{\rm res}\,A^2\,\Senv,
\label{eq:omega_master}
\end{equation}
with the chirp mass in the window $10^{6}\le\Mc/\Msun\le10^{11}$ for the agnostic and analytical models (the galaxy masses of Appendix~\ref{sec:app_semiemp} bound the other two), and the integrand set to zero above the ISCO frequency of Eq.~\eqref{eq:iscoceiling}, where the binaries have already merged. The ensemble mean of Eq.~\eqref{eq:omega_master} is an average over many universes, whereas a real universe contains a finite number of binaries. Equation~\eqref{eq:omega_master} reproduces the energy argument of Ref.~\cite{Phinney:2001di} in the circular limit $\Senv=E=1$. The integral stops at $z=5$, the depth used in the fits to the NG15 data of Appendix~\ref{sec:ng15fit}, so that this cut is part of the definition of each model, whose parameters are those that reproduce the NG15 spectrum with the binaries out to this depth.

\paragraph{\texorpdfstring{Realistic signal from a finite number of evolving binaries.}{A finite number of evolving binaries.}}
An observation of duration $\Tobs$ resolves frequency bins of width $\Delta f=1/\Tobs$. In a realised universe, whose binaries are a Poisson draw from the rate of Eq.~\eqref{eq:rate-definition} summed over chirp mass and redshift, the squared characteristic strain $\hc^2$ of the GW background in each bin is the sum over the binaries that pass through it during the observation,
\begin{equation}
\hc^2(f_k)=\sum_{i\in k} A_i^2(f_k)\,\frac{f_k}{\Delta f}\,w_i,
\qquad
\Ogw(f_k)=\frac{2\pi^2}{3H_0^2}f_k^2\hc^2(f_k),
\label{eq:driftrealiser}
\end{equation}
where bin $k$ covers the observed frequencies $[k\Delta f,(k+1)\Delta f)$, $f_k$ is its frequency and $i\in k$ runs over the binaries that pass through it during the observation. The factor $f_k/\Delta f=f_k\Tobs$ is the number of cycles in the whole observation and $w_i$ is the fraction of the observation time that binary $i$ spends in the bin, so that $(f_k/\Delta f)\,w_i$ counts the cycles it completes there.

\begin{figure}[t!]
\centering
\includegraphics[width=0.495\textwidth]{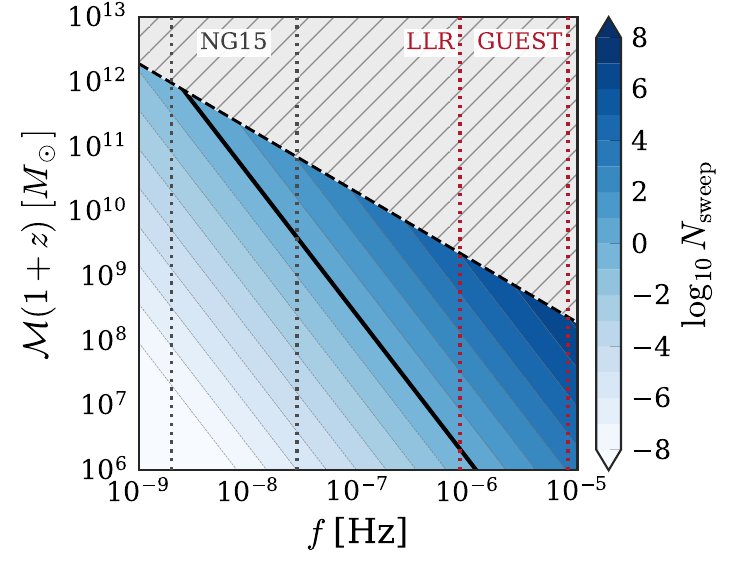}
\includegraphics[width=0.495\textwidth]{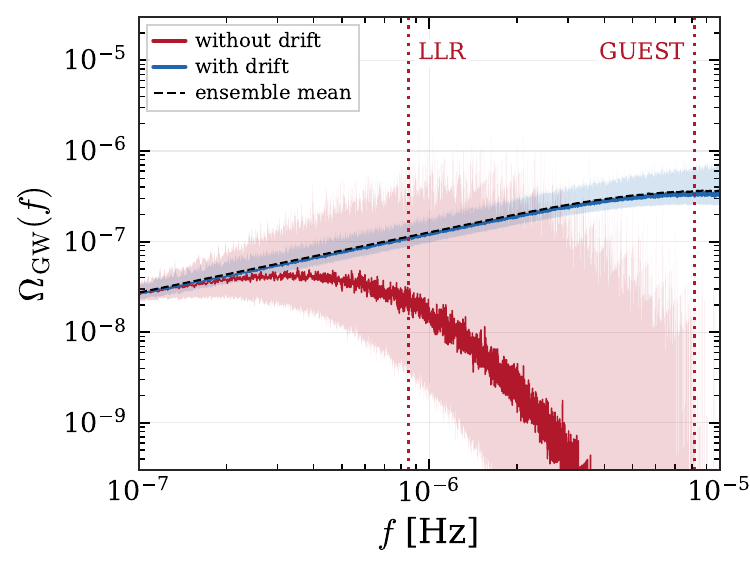}
\caption{Binary frequency drift over $\Tobs=30\,$yr. \textbf{Left panel}: the number of bins $N_{\rm sweep}=\dot f\,\Tobs^2$ crossed at the current rate, as a function of observed frequency and redshifted chirp mass. The black line marks $N_{\rm sweep}=1$ and the hatched region lies beyond the ISCO. Dotted lines mark the LLR resonance, GUEST orbital frequency and NG15 band. \textbf{Right panel}: spectra of $120$ universes at the agnostic model's posterior-median parameters, with binaries confined to their initial bins (red) or weighted by their residence times, Eq.~\eqref{eq:bsweight} (blue). Solid curves show per-frequency medians, bands contain $90\%$ of the universes, and the black dashed curve is the ensemble mean.}
\label{fig:nsweep}
\end{figure}

In the PTA band every binary stays in its bin, so that $w_i=1$, since at $10\,$nHz, over $15$ years of data, even a binary of $10^{10}\,\Msun$ drifts by only a few $10^{-2}$ of a bin. At micro-Hertz frequencies this is no longer true, because the frequency derivative grows steeply with both frequency and mass, and at its current rate a binary would cross $N_{\rm sweep}$ bins during the observation, with
\begin{equation}
N_{\rm sweep}=\dot f\,\Tobs^{2},
\qquad \textrm{with} \qquad
\dot f=\frac{96}{5}\,\pi^{8/3}\left(\frac{G\Mcz}{c^{3}}\right)^{5/3}f^{11/3}.
\label{eq:nsweep}
\end{equation}
 At the lunar resonance, over $30$ years, this number is about $10$ for $\Mcz=10^{7}\,\Msun$, several $10^{2}$ for $10^{8}\,\Msun$ and of order $10^{4}$ for $10^{9}\,\Msun$, as the left panel of Figure~\ref{fig:nsweep} shows over the whole plane of frequency and chirp mass. This number measures how fast the frequency drifts at a given point of the track, and for the two heavier masses it is not the number of bins that the binary actually crosses, since its frequency derivative keeps growing and from the lunar resonance a binary of $10^{8}\,\Msun$ reaches merger in about $15$ years and one of $10^{9}\,\Msun$ in a few months.

What enters the realised spectrum is the time $\Delta f/\dot f$ that a binary spends in each bin, which depends only on the local frequency derivative. Following Ref.~\cite{Bonetti:2020jku}, each binary therefore contributes to every bin it crosses in proportion to the time it spends there, with the weight
\begin{equation}
w=\min\!\left(1,\frac{1}{N_{\rm sweep}}\right)=\min\!\left(1,\frac{\Delta f/\dot f}{\Tobs}\right),
\label{eq:bsweight}
\end{equation}
and deposits $A_i^2f\min(\Tobs,\Delta f/\dot f_i)$ in each of them, so that its power is spread over all the bins of its track. The weight equals one below the black line of the left panel of Figure~\ref{fig:nsweep}, where $N_{\rm sweep}<1$, and is smaller than one above it.

The weight also reduces the scatter of each bin. A bin that holds $N_{\rm bin}$ binaries at any instant is crossed by $N_{\rm cross}\equiv N_{\rm bin}/w$ of them during the observation, each depositing $w$ times less. For a Poisson population of binaries with equal deposits,
\begin{equation}
\big\langle\hc^2\big\rangle=\frac{N_{\rm bin}}{w}\,(wa)=N_{\rm bin}a,\qquad
{\rm Var}\big[\hc^2\big]=\frac{N_{\rm bin}}{w}\,(wa)^{2}=w\,N_{\rm bin}a^{2},\qquad
\frac{\sqrt{{\rm Var}\big[\hc^2\big]}}{\big\langle\hc^2\big\rangle}=\sqrt{\frac{w}{N_{\rm bin}}},
\label{eq:driftvariance}
\end{equation}
with $a=A^{2}f/\Delta f$ the deposit of one binary without the weight. The mean is unchanged, but the relative scatter falls by $w^{1/2}$, because a few large deposits are replaced by many small ones.

Equation~\eqref{eq:driftvariance} assumes equal deposits, whereas in a real population rare nearby binaries are far louder than the rest, so that it only shows the trend, which Section~\ref{sec:fitted} quantifies.

The right panel of Figure~\ref{fig:nsweep} shows the effect of the weight for the agnostic model. Without the weight (red), each of the few heavy binaries emitting near the lunar resonance, $\fllr\simeq0.85\,\mu$Hz, or near the GUEST line, $\fguest\simeq8.2\,\mu$Hz (dotted lines marked LLR and GUEST, Table~\ref{tab:detectors}), puts all its power into one bin, so that the scatter across universes exceeds the mean and, above a few $10^{-1}\,\mu$Hz, the median lies well below it. With the weight (blue), each bin collects small contributions from many binaries and the median follows the mean.

\section{Detecting the stochastic GW background}
\label{sec:detect_results}

We now combine the SMBH models with the detector sensitivities to assess the prospects for observing the stochastic GW background. Populations compatible with the same nano-Hertz signal can yield different micro-Hertz spectra, while fluctuations between realised universes can shift the signal away from its ensemble mean. We include both sources of uncertainty in forecasting detection probabilities as a function of observation time and ranging precision.

\subsection{\texorpdfstring{Sensitivity to a stochastic GW background}{Sensitivity to a stochastic GW background}}
\label{sec:sigomega}

\paragraph{The Fisher information.}
We quantify how well the data constrain the parameters $\xi_i$ of a GW signal with the Fisher information matrix $I_{ij}$. Near its peak, the log-likelihood $\ln\mathcal{L}(\xi)$, the logarithm of the probability of the data given $\xi$, is a parabola whose curvature, averaged over noise realisations, is $I_{ij}$,
\begin{equation}
\ln\mathcal{L}(\xi)\simeq\ln\mathcal{L}(\hat\xi)-\frac12\sum_{ij}I_{ij}\,\delta\xi_i\,\delta\xi_j,
\qquad
\sigma_{\xi_i}=\sqrt{\big[I^{-1}\big]_{ii}},
\label{eq:cramerrao}
\end{equation}
with $\delta\xi=\xi-\hat\xi$. For Gaussian noise $-2\ln\mathcal{L}$ is the familiar $\chi^2$, so $I_{ij}$ is half its curvature and $\sigma_{\xi_i}$ is the usual error bar at which $\chi^2$ rises by one. A sharper peak means a smaller error bar. The Cram\'er--Rao bound~\cite{Vallisneri:2007ev} states that no analysis whose estimate is correct on average can do better than $\sigma_{\xi_i}$. A simple best fit, the maximum of $\mathcal{L}$, achieves this error bar when the signal is strong compared with the noise, since the parabola of Eq.~\eqref{eq:cramerrao} is then accurate. For weaker signals the true error bar can be larger, so that $\sigma_{\xi_i}$ is an optimistic forecast. For Gaussian data with mean $\mu(\xi)$ and covariance $\Sigma(\xi)$, the Fisher matrix splits into two terms~\cite{Foster:2025csl},
\begin{equation}
I_{ij}=\underbrace{\frac{\partial\mu^\top}{\partial\xi_i}\,\Sigma^{-1}\,\frac{\partial\mu}{\partial\xi_j}}_{\text{deterministic signals}}+\underbrace{\frac12\operatorname{Tr}\!\left[\Sigma^{-1}\frac{\partial\Sigma}{\partial\xi_i}\,\Sigma^{-1}\frac{\partial\Sigma}{\partial\xi_j}\right] }_{\text{stochastic signals}},
\label{eq:fishermaster}
\end{equation}
where the $\xi_i$ are distinct from the population parameters $\theta$. The two types of signals considered in this paper excite different terms. An individual binary is a deterministic waveform that shifts the mean of the residuals, which the first term measures. An isotropic GW background has zero mean and only correlates the residuals at different epochs, which the second term measures.

\paragraph{The Fisher scale of a line.}
In this section, we focus on the stochastic contribution. For a narrow line of energy density $\Ogw$ centred on the frequency $\nu$, read by ranging with white errors of two-way light time $\sigma_{\rm TT}=2d/c$, where $d$ is the one-way precision, the covariance of the residuals is~\cite{Foster:2025nzf,Foster:2025csl}
\begin{equation}
\Sigma(\Ogw)=\sigma_{\rm TT}^{2}\,\mathbf{1}+\frac{24\pi^{2}}{5}\,\nu^{2}H_0^{2}\,\Ogw\,\Sigma_{\rm sig}(\nu;\Tobs),
\label{eq:sigma_of_omega}
\end{equation}
with $\mathbf{1}$ the identity in the matrix space of epochs and $\Sigma_{\rm sig}$ the correlation between ranging epochs induced by a line at $\nu$ of unit power in $\ddot h_{ij}$ (see Appendix~\ref{sec:fisherformalism}). The prefactor in front of $\Sigma_{\rm sig}$ is the power in $\ddot h_{ij}$ that a line of energy density $\Ogw$ carries, Eq.~\eqref{eq:linepower}. With $\Ogw$ the only parameter, Eq.~\eqref{eq:fishermaster} reduces to $I_{\Ogw\Ogw}$, which combines two pieces. The derivative $\partial_{\Ogw}\Sigma$ is $\Sigma_{\rm sig}$ times this power per unit $\Ogw$. The inverse covariance is taken at $\Ogw=0$, the weak-signal limit, where only the noise remains and $\Sigma^{-1}=\mathbf{1}/\sigma_{\rm TT}^{2}$. Together they give the Fisher scale of a line at $\nu$,
\begin{equation}
\sigO^{-2}(\nu;\Tobs)\equiv I_{\Ogw\Ogw}=\tfrac{1}{2}\operatorname{Tr}\big[\big(\Sigma^{-1}\partial_{\Ogw}\Sigma\big)^{2}\big]_{\Ogw=0}=\frac{1}{2}\left[\frac{24\pi^{2}}{5}\,\frac{\nu^{2}H_0^{2}}{\sigma_{\rm TT}^{2}}\right]^{2}\operatorname{Tr}\big[\Sigma_{\rm sig}^{2}\big].
\label{eq:fisheromega}
\end{equation}
Equation~\eqref{eq:fisheromega} is the Fisher information at $\Ogw=0$, so that by the Cram\'er--Rao bound $\sigO$ is the smallest one-sigma uncertainty on the energy density of a narrow line at $\nu$ that the data allow when no signal is present. Two properties carry into all the forecasts,
\begin{equation}
\sigO\propto d^{2},
\qquad
\sigO\propto\Tobs^{-5}\ \ \text{on resonance}.
\label{eq:sigmascalings}
\end{equation}
The second relation arises because $\delta p\propto t$ at resonance, Eq.~\eqref{eq:growthhierarchy}, so that the phase error of Eq.~\eqref{eq:clockdrift} grows as $t^2$ and the correlation between two epochs, $[\Sigma_{\rm sig}]_{nn'}$, as $(t_nt_{n'})^2$ without saturating~\cite{Foster:2025csl}. Since the number of normal points $N_{\rm NP}$ grows as $\Tobs$ as well,
\begin{equation}
\operatorname{Tr}\!\left[\Sigma_{\rm sig}^{2}\right]=\sum_{n,n'}\left[\Sigma_{\rm sig}\right]_{nn'}^{2}\propto\left(\sum_{n}t_{n}^{4}\right)^{2}\propto\left(N_{\rm NP}\,\Tobs^{4}\right)^{2}\propto\Tobs^{10},
\label{eq:tracescaling}
\end{equation}
so that $\sigO\propto\Tobs^{-5}$, a scaling that we recover in our numerical evaluation of the sensitivities between $5$ and $60\,$yr. 
We can now examine the on-resonance sensitivity of the LLR and GUEST detectors. 
The LLR response peaks at twice the orbital frequency
\begin{equation}
\fllr=\frac{2}{P_{\rm orb}}\simeq8.47\times10^{-7}\,{\rm Hz},
\qquad
\sigO^{\rm LLR}(\fllr)\simeq9.70\times10^{-13}\left(\frac{\Tobs}{30\,{\rm yr}}\right)^{-5}\left(\frac{d}{3\,{\rm mm}}\right)^{2},
\label{eq:fllr}
\end{equation}
with weaker lines at the first and third harmonics of the orbital frequency, suppressed by the lunar eccentricity.
For GUEST, the orbital period is $33.9\,$h and the orbital frequency
\begin{equation}
\fguest=1/P_{\rm orb}^{\rm GUEST}\simeq8.19\,\mu{\rm Hz},
\qquad
\sigO^{\rm GUEST}(\fguest)=1.31\times10^{-10}\left(\frac{\Tobs}{10\,{\rm yr}}\right)^{-5}\left(\frac{d}{10\,{\rm cm}}\right)^{2},
\label{eq:guest-period}
\end{equation}
and at this eccentricity the response populates a combination of harmonics whose deepest line is the fundamental.

\paragraph{LLR versus GUEST.}\label{sec:llr_vs_guest}
At equal observation time and precision, Eqs.~\eqref{eq:fllr} and~\eqref{eq:guest-period} make the GUEST line about $2\times10^{3}$ times deeper than the lunar one, for three reasons. GUEST takes $10$ ranging measurements per $33.9\,$h orbit, about $2600$ per year, against $260$ for LLR (Table~\ref{tab:detectors}), and since the stochastic term of Eq.~\eqref{eq:fishermaster} sums over pairs of measurements, $\sigO\propto1/N_{\rm NP}$ at fixed $\Tobs$, a factor of $10$. Its line lies ten times higher in frequency, and at fixed $\Ogw$ the tidal forcing $\ddot h\propto f\,\Ogw^{1/2}$ grows with frequency, which the $\nu^2$ prefactor of Eq.~\eqref{eq:fisheromega} turns into most of the remaining factor. Its smaller but more eccentric orbit changes the result by a factor of order unity.

The lunar archive compensates through its length: since $\sigO\propto\Tobs^{-5}$, sixty years are worth $(60/10)^{5}\simeq8\times10^{3}$ more than ten, and with this benchmark LLR needs a coarser precision than GUEST in every model (Table~\ref{tab:results}). The benchmark is optimistic, however. It treats the whole archive since 1969 as if taken at a single effective precision $d$, whereas the early decades reached only decimetres to centimetres and millimetre-level ranging began in 2006 (Section~\ref{sec:experiments}). Since the needed precision scales approximately as $\Tobs^{2}$, Eq.~\eqref{eq:time-precision-scaling}, GUEST over $10$ years would need the coarser precision once the effective lunar baseline falls below about $50$ years for the agnostic model and $25$ to $30$ years for the others. If LLR is restricted to its millimetre-level era, about two decades, it is therefore GUEST over $10$ years that needs the coarser precision, in every model.

\begin{figure}[h!]
\centering
\includegraphics[width=0.85\textwidth]{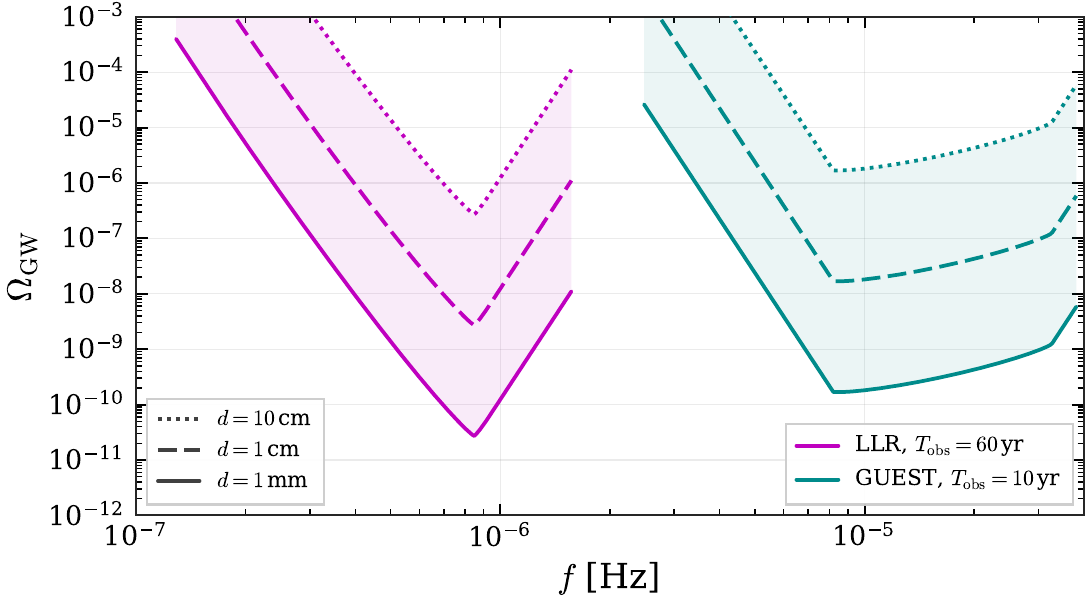}
\caption{Power-law-integrated curves for LLR over $60\,$yr and one GUEST satellite over $10\,$yr, at the three indicated ranging precisions. The curves use the broadband statistic of Eq.~\eqref{eq:stochsnr-diag} with threshold $\SNR=5$ and the construction of Ref.~\cite{Thrane:2013oya}.}
\label{fig:sensitivity}
\end{figure}

\paragraph{\texorpdfstring{Signal-to-noise ratio, observation time and precision dependence.}{Observation time and precision.}}
The roles of the observation time $\Tobs$ and of the one-way precision $d$ are best seen in the statistic itself. The observation divides the band into bins of width $1/\Tobs$, each of which acts as a line of strength $\Ogw(\nu)/(\nu\Tobs)$ in logarithmic frequency, and adding the bins in quadrature gives the broadband signal-to-noise ratio of a realised GW background~\cite{Foster:2025csl},
\begin{equation}
\SNR^2(\theta,\mathcal{R};\Tobs)=\int\frac{\left[\Ogw(\nu;\theta,\mathcal{R})\right]^2}{\nu\,\Tobs\,\left[\sigO(\nu;\Tobs)\right]^2}\,\dd\ln\nu,
\label{eq:stochsnr-diag}
\end{equation}
with $\theta$ the population parameters and $\mathcal{R}$ one realisation of the Universe\footnote{It coincides with the single-detector broadband expression $\SNR^2=\Tobs\int\dd f\,(\Ogw/\Omega_{\rm n})^2$ of Ref.~\cite{Thrane:2013oya} once the noise is identified with $\Omega_{\rm n}=\nu\Tobs\,\sigO$, and it neglects the off-diagonal Fisher terms between bins. The cross-correlation of two detectors carries an extra factor of $2$~\cite{Allen:1997ad,Thrane:2013oya,Romano:2016dpx}.}. 

We can now study the dependence of $\rho$ on the observation time and $d$. As explained above, on resonance $\sigO^{-2}$ grows as $\Tobs^{10}$. The bin width costs one power of $\Tobs$ and the width of the line another, so that
\begin{equation}
\SNR(\Tobs,d)=\SNR(T_{\rm ref},d_{\rm ref})\left(\frac{\Tobs}{T_{\rm ref}}\right)^{4}\left(\frac{d_{\rm ref}}{d}\right)^{2},
\label{eq:snr-d-scaling}
\end{equation}
for a fixed realised spectrum. Consequently, for a given realised spectrum $\SNR$ depends on $\Tobs$ and $d$ only through $\Tobs^4/d^2$, any detection probability built on it is a function of the single variable
\begin{equation}
x\equiv\frac{\Tobs^2}{d},
\qquad
P(\SNR>5\,|\,\Tobs,d)=\mathcal{P}\big(x\big),
\label{eq:degeneracy}
\end{equation}
so that a probability reached after $T_{\rm ref}$ at precision $d_{\rm ref}$ is reached at any other $(\Tobs,d)$ with
\begin{equation}
\frac{\Tobs^{2}}{d}=\frac{T_{\rm ref}^{2}}{d_{\rm ref}},
\qquad\textrm{that is}\qquad
\Tobs=T_{\rm ref}\left(\frac{d}{d_{\rm ref}}\right)^{1/2}.
\label{eq:time-precision-scaling}
\end{equation}
The dependence on $d$ is exact, because at fixed $\Tobs$ the precision only rescales the noise of every universe by the same factor. The dependence on $\Tobs$ holds only approximately, because a longer observation refines the frequency grid, lowers the weight of Eq.~\eqref{eq:bsweight} and lets more binaries enter the band or reach merger, so that the realised spectrum of each universe is itself a function of $\Tobs$. We test Eq.~\eqref{eq:degeneracy} on the realised universes in Section~\ref{sec:snr_pdet}.

Figure~\ref{fig:sensitivity} compares the sensitivity of the two experiments to a stochastic GW background through the power-law-integrated curves~\cite{Thrane:2013oya} at which the broadband statistic of Eq.~\eqref{eq:stochsnr-diag} reaches $\SNR=5$, for LLR over $60$ years and GUEST over $10$ years, at one-way precisions between $1\,$mm and $10\,$cm, which shift each curve as $d^2$. Each curve is the envelope of all the power-law spectra that reach $\SNR=5$, so that any power law touching it is detectable. The resonance makes each curve deepest at the strongest line of its orbit, $2f_{\rm orb}$ for the near-circular lunar orbit and $f_{\rm orb}$ for the eccentric GUEST orbit (Table~\ref{tab:detectors}).

\begin{figure}[h!]
\centering
\includegraphics[width=\textwidth]{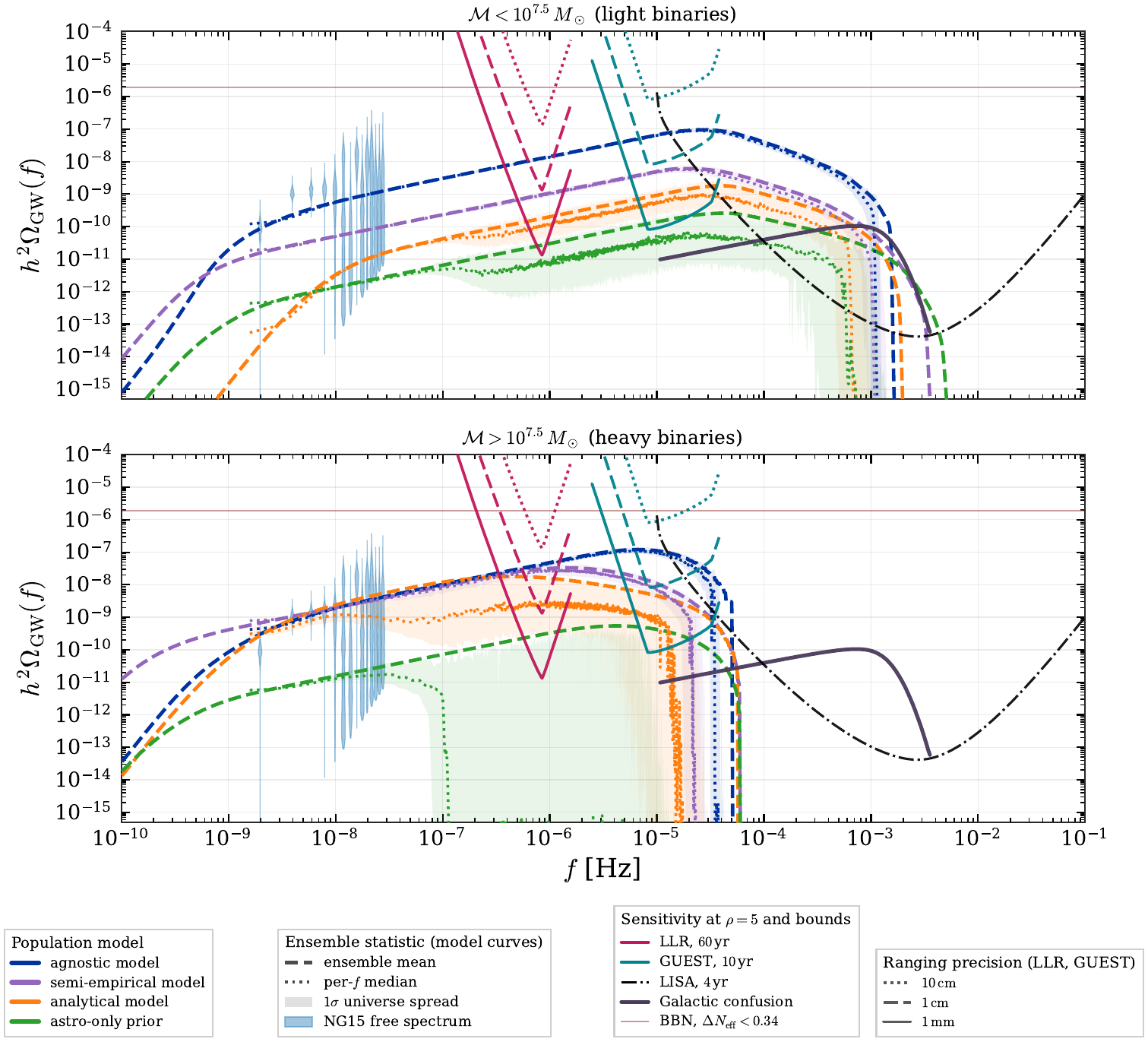}
\caption{GW background of the binaries lighter (top) and heavier (bottom) than $\Mc=10^{7.5}\,\Msun$, at the posterior-median parameters of each SMBH model, with the ensemble mean (dashed), the per-frequency median (dotted) and the $1\sigma$ spread (band) of $60$ universes realised over $30\,$yr. The realisations use bins of width $\Delta f=(30\,{\rm yr})^{-1}$ and start at the first nonzero Fourier bin, while the deterministic ensemble mean is shown over the full frequency range. The violins are the NG15 free spectrum. The other curves are the power-law-integrated curves at $\SNR=5$ for LLR over $60\,$yr and GUEST over $10\,$yr at $d=1\,$mm, $1\,$cm and $10\,$cm (solid, dashed and dotted) and for LISA over $4\,$yr (dash-dotted)~\cite{Schmitz:2020syl,Babak:2021mhe}, the Galactic white-dwarf foreground (solid dark purple line)~\cite{Robson:2018ifk} and the BBN bound $\Delta N_{\rm eff}<0.34$ (horizontal grey line). The vertical axis shows $h^2\Ogw$, whereas the text and Figure~\ref{fig:sensitivity} quote $\Ogw$.}
\label{fig:two_medians}
\end{figure}

\subsection{The GW background at micro-Hertz frequencies}
\label{sec:fitted}
\paragraph{\texorpdfstring{The micro-Hertz spectra.}{The micro-Hertz spectra.}}

We now forecast the sensitivity to the four SMBH models.
Figure~\ref{fig:two_medians} shows the predictions of the four SMBH models at micro-Hertz frequencies, split into the GW background of the binaries lighter (top) and heavier (bottom) than $\Mc=10^{7.5}\,\Msun$. The figure also shows the power-law-integrated curves~\cite{Thrane:2013oya} at which the broadband statistic introduced above in Eq.~\eqref{eq:stochsnr-diag} reaches $5$, for LLR over $60$ years and for GUEST and LISA over their reference times of $10$ and $4$ years, and spectra realised with the drift weight of Eq.~\eqref{eq:bsweight}. In the nano-Hertz band the three fitted SMBH models pass through the NG15 free spectrum by construction and the astro-only prior lies below it. There, and still at the lunar resonance, the heavy binaries produce most of the GW background in the agnostic model and nearly all of it in the other three. Moving up in frequency the SMBH models fan out, because the heavy binaries are progressively removed by the ISCO filter of Eq.~\eqref{eq:iscoceiling}, at a pace that depends on how each model distributes them in mass. Above about $60\,\mu$Hz, in the LISA band, Eq.~\eqref{eq:iscoceiling} leaves only the lighter binaries still inspiralling.

\begin{figure}[t!]
\centering
\includegraphics[width=.9\textwidth]{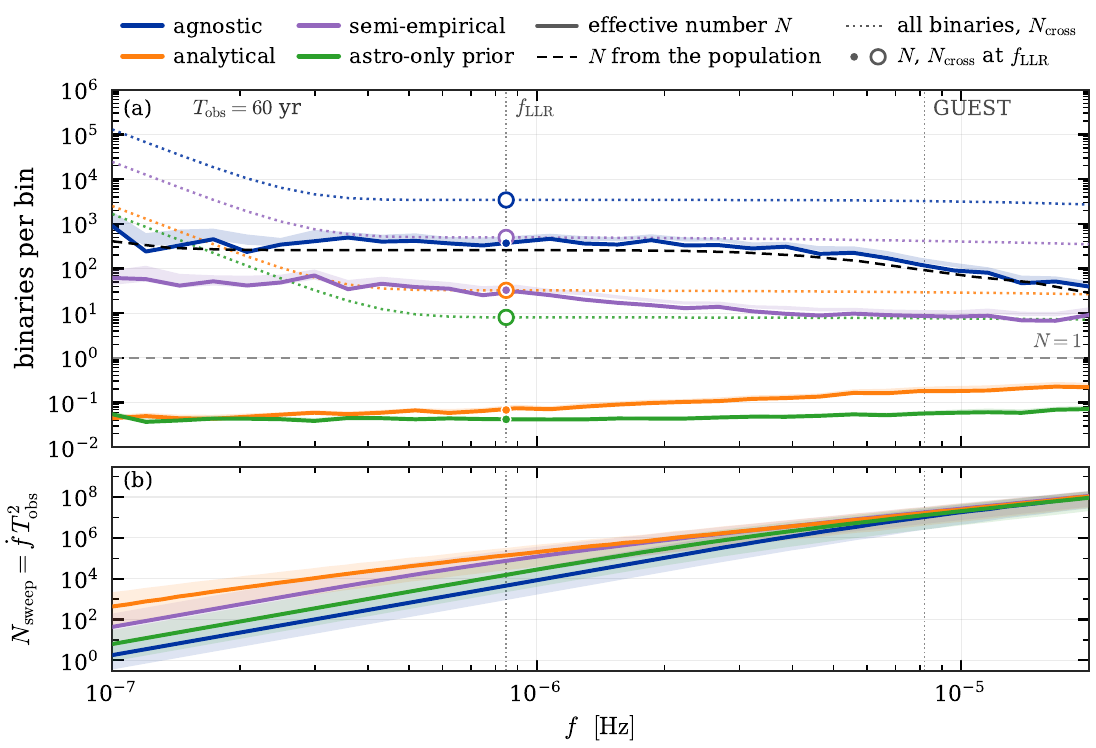}
\caption{Number of binaries per frequency bin of width $1/\Tobs$, at each SMBH model's posterior-median parameters. In panel (a), solid curves are the effective number $N$ of comparably loud binaries, obtained from the median-to-mean ratio of $60$ universes through Eq.~\eqref{eq:medmean-N}, with $1\sigma$ bands, and extrapolated below $N=1$. The dashed curve is $N$ from Eq.~\eqref{eq:nk} for the agnostic model. Dotted curves count all the binaries crossing the bin, $N_{\rm cross}$ of Eq.~\eqref{eq:driftvariance}. Filled and open circles mark $N$ and $N_{\rm cross}$ at $\fllr$.  Panel (b) gives the number of bins $N_{\rm sweep}=\dot f\,\Tobs^2$ that a binary crosses during the observation, Eq.~\eqref{eq:nsweep}, for the binaries that carry the power of the bin: its median over the population, weighted by each binary's contribution to the mean power, with the $1\sigma$ range as a band.}
\label{fig:nperbin}
\end{figure}

\paragraph{\texorpdfstring{The typical universe.}{The typical universe.}}
Detecting the GW background and resolving individual binaries both depend on how many binaries share a frequency bin. When many comparable binaries do, the GW background of each universe is close to the ensemble mean. When only a few loud ones do, most universes contain none of them and fall far below the mean. We measure this with the per-frequency median over universes divided by the ensemble mean of Eq.~\eqref{eq:omega_master},
\begin{equation}
\mathcal{R}_{\rm med}(f)\equiv\frac{\mathrm{med}_{\mathcal R}\big[\Ogw(f;\theta,\mathcal R)\big]}{\big\langle\Ogw(f)\big\rangle_\theta},
\label{eq:medmean}
\end{equation}
the dotted curve divided by the dashed one of the same colour in Figure~\ref{fig:two_medians}. For many binaries per bin the distribution of the power is known analytically~\cite{Ali-Haimoud:2026sbk}, and
\begin{equation}
\mathcal{R}_{\rm med}\simeq1-0.273\,N^{-1/3},
\label{eq:medmean-N}
\end{equation}
with $N$ the effective number of comparably contributing binaries per bin,
\begin{equation}
N=\frac{\Delta f}{f}\,\frac{\big\langle\hc^{2}\big\rangle^{3}}{\big(\bar h^{3}_{0}\big)^{2}},
\label{eq:nk}
\end{equation}
Here $\langle\hc^2\rangle$ is the mean squared characteristic strain, and $\bar h_0^3$ is the shot-noise coefficient of Ref.~\cite{Ali-Haimoud:2026sbk}, which measures the rare loud binaries close to us. For identical binaries Eq.~\eqref{eq:nk} returns the number of binaries that contribute to the bin, and for a real population the number of identical binaries that would give the same mean and the same loud nearby ones. It includes the drift weights $w_i$ of Eq.~\eqref{eq:driftrealiser}. Figure~\ref{fig:nperbin} shows $N$ for the four SMBH models (solid curves), far below the number $N_{\rm cross}$ of binaries crossing the bin (dotted curves), most of which are faint.

Table~\ref{tab:medmean} gives $\mathcal{R}_{\rm med}$ at the lunar and GUEST lines for the heavy binaries of the bottom panel of Figure~\ref{fig:two_medians}. The agnostic and semi-empirical models are dense, with $\mathcal{R}_{\rm med}$ close to one, and their GW background is close to Gaussian. The analytical model and the astro-only prior are sparse, with $\mathcal{R}_{\rm med}\ll1$: a few loud binaries carry the power, and rare bright ones pull the mean far above a typical universe~\cite{Sato-Polito:2024lew,Raidal:2026ezm,Raidal:2026yef,Becsy:2022pnr}. We therefore compute the detection statistic universe by universe (Section~\ref{sec:snr_pdet}) and rescale the confusion GW background to each universe (Section~\ref{sec:confusion}), and the same split sets how strongly the GW background hides individual binaries (Section~\ref{sec:bands}).
\begin{table}[t]
\centering
\small
\begin{tabular}{@{}lccl@{}}
\toprule
SMBH model & $\mathcal{R}_{\rm med}(\fllr)$ & $\mathcal{R}_{\rm med}(\fguest)$ & Population \\
\midrule
Agnostic & $0.92$ & $0.88$ & Gaussian, many comparable binaries (dense) \\
Semi-empirical & $0.82$ & $0.67$ & Gaussian, many comparable binaries (dense) \\
Analytical & $0.16$ & $0.20$ & Poissonian, a few loud binaries (sparse) \\
Astro-only & $<0.01$ & $<0.01$ & Poissonian, a few loud binaries (sparse) \\
\bottomrule
\end{tabular}
\caption{The ratio of Eq.~\eqref{eq:medmean} at the lunar resonance and at the GUEST fundamental, for the binaries heavier than $10^{7.5}\,\Msun$ of the bottom panel of Figure~\ref{fig:two_medians}, at the posterior-median parameters of each SMBH model and over universes realised for $30\,$yr. Figure~\ref{fig:nperbin} instead keeps all the binaries and uses $60\,$yr, so the effective numbers implied by the table and by the figure need not agree. The last column is the classification of Section~\ref{sec:bands}.}
\label{tab:medmean}
\end{table}

\paragraph{\texorpdfstring{LISA.}{LISA.}}

Figure~\ref{fig:two_medians} also shows LISA, whose $4$-year sensitivity starts at $10^{-5}\,$Hz, above the lunar and GUEST lines. Only the agnostic model puts its heavy binaries above the LISA curve, both in its mean and in its typical universe, at the low-frequency edge of the band. In the other three SMBH models this would need a rare, nearly merging binary, which LISA would resolve as an individual source~\cite{Klein:2015hvg}. The light binaries exceed the LISA curve by orders of magnitude, but mostly through binaries at the lower edge of our mass grid, whose abundance the PTA data do not fix, so this excess is not a PTA prediction. We do not evaluate the observability of individual mergers in the LISA band, so Figure~\ref{fig:two_medians} should be read with caution there: the GW background left once the resolved sources are removed is likely to be much smaller.

\subsection{Detection probability}
\label{sec:snr_pdet}

\paragraph{\texorpdfstring{The averaged probability.}{The averaged probability.}}
 Whether an experiment detects the GW background depends both on the uncertain population parameters $\theta$ and on the particular finite realisation $\mathcal{R}$ of our Universe, and we define the detection probability by averaging the threshold crossing over the NG15 posterior and over realisations,
\begin{equation}
P(\SNR>5\,|\,{\rm NG15},\Tobs,d)=\int\dd\theta\,p(\theta\,|\,{\rm NG15})\int\dd\mathcal{R}\,p(\mathcal{R}\,|\,\theta)\;\Theta\!\left[\SNR^2(\theta,\mathcal{R};\Tobs,d)-25\right]
\label{eq:psnr}
\end{equation}
where $\SNR$ is given by Eq.~\eqref{eq:stochsnr-diag} and $\Theta$ is the step function, the realisations $\mathcal{R}$ being those of Section~\ref{sec:sgwb_finitepop}, and for the astro-only model $p(\theta\,|\,{\rm NG15})$ is replaced by its astrophysical prior. For each posterior draw we generate Poisson realisations of the binary population and follow each binary through the observing band until it merges, depositing its signal along its frequency track, which preserves the correlations between the bins crossed by the same source.

\begin{figure}[t!]
\centering
\includegraphics[width=\textwidth]{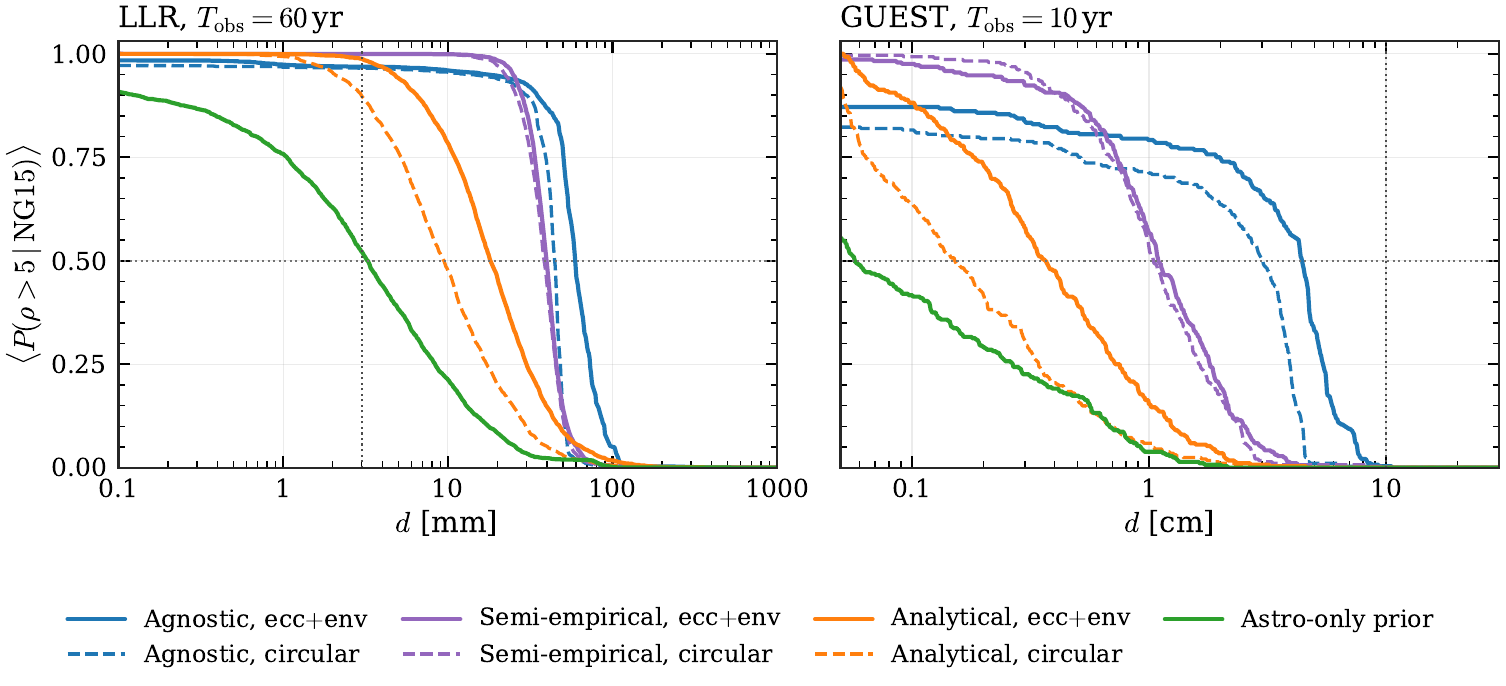}
\caption{Probability that the GW background reaches $\SNR>5$, averaged over the NG15 posterior and over realised universes, against the effective precision $d$, for LLR after $60\,$yr (left) and GUEST after $10\,$yr (right). Solid (dashed) lines are the ecc$+$env (circular) variants.}
\label{fig:psnr}
\end{figure}

In practice we evaluate Eq.~\eqref{eq:psnr} by Monte Carlo,
\begin{equation}
P(\SNR>5\,|\,{\rm NG15},\Tobs,d)\simeq\frac{1}{N_\theta}\sum_{s=1}^{N_\theta}\frac{1}{N_{\mathcal R}}\sum_{u=1}^{N_{\mathcal R}}\Theta\!\left[\SNR^2(\theta_s,\mathcal{R}_{su};\Tobs,d)-25\right],
\label{eq:psnr-mc}
\end{equation}
where the $\theta_s$ are $N_\theta$ sets of the population parameters of one model (Table~\ref{tab:landscape}), drawn from its NG15 posterior $p(\theta\,|\,{\rm NG15})$, and, for each of them, the $N_{\mathcal R}$ universes $\mathcal{R}_{su}$ from $p(\mathcal{R}\,|\,\theta_s)$, with $N_\theta=60$ and $N_{\mathcal R}=40$ for LLR and $N_\theta=24$ and $N_{\mathcal R}=12$ for GUEST. The inner sum is the fraction of the $N_{\mathcal R}$ universes of $\theta_s$ in which $\SNR>5$, and the outer sum averages this fraction over the $N_\theta$ posterior draws $\theta_s$. With $N_\theta$ posterior draws, each curve of Figure~\ref{fig:psnr} is uncertain by at most $0.5/\sqrt{N_\theta}$, that is $0.06$ for LLR and $0.1$ for GUEST, so differences smaller than this are not significant.

Figure~\ref{fig:psnr} shows the detection probability for $60$ years of LLR data and $10$ years of GUEST as a function of the one-way precision $d$. Here $d$ is the effective precision of Section~\ref{sec:experiments}. 

\paragraph{\texorpdfstring{Lunar Laser Ranging.}{Lunar Laser Ranging.}}
\label{sec:detect_llr} Over the $60$-year archive, LLR detects the GW background with a probability of $50\%$ at an effective precision of $1.8$ to $6\,$cm for the models fitted to the PTA data and of $3\,$mm for the astro-only prior (Table~\ref{tab:results}).
The ordering of the models follows their mass functions (Figure~\ref{fig:cmf}): the fitted SMBH models share the nano-Hertz amplitude but differ in how many binaries still radiate at the resonance, so that a detection would probe the part of the chirp-mass function that the PTA data leave open.

\paragraph{\texorpdfstring{GUEST.}{GUEST.}}
\label{sec:detect_guest}

Over $10$ years, GUEST reaches a detection probability of $50\%$ at an effective precision of $4.4\,$cm for the agnostic model and of $1\,$cm down to below a millimetre for the others (Table~\ref{tab:results}). GUEST is more sensitive than LLR at equal time and precision, but with the optimistic $60$-year benchmark the lunar archive tolerates a coarser precision in every model, a conclusion that reverses if only its millimetre-level era counts (Section~\ref{sec:llr_vs_guest}).

\section{Resolving individual binaries}
\label{sec:resolve}

The stochastic search targets the collective signal of the binaries. A different question is whether one of them can be resolved on its own~\cite{Burke-Spolaor:2018bvk,Sesana:2008xk,Babak:2011mr,Rosado:2015epa,Kelley:2017vox}, which requires standing out against both the instrumental noise and the signal of all the other binaries, the GW background of Section~\ref{sec:detect_results}. PTAs face the same two noises and fit the individual binaries and the GW background together~\cite{Becsy:2019dim,Becsy:2025yzj}, with upper limits so far~\cite{NANOGrav:2023pdq,EPTA:2023gyr,Zhao:2025pgg,NANOGrav:2025gqp}. For binary laser ranging, individual binaries have been studied against instrumental noise alone~\cite{Vanvlasselaer:2026ply,Blas:2026xol}, and the reconstruction of their chirp mass and distance in Ref.~\cite{Vanvlasselaer:2026ply}. We go beyond these estimates by including the GW background of the other binaries of the same population. Section~\ref{sec:census} describes the signal of one binary, Section~\ref{sec:horizon} how far and how many binaries can be resolved against the ranging noise, Section~\ref{sec:confusion} how the GW background hides them, and Section~\ref{sec:bands} compares the number of sources per resolution cell with other GW bands.

\subsection{The signal of one binary}
\label{sec:census}

\paragraph{Crossing the resonance.}
The binaries that LLR or GUEST could resolve are massive enough to chirp, or even merge, during the observation. As its frequency increases, the wave of a binary sweeps through the harmonics of the orbital frequency of the Moon (or of GUEST). At each crossing the orbit receives a push that changes its period for good, so that the phase of the Moon drifts linearly for the rest of the observation. The crossing of twice the orbital frequency dominates, since the eccentricity suppresses the pushes at the other harmonics. For the heaviest binaries this crossing falls at or after the ISCO of Eq.~\eqref{eq:iscoceiling}, during the merger, while for lighter ones it precedes the merger by months or years.

We describe a binary of chirp mass $\Mc$ at redshift $z$, merging a time $t_m$ after the start of the observation, with the post-Newtonian TaylorT4 inspiral~\cite{Buonanno:2009zt,Blanchet:2013haa} for $\Mcz\le10^{8.3}\,\Msun$ and with the inspiral--merger--ringdown waveform IMRPhenomD~\cite{Husa:2015iqa,Khan:2015jqa}, generated with LALSuite~\cite{Wette:2020air}, above this mass. For every binary we ignore the signal above about ten times the lunar orbital frequency, where the Moon hardly responds. TaylorT4 fails in the last orbits before the merger, but for $\Mcz\le10^{8.3}\,\Msun$ these orbits happen above this frequency, so the failure does not affect the signal we keep. Heavier binaries reach their last orbits below it and need IMRPhenomD.\footnote{We taper the signal to zero between $10$ and $12\,f_{\rm orb}$ and stop TaylorT4 at the post-Newtonian velocity $v=0.35$, just before the ISCO.}

\paragraph{The range residual.}
The tidal forcing of Eq.~\eqref{eq:tidal} drives the linearised Gauss equations for $p$, $e$ and $\vartheta$ (Appendix~\ref{sec:fisherformalism}), and the range perturbation is
\begin{equation}
\delta r(t)=\frac{p_1}{D}-\frac{p_0\cos\vartheta_0}{D^{2}}\,e_1+\frac{p_0e_0\sin\vartheta_0}{D^{2}}\,\vartheta_1,
\qquad
D=1+e_0\cos\vartheta_0,
\label{eq:deltar_census}
\end{equation}
where the subscript $0$ denotes the unperturbed orbit and $1$ the first-order perturbation. The perturbations vanish at the start of the observation, which amounts to taking the initial position and velocity of the Moon as known rather than fitted. They are propagated past the merger, after which the forcing stops but the change of the elements persists.

\paragraph{Signal-to-noise ratio.}
Against instrumental noise alone, the signal-to-noise ratio tells how well the data distinguish the binary from no binary, which the deterministic term of Eq.~\eqref{eq:fishermaster} quantifies. We write the signal as $\mu=A\,s$, with $s_n=\delta r(t_n)$, so that $A=0$ means no binary and $A=1$ the actual one. The Fisher information on $A$ is $I_{AA}=s^\top\Sigma^{-1}s$, so that by Eq.~\eqref{eq:cramerrao} $A$ is measured with the error bar $\sigma_A=1/\sqrt{I_{AA}}$. The signal-to-noise ratio is the number of error bars that separate $A=1$ from $A=0$, that is $1/\sigma_A$. With the noise covariance $\Sigma=d^{2}\mathbf{1}$ in range units, equivalent to $\sigma_{\rm TT}^{2}\mathbf{1}$ in light time~\cite{Foster:2025csl}, its square is
\begin{equation}
\chisqinst=\frac{1}{\sigma_A^{2}}=\frac{s^{\top}s}{d^2}=\sum_{n} \bigg(\frac{\delta r(t_n)}{d} \bigg)^2 .
\label{eq:chi2_census}
\end{equation}
We call a binary resolvable if $\chisqinst>25$, that is, if its signal-to-noise ratio exceeds $5$. This threshold is a convention. Since $\chisqinst\propto1/d^{2}$, demanding a signal-to-noise ratio of $8$ instead gives the same results as keeping $5$ with a precision $8/5$ times coarser, so the choice of threshold is absorbed in the effective precision $d$ (Section~\ref{sec:experiments}). Against the GW background of the other binaries, $\chisqinst$ is replaced by $\chi^2_{\rm tot}$ of Section~\ref{sec:confusion}.

\subsection{Horizon and number of binaries against ranging noise}
\label{sec:horizon}

\begin{figure}[t!]
\centering
\includegraphics[width=\textwidth]{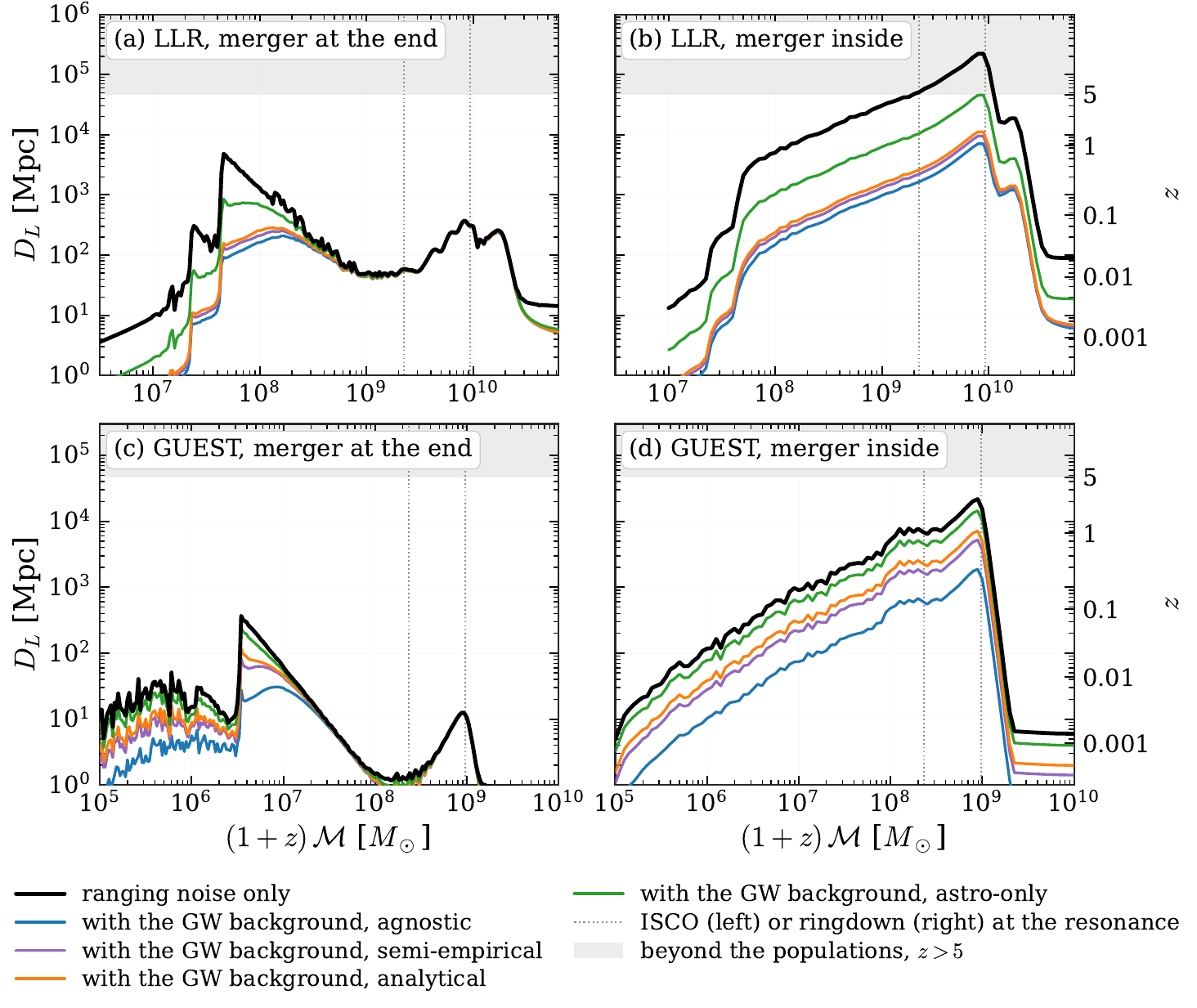}
\caption{Single-binary horizon, the luminosity distance $D_L$ out to which a binary is resolved, averaged over orientation and phase, against the detector-frame chirp mass $(1+z)\mathcal M$. Top: LLR after $60\,$yr at $d=3\,$mm. Bottom: one GUEST satellite after $10\,$yr at $d=1\,$cm. Left: merger at the end of the observation. Right: merger inside it, averaged over merger times. The black curve includes the ranging noise only (Section~\ref{sec:horizon}), and the coloured curves add the GW background of each SMBH model at the posterior median of its ensemble-mean amplitude (Section~\ref{sec:confusion}). The dotted lines mark the masses whose ISCO (left) or ringdown (right) frequency equals $\fllr$ (top) or $\fguest$ (bottom). The grey band lies beyond the population limit $z=5$, and the right axes give the redshift.}
\label{fig:horizon}
\end{figure}

\paragraph{Averaging over the orientation.}
A binary can lie in any direction $\hat n$, with any polarisation $\psi$, inclination $\iota_{\rm b}$ and coalescence phase $\phi$. We compute two quantities, which handle these angles differently. The first is the expected number of resolvable binaries. For a binary of given chirp mass, redshift and merger time, the detection fraction is the fraction of angles for which it is resolved,
\begin{equation}
P_{\rm det}(\Mc,z,t_m;\theta,\Tobs)=\Big\langle\Theta\big(\langle\chisqinst\rangle_{\phi}-25\big)\Big\rangle_{\hat n,\psi,\iota_{\rm b}}\,,
\label{eq:pdet}
\end{equation}
where we first average over $\phi$, which is exact because $\chisqinst$ is a quadratic form in the two quadratures of the wave, and then over isotropic directions and orbital orientations. The expected number follows by summing $P_{\rm det}$ over the population, with the observed merger rate of Eq.~\eqref{eq:obsrate}, and over merger times, which are uniformly distributed because the rate is nearly constant during the observation,
\begin{equation}
\langle N_{\rm det}\rangle(\theta,\Tobs)=\int\dd z\int\dd\log_{10}\Mc\,\frac{\dd^2\dot N_{\rm obs}}{\dd z\,\dd\log_{10}\Mc}\int_0^{\infty}\dd t_m\,P_{\rm det}(\Mc,z,t_m;\theta,\Tobs).
\label{eq:lambdarestext}
\end{equation}
Resolved binaries form a Poisson process, so that the probability of resolving at least one is
\begin{equation}
P(\geq1\,|\,\theta)=1-e^{-\langle N_{\rm det}\rangle(\theta,\Tobs)}\;\simeq\;\langle N_{\rm det}\rangle\quad(\langle N_{\rm det}\rangle\ll1),
\label{eq:poisslink}
\end{equation}
and we average both over the posterior. The second quantity is the detection horizon, which describes one type of binary rather than the population. It is the luminosity distance at which a binary of given chirp mass is resolved on average, that is, where its $\chisqinst$ averaged over all four angles reaches the threshold,
\begin{equation}
\big\langle\chisqinst(\Mcz,\DL^{\rm hor},t_m)\big\rangle_{\hat n,\psi,\iota_{\rm b},\phi}=25\,.
\label{eq:horizon_def}
\end{equation}
For one GUEST satellite we repeat the same procedure on its orbit, with $10$ ranging measurements per orbit and the TaylorT4 switch scaled with the orbital frequency to $\Mcz=10^{7}\,\Msun$, for $d=10\,$cm and $1\,$cm and observation times between $1$ and $15$ years.

\paragraph{Detection horizon.}
The black curves of Figure~\ref{fig:horizon} show the horizon of Eq.~\eqref{eq:horizon_def} against instrumental noise alone, for LLR after $60$ years at $3\,$mm and one GUEST satellite after $10$ years at $1\,$cm. When the merger falls at the end of the observation (left panels), two channels appear. The first is a binary that crosses the resonance near the start of the data taking, so that its drift lasts for the whole observation. The time a binary needs to merge once it reaches the resonance scales as $\Mcz^{-5/3}$, Eq.~\eqref{eq:residence}, so this peak moves to lighter binaries as $\Tobs^{-3/5}$. The second channel, near $10^{10}\,\Msun$ for LLR, is the merger and ringdown falling on the resonance~\cite{Berti:2005ys,Berti:2009kk}, and it barely depends on $\Tobs$. When the merger falls inside the observation (right panels), the drift lasts for the rest of the data taking, so that $\chisqinst$ grows as $\Tobs^3$ and the horizon as $\Tobs^{3/2}$. After $60$ years LLR would then resolve a merger near $10^{10}\,\Msun$ almost anywhere within the depth $z=5$ of our populations. GUEST shows the same two channels at lighter masses, since its line lies a decade higher in frequency. Its reach scales as $1/d$, so that at its reference precision of $10\,$cm it is ten times shorter than in Figure~\ref{fig:horizon}.

\begin{figure}[t!]
\centering
\includegraphics[width=\textwidth]{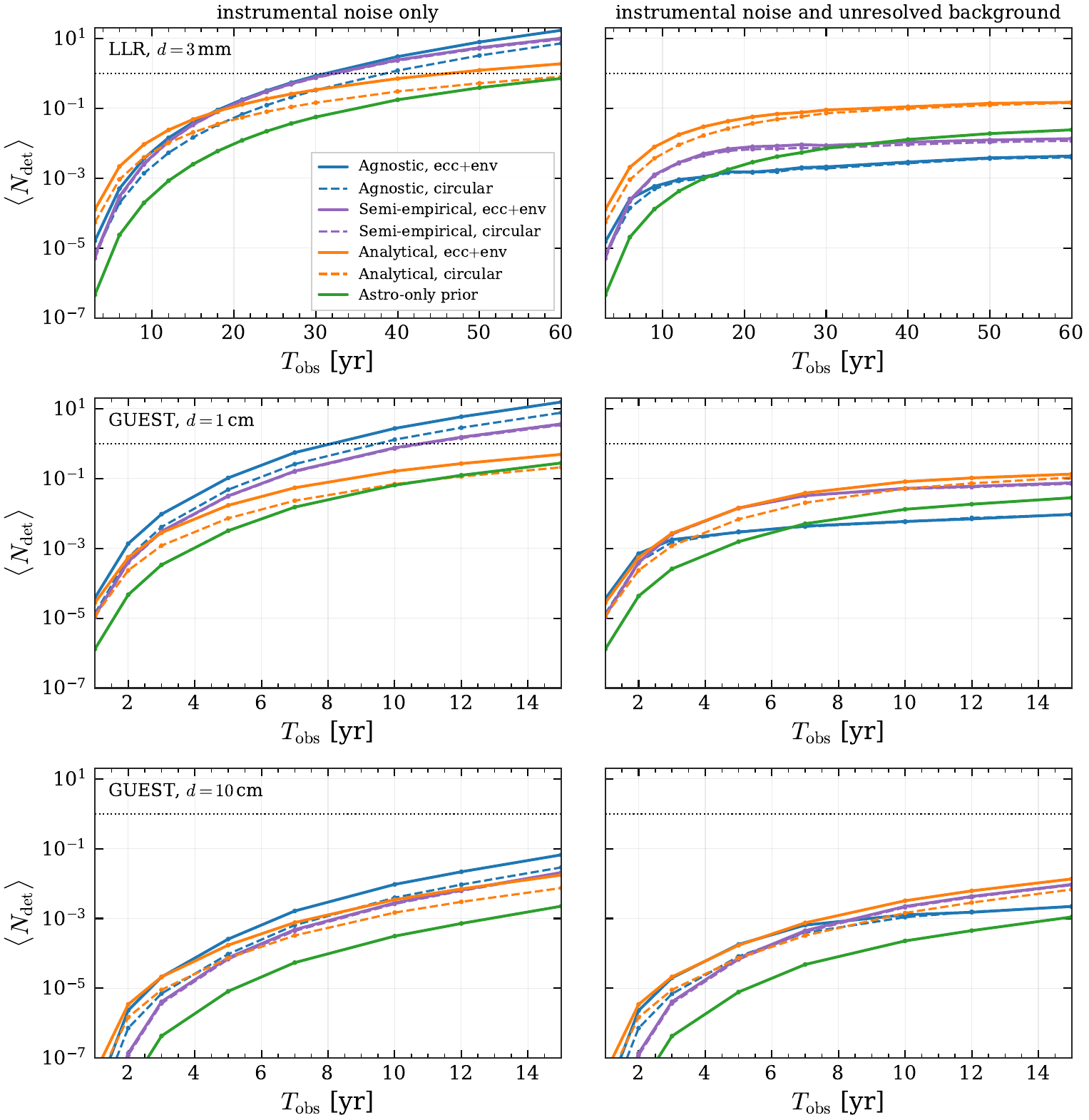}
\caption{Posterior-mean number of binaries resolvable by LLR at $d=3\,$mm (top) and by one GUEST satellite at $d=1\,$cm (middle) and $10\,$cm (bottom), against instrumental noise alone (left) and against instrumental noise and the unresolved GW background (right). The dotted lines mark one binary. In the right-hand panels, the fixed-shape GW background covariance is rescaled using each universe's realised power at the line, Eq.~\eqref{eq:abg}, and the count is averaged over universes and population draws.}
\label{fig:census}
\end{figure}

\paragraph{Number of binaries.}
Figure~\ref{fig:census} shows the posterior-mean number of resolvable binaries. Against instrumental noise alone (left panels) the count grows quickly with the observation time, and over $60$ years of LLR each model fitted to the PTA data would more likely than not resolve at least one binary. One GUEST satellite at $1\,$cm resolves fewer, and at $10\,$cm almost none (Table~\ref{tab:results}).

\subsection{Confusion by the GW background of the other binaries}
\label{sec:confusion}

\paragraph{Two sources of noise.}
To resolve an individual binary, we must distinguish its signal from instrumental noise and from the gravitational waves of all the other binaries, which act as noise even if their GW background is not itself detected. Unlike the ranging errors, the GW background produces residuals that are correlated in time. We describe them by a covariance matrix $C_{\rm bg}$, whose entry $(n,n')$ measures how the GW background residuals at $t_n$ and $t_{n'}$ fluctuate together, as is done for unresolved Galactic binaries in LISA~\cite{Bender:1997hs,Timpano:2005gm,Cornish:2017vip,Robson:2018ifk} and in individual-binary searches with pulsar timing~\cite{Sesana:2008xk,Becsy:2019dim,NANOGrav:2023pdq,vanHaasteren:2014qva,vanHaasteren:2014faa}. For a binary residual $s_n=\delta r(t_n)$, the squared signal-to-noise ratio against both sources of noise is
\begin{equation}
\chi^{2}_{\rm tot}=s^{\top}\big(d^{2}\mathbf{1}+C_{\rm bg}\big)^{-1}s \, ,
\label{eq:chitot}
\end{equation}
where $d$ is the white ranging noise per measurement. It reduces to Eq.~\eqref{eq:chi2_census} when $C_{\rm bg}=0$. We keep the initial orbit fixed, as in Section~\ref{sec:census}. Evaluating Eq.~\eqref{eq:chitot} requires two ingredients: the time structure of $C_{\rm bg}$, which depends only on the spectral shape of the GW background, and its amplitude, which differs from one universe to the next.

\paragraph{Covariance of the GW background.}
We model the strain as Gaussian, stationary, isotropic and unpolarised\footnote{Possible anisotropy is discussed in Refs.~\cite{Mingarelli:2013dsa,Taylor:2020zpk,Pol:2022sjn,Sato-Polito:2023spo,NANOGrav:2023tcn,Gardiner:2023zzr,Lemke:2024cdu,Depta:2024ykq,Konstandin:2024fyo,Raidal:2024tui,Domcke:2025esw,Gersbach:2025mhj}, and departures from Gaussian statistics in Refs.~\cite{Ravi:2012bz,Cornish:2013aba,Sato-Polito:2024lew,Xue:2024qtx,Falxa:2025qxr,Lamb:2025niq,Kuntz:2026usl,Raidal:2026ezm,Ali-Haimoud:2026sbk,Cecchini:2026cru}.}, so that
\begin{equation}
\big\langle h_{ij}(t)\,h_{lm}(t')\big\rangle=C_{ij,lm}\,\xi(t-t'),
\label{eq:hcorr}
\end{equation}
where $\xi$ is the autocorrelation of the ecc$+$env spectral shape of each of the four SMBH models of Table~\ref{tab:landscape}, at its posterior-median parameters, and $C_{ij,lm}$ is the isotropic correlator of Eq.~\eqref{eq:ctensor}. Although each wave has two polarisations, the strain summed over all directions is a symmetric trace-free tensor with five independent components (Appendix~\ref{sec:appB_fivecomponents}). With the orbit in the $xy$ plane,
\begin{equation}
h_{ij}=\begin{pmatrix} B+P & X & U\\ X & B-P & V\\ U & V & -2B\end{pmatrix},
\label{eq:hmatrix}
\end{equation}
where $P$, $X$, $B$, $U$ and $V$ are five independent Gaussian time series, with variances in the ratio $1:1:\tfrac13:1:1$ by Eq.~\eqref{eq:hcorr}.

The range residuals are not stationary, even though the strain is. At the resonance the orbit accumulates the forcing, so that the residuals grow with time and their covariance depends on $t_n$ and $t_{n'}$ separately. We therefore compute it by simulation. For each history $a$ we draw $P$, $X$, $B$, $U$ and $V$, build $h_{ij}$ with Eq.~\eqref{eq:hmatrix}, normalise its spectrum to $\hc(\fllr)=1$ and propagate it through the tidal response of Eq.~\eqref{eq:tidal}~\cite{Foster:2025csl}, the same as for the binary residual $s$. This gives the range residual $Y_{na}=\delta r^{(a)}(t_n)$ at the measurement time $t_n$, a GW background counterpart of $s$. With $500$ histories, the covariance per unit $\hc^2(\fllr)$ is
\begin{equation}
K_{nn'}=\frac{1}{500}\sum_{a=1}^{500}Y_{na}\,Y_{n'a}.
\label{eq:kbg}
\end{equation}
an $N_{\rm NP}\times N_{\rm NP}$ matrix, with $N_{\rm NP}=15\,601$ measurement times over $60$ years of LLR.

We write $K$ in terms of its eigenvectors $v_m$ and eigenvalues $\sigma_m^2$. Each $v_m$ is a normalised time pattern of the residuals, which we call a GW background mode, and $\sigma_m^2$ is the variance of the GW background along it. The eigenvalues fall steeply, and we keep the $60$ largest\footnote{The $500$ histories and $60$ retained modes are numerical choices. Discarded modes have $k_m\ll1$ and give a small correction to Eq.~\eqref{eq:snrtot} in all tested cases, including GUEST at $1\,$cm and the largest realised amplitudes. Counts in Section~\ref{sec:horizon} have about $10\%$ Monte Carlo uncertainty, and averaging over $400$ posterior draws and their universes adds up to $10\%$ in dense SMBH models and less in sparse ones. These sampling uncertainties do not measure the error of the Gaussian, fixed-shape approximation.}, so that a GW background of amplitude $A_{\rm bg}=\hc(\fllr)$ has the covariance
\begin{equation}
C_{\rm bg}=A_{\rm bg}^2\sum_{m=1}^{60}\sigma_m^2\,v_m v_m^{\top},
\label{eq:cbg}
\end{equation}
For one GUEST satellite we repeat this on its orbit, with $500$ histories ($300$ for $15$ years). We use the same amplitude $A_{\rm bg}=\hc(\fllr)$ for both detectors: the spectral shape is fixed, so this one number also sets the GW background at $\fguest$.

The amplitude $A_{\rm bg}$ in Eq.~\eqref{eq:cbg} should be that of the GW background in the universe being observed. Its ensemble mean is a poor choice: in sparse populations, rare loud binaries make the ensemble-mean GW background much stronger than in a typical universe (Table~\ref{tab:medmean}), so it would overestimate the confusion. For population parameters $\theta$ and a realised universe $\mathcal R$ of Section~\ref{sec:sgwb_finitepop}, we therefore rescale the ensemble mean by the GW background power that the orbit sees in that universe,
\begin{equation}
A_{\rm bg}^{2}=\bar A_{\theta}^{2}\,\frac{\Omega_W(\theta,\mathcal R)}{\langle\Omega_W\rangle_\theta},
\qquad
\Omega_W=\sum_k W_k\,\Ogw(f_k),
\label{eq:abg}
\end{equation}
where $\bar A_\theta^2=\langle\hc^2(\fllr)\rangle_\theta$ is the ensemble-mean strain power, Eq.~\eqref{eq:hcmean}. The sum runs over the $13$ frequency bins of width $1/\Tobs$ centred on $\fllr$ for LLR or $\fguest$ for GUEST, and the weight $W_k\propto\langle\chisqinst(f_k)\rangle$ is the angle-averaged response of the orbit to a binary at $f_k$. We use this weighted power rather than $\Ogw$ in the single resonant bin because the orbit responds to several bins around the resonance, while a single bin fluctuates strongly in sparse universes. We compute the weights once, for LLR after $60\,$yr, and reuse them for every $\Tobs$ and for GUEST.

\paragraph{Signal-to-noise ratio.}
Along a mode $v_m$, the GW background contributes the variance $A_{\rm bg}^2\sigma_m^2$ and the instrumental noise $d^2$. Their ratio is
\begin{equation}
k_m\equiv\frac{A_{\rm bg}^2\sigma_m^2}{d^2},
\label{eq:km}
\end{equation}
so that the total variance along that mode is $d^2(1+k_m)$, while directions orthogonal to all retained modes have variance $d^2$. Inverting these eigenvalues, or using the Woodbury identity~\cite{Hager:1989}, gives
\begin{equation}
\big(d^{2}\mathbf{1}+C_{\rm bg}\big)^{-1}=\frac{1}{d^{2}}\Big[\mathbf{1}-\sum_{m=1}^{60}\frac{k_m}{1+k_m}\,v_m v_m^{\top}\Big],
\label{eq:cinv}
\end{equation}
and substitution into Eq.~\eqref{eq:chitot} yields
\begin{equation}
\chi^{2}_{\rm tot}=\chisqinst-\frac{1}{d^{2}}\sum_{m=1}^{60}\frac{k_m}{1+k_m}\,\big(v_m^{\top}s\big)^{2}.
\label{eq:snrtot}
\end{equation}
The projection $v_m^\top s$ measures how much of the binary's signal follows mode $m$, and Eq.~\eqref{eq:snrtot} removes that part in proportion to $k_m/(1+k_m)$: little for $k_m\ll1$, almost all for $k_m\gg1$. Hence $\chi^2_{\rm tot}\leq\chisqinst$.

\paragraph{Horizon and number of binaries with the GW background.}
As for the detection probability of Eq.~\eqref{eq:psnr-mc}, the posterior-mean number of resolvable binaries is then a Monte Carlo average over posterior draws $\theta_s$ and their universes $\mathcal R_{su}$,
\begin{equation}
\overline{N}_{\rm det}(\Tobs)\simeq\frac{1}{N_\theta}\sum_{s=1}^{N_\theta}\frac{1}{N_{\mathcal R}}\sum_{u=1}^{N_{\mathcal R}}\big\langle N_{\rm det}\big\rangle\big(\theta_s,A_{\rm bg}(\theta_s,\mathcal R_{su});\Tobs\big),
\label{eq:ndet-mc}
\end{equation}
where $\langle N_{\rm det}\rangle(\theta,A_{\rm bg};\Tobs)$ is Eq.~\eqref{eq:lambdarestext} with $\chisqinst$ replaced by $\chi^2_{\rm tot}$ at the amplitude of Eq.~\eqref{eq:abg}, and $N_\theta=400$. For the semi-empirical, analytical and astro-only models we generate $N_{\mathcal R}=20$ universes for each draw $\theta_s$. The agnostic model is dense, and its ratio in Eq.~\eqref{eq:abg} stays within a few per cent of one in every universe. We therefore generate a single set of $60$ universes, at the posterior-median parameters, and reuse their ratios for all $400$ draws, each of which keeps its own $\bar A_{\theta_s}^2$.

\begin{figure}[t!]
\centering
\includegraphics[width=\textwidth]{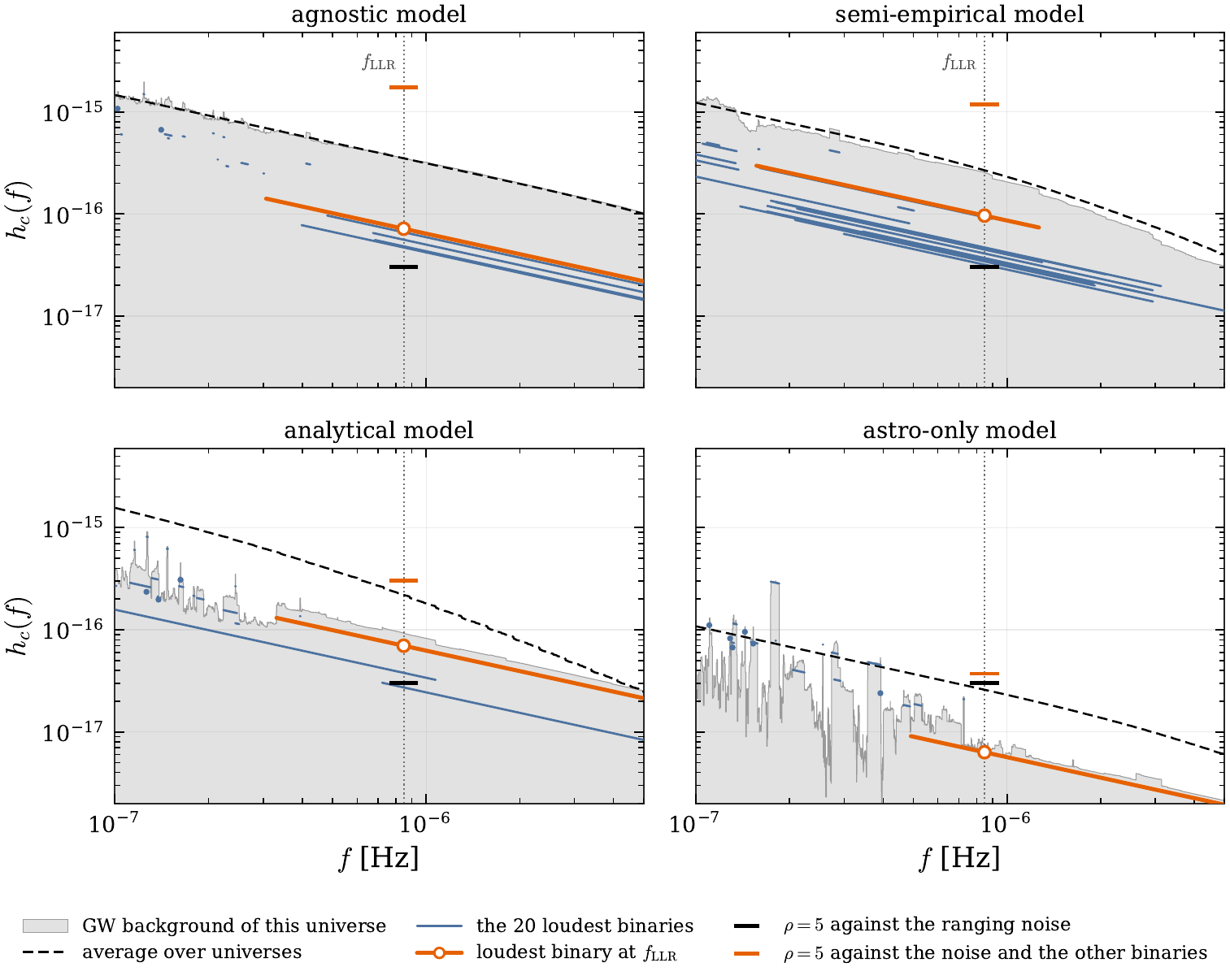}
\caption{Characteristic strain of a typical universe of each SMBH model at its posterior-median parameters, observed for $60\,$yr by LLR at $d=3\,$mm. The grey area is the GW background of this universe and the dashed curve its average over universes. Blue tracks show the $20$ loudest binaries, each drawn over the frequencies it crosses during the observation. A binary far from merger barely moves in frequency and appears as a dot or a short segment, while a binary that merges within the $60\,$yr sweeps up to its ISCO or to the edge of the plotted band. The orange track is the loudest binary in the bin of $\fllr$, with an open circle at its contribution there. The dotted line marks $\fllr$. The black bar is the level that a binary in that bin needs to reach $\SNR=5$ against the ranging noise alone. The orange bar is the level that the loudest binary needs to reach $\SNR=5$ against the ranging noise and all the other binaries of the bin, which Eq.~\eqref{eq:resolve} with $\chisqinst\propto\hc^2$ places at $\hc^2=h_{\rm noise}^2+25\,h_{\rm rest}^2$, with $h_{\rm noise}$ the black bar and $h_{\rm rest}$ the strain of the other binaries of the bin.}
\label{fig:money}
\end{figure}

The GW background lowers the horizons of Section~\ref{sec:horizon} (coloured curves of Figure~\ref{fig:horizon}). For LLR after $60$ years at $3\,$mm, the background of the fitted SMBH models lowers the horizon of mergers inside the observation and the resonance-crossing peak by more than an order of magnitude, and that of the astro-only prior by less, while the merger and ringdown at the end of the observation are almost untouched. For GUEST at $1\,$cm the loss is largest for the agnostic model, and GUEST still sees mergers inside the observation to cosmological distances. It also hides almost all of the resolvable binaries in the dense SMBH models and a large part of them in the sparse ones (right panels of Figure~\ref{fig:census}). The count then grows only slowly with time, because a longer observation strengthens the confusion together with the signals. The analytical model is the exception, keeping a chance of order ten per cent, and in every model most of the binaries that survive merge inside the observation. For GUEST the GW background also hides the binaries that a centimetre precision would resolve. In the sparse analytical and astro-only models the GW background is made of a few loud binaries rather than many faint ones (Figure~\ref{fig:money}). Treating these binaries one by one, each with the residuals of its two phase quadratures, changes the counts of Figure~\ref{fig:census} by about a factor of two only and leaves most binaries hidden (Section~\ref{sec:bands}). Table~\ref{tab:results} summarises the forecasts of Sections~\ref{sec:detect_results} and~\ref{sec:resolve}.

Figure~\ref{fig:money} shows how this happens in a typical universe of each SMBH model after $60$ years. The black bar marks the level that a binary of the resonance bin needs to reach $\SNR=5$ against the ranging noise alone. In the dense agnostic and semi-empirical models, the loudest binary of the bin lies above the bar but carries only a small part of the power of the bin, so that the other binaries hide it. In the analytical model, the loudest binary also lies above the bar and carries more than half of the power, which is still not enough to resolve it (Section~\ref{sec:bands}). In the astro-only model, all the binaries of the bin lie below the bar. In these typical universes, except the astro-only one, the limit on single binaries at the resonance is therefore set by the other binaries rather than by the ranging noise. These differences reflect the number of binaries per frequency bin at the resonance, which Section~\ref{sec:bands} discusses.

\begin{table}[h!]
\centering
\small
\renewcommand{\arraystretch}{1.3}
\begin{tabular}{@{}p{4.3cm}p{4.5cm}p{4.5cm}@{}}
\toprule
 & \textbf{LLR}, ranging for $60\,$yr & \textbf{GUEST}, ranging for $10\,$yr \\
\midrule
\multicolumn{3}{@{}l}{\textbf{The GW background}: precision needed for a detection probability of $50\%$}\\
Agnostic & $6\,$cm & $4.4\,$cm \\
Semi-empirical & $4\,$cm & $1.1\,$cm \\
Analytical & $1.8\,$cm & $3.7\,$mm \\
Astro-only & $3.3\,$mm & $0.6\,$mm \\
\midrule
\multicolumn{3}{@{}l}{\textbf{Single binaries}, picked out one by one}\\
Number seen, noise only & $0.7$ to $17$ at $3\,$mm & $0.06$ to $3$ at $1\,$cm, below $0.01$ at $10\,$cm \\
Chance of seeing at least one & $24\%$ to $99\%$ at $3\,$mm & $5\%$ to $69\%$ at $1\,$cm \\
The same, once the GW background is added & $0.4\%$ to $13\%$ at $3\,$mm &  $0.6\%$ to $8\%$ at $1\,$cm \\
\bottomrule
\end{tabular}
\caption{Summary of the forecasts for the observing durations and precisions shown, assuming white Gaussian ranging noise and a known initial orbit. 
GW background entries give the ranging precision $d$ at which the probability of $\SNR>5$ reaches one half. Single-binary entries use the phase-averaged threshold and probability prescription of Sections~\ref{sec:census} and~\ref{sec:horizon}. Population averaging follows Sections~\ref{sec:snr_pdet} and~\ref{sec:confusion}.}
\label{tab:results}
\end{table}

\begin{table}[h!]
\centering
\small
\renewcommand{\arraystretch}{1.3}
\setlength{\tabcolsep}{5pt}
\begin{tabular}{@{}llll@{}}
\toprule
Detector & Sources & Effective sources per cell $N$ & Individual sources \\
\midrule
\multicolumn{4}{@{}l}{\textbf{Chirping through the band}, cell of width $\Delta f\simeq\sqrt{\dot f}$, almost always empty, Eq.~\eqref{eq:resolve-chirp}}\\
LVK & stellar-mass BH binaries & $\ll1$ & resolved one by one \\
LISA & massive BH binaries & $\ll1$ & resolved one by one \\
\midrule
\multicolumn{4}{@{}l}{\textbf{Drifting by less than one bin}, shared Fourier bins of width $\Delta f=1/\Tobs$}\\
LISA & Galactic binaries ($\Tobs=4\,$yr) & $>1$ below $2\,$mHz & resolved above $2\,$mHz \\
PTAs & SMBH binaries ($\Tobs\simeq15\,$yr) & $\sim5\times10^{3}$ at $2\,$nHz & upper limits only \\
\midrule
\multicolumn{4}{@{}l}{\textbf{Crossing a resonance}, one bin of width $\Delta f=1/\Tobs$ at a line, Eq.~\eqref{eq:linewidth}, never empty}\\
LLR & SMBH binaries ($\Tobs=60\,$yr) & $\gtrsim10$ (dense), $<1$ (sparse) & rarely resolved \\
GUEST & SMBH binaries ($\Tobs=10\,$yr) & $\gg1$ (dense), $\lesssim1$ (sparse) & rarely resolved \\
\bottomrule
\end{tabular}
\caption{Resolution of individual sources in different GW bands. A source is resolved only if it exceeds the noise and all the other sources of its cell together, Eq.~\eqref{eq:resolve}. Shared Fourier bins are confusion limited where the effective number $N$ of Eq.~\eqref{eq:nk} exceeds one. The resonance cell of binary laser ranging is never empty (Figure~\ref{fig:nperbin}), so that its binaries are rarely resolved, even where $N<1$.}
\label{tab:bands}
\end{table}
\par

\subsection{Single binaries versus their GW background}
\label{sec:bands}

\paragraph{Resolution cell at the resonance.}
The GW background is detectable with binary laser ranging (Section~\ref{sec:detect_results}), but single binaries are rarely resolved against it (Section~\ref{sec:confusion}). This follows from the resolution cell, the smallest part of the data in which two sources cannot be distinguished. In the azimuthal acceleration of Eq.~\eqref{eq:fiveaccelerations}, a wave of frequency $f$ multiplies $\sin2\vartheta$ and $\cos2\vartheta$, with $\vartheta\simeq2\pi f_{\rm orb}t$ the true anomaly of the Moon. The product contains a slow term that oscillates at $f-f_{\rm line}$, with $f_{\rm line}=2f_{\rm orb}$, and an eccentric orbit adds other lines (Table~\ref{tab:detectors}). Over the observation, this term changes $p$ by
\begin{equation}
p_1(\Tobs)\propto\int_0^{\Tobs}\cos\big[2\pi(f-f_{\rm line})\,t\big]\,\dd t
=\frac{\sin\big[2\pi(f-f_{\rm line})\Tobs\big]}{2\pi(f-f_{\rm line})}.
\label{eq:linewidth}
\end{equation}
For $|f-f_{\rm line}|\lesssim1/\Tobs$ the push keeps its sign during the observation and $p_1$ grows as $\Tobs$, the resonant growth of Eq.~\eqref{eq:growthhierarchy}. For $|f-f_{\rm line}|\gg1/\Tobs$ the push changes sign many times and $p_1$ stays bounded. The orbit therefore responds mainly to waves within about $1/\Tobs$ of its lines. All the binaries crossing this bin during the observation share one cell. Their number $N_{\rm cross}$, the dotted curves and open circles of Figure~\ref{fig:nperbin}, exceeds one in every SMBH model.

Each binary $j$ of the cell crosses the line at a time $t_{c,j}$, when its push keeps one sign, Eq.~\eqref{eq:linewidth}, and changes $p$ by a finite $\delta p_j$. The Moon or the GUEST satellite then drifts by an angle proportional to $\delta p_j\,(t-t_{c,j})$, Eq.~\eqref{eq:clockdrift}, so that the data measure mainly the total change $\sum_j\delta p_j$ of the cell.

\paragraph{Resolution of a single binary.}
Along the common drift, the ranging noise contributes the variance $d^2$ and binary $j$ the variance $d^2\chi^2_{{\rm inst},j}$, averaged over its phase. For binary $i$, Eq.~\eqref{eq:snrtot} then has a single mode and divides its signal along the drift, $d^2\chi^2_{{\rm inst},i}$, by the variance of the noise and of the other binaries, $d^2\big(1+\sum_{j\neq i}\chi^2_{{\rm inst},j}\big)$. Binary $i$ is therefore resolved when
\begin{equation}
\chi^2_{{\rm tot},i}\simeq\frac{\chi^2_{{\rm inst},i}}{1+\sum_{j\neq i}\chi^2_{{\rm inst},j}}>25
\qquad\Longleftrightarrow\qquad
\chi^2_{{\rm inst},i}>\underbrace{25}_{\text{ranging noise}}+\underbrace{25\sum_{j\neq i}\chi^2_{{\rm inst},j}}_{\text{other sources}},
\label{eq:resolve}
\end{equation}
that is, when $\chi^2_{{\rm inst},i}$ exceeds $25$ times the noise and $25$ times the summed $\chi^2_{{\rm inst},j}$ of all the other binaries of the cell. Whether this condition can be met depends on how the sum $\sum_j\chi^2_{{\rm inst},j}$ is distributed among the binaries. The effective number $N$ of Eq.~\eqref{eq:nk} counts the binaries that contribute comparably to this sum, and it is much smaller than $N_{\rm cross}$ (solid and dotted curves of Figure~\ref{fig:nperbin}). In the dense agnostic and semi-empirical models, $N\gtrsim10$ at the lunar resonance and no binary dominates the sum. A binary is then resolved only in the rare universes that contain an unusually close one. In the sparse analytical and astro-only models, $N<1$ and the loudest binary usually dominates the sum. However, resolution requires much more than domination,
\begin{equation}
\underbrace{\sum_{j\neq i}\chi^2_{{\rm inst},j}<\chi^2_{{\rm inst},i}}_{\text{loudest dominates, usual for }N<1}
\qquad\text{versus}\qquad
\underbrace{\sum_{j\neq i}\chi^2_{{\rm inst},j}<\frac{\chi^2_{{\rm inst},i}}{25}-1}_{\text{loudest resolved, Eq.~\eqref{eq:resolve}}},
\label{eq:dominate}
\end{equation}
because faint binaries, which do not contribute to $N$, can still add more than $\chi^2_{{\rm inst},i}/25$.

\paragraph{Detection of the GW background.}
Detecting the GW background does not require any binary to dominate. Its signal-to-noise ratio is $\SNR=\Ogw/\sigO$, where $\sigO^{-2}$ is the stochastic term of Eq.~\eqref{eq:fishermaster} for $\xi=\Ogw$, Eq.~\eqref{eq:cramerrao}. At zero background $\Sigma=d^2\mathbf{1}$, and $C_{\rm bg}$ of Eq.~\eqref{eq:cbg} is proportional to $\Ogw$ with orthonormal modes $v_m$, so that
\begin{equation}
\SNR^2=\frac{\Ogw^2}{2}\operatorname{Tr}\!\left[\Big(\Sigma^{-1}\frac{\partial C_{\rm bg}}{\partial\Ogw}\Big)^{2}\right]
=\frac12\operatorname{Tr}\!\left[\Big(\frac{C_{\rm bg}}{d^2}\Big)^{2}\right]
=\frac12\sum_m k_m^2.
\label{eq:snrmodes}
\end{equation}
The strength of the leading mode, Eq.~\eqref{eq:km}, sums the contributions of all the binaries, $k_1\simeq\sum_j\chi^2_{{\rm inst},j}$. Keeping only this mode in Eq.~\eqref{eq:snrmodes} gives
\begin{equation}
\SNR^2\geq\frac{k_1^2}{2}\simeq\frac12\Big(\sum_j\chi^2_{{\rm inst},j}\Big)^2
\qquad\Longrightarrow\qquad
\SNR\gtrsim\frac{1}{\sqrt2}\sum_j\chi^2_{{\rm inst},j}.
\label{eq:k1sum}
\end{equation} The background is detected, $\SNR>5$, once $\sum_j\chi^2_{{\rm inst},j}\gtrsim7$, however the binaries share it.\footnote{The threshold $\SNR>5$ is that of a Fisher forecast. With a single mode it corresponds to about $3\sigma$, and $5\sigma$ requires $\sum_j\chi^2_{{\rm inst},j}\gtrsim25$, as for a single binary.} A resolved binary has $\chi^2_{{\rm inst},i}>25$, so that $\SNR\gtrsim18$ and the background is always detected first. A binary alone in its cell, with $\SNR\simeq\chi^2_{{\rm inst},i}/\sqrt2$, makes the background detectable without being resolved when
\begin{equation}
\underbrace{\chi^2_{{\rm inst},i}\gtrsim7}_{\text{GW background detected}}
\qquad\text{and}\qquad
\underbrace{\chi^2_{{\rm inst},i}<25}_{\text{binary not resolved}}.
\label{eq:lonebinary}
\end{equation}
This explains the forecasts for LLR after $60$ years at $3\,$mm (Figures~\ref{fig:psnr} and~\ref{fig:census}, Table~\ref{tab:results}). The GW background is detected with a probability of at least $50\%$ in every SMBH model, because the binaries of the resonance cell add up, Eq.~\eqref{eq:k1sum}. Single binaries are rarely resolved, because each must exceed the noise and all the others, Eq.~\eqref{eq:resolve}, even in the sparse SMBH models where $N<1$.

\paragraph{Comparison with other GW detectors.}
The criterion of Eq.~\eqref{eq:resolve} holds for any detector. What differs is how many other sources share the cell of a source, which sets the term $25\sum_{j\neq i}\chi^2_{{\rm inst},j}$ of the other sources in Eq.~\eqref{eq:resolve} (Table~\ref{tab:bands}). A chirp, the signal of a binary close to merger whose frequency rises quickly as its orbit shrinks, has a cell of width about $\sqrt{\dot f}$. In LVK it stays there a few hundredths of a second, while mergers occur minutes apart~\cite{LIGOScientific:2016aoc,KAGRA:2021duu}, and the massive binaries of LISA are as isolated. The other sources in this cell are a Poisson draw~\cite{Last:2017} of mean $N_{\rm bin}\ll1$, the merger rate times this time, so that
\begin{equation}
P\Big(\sum_{j\neq i}\chi^2_{{\rm inst},j}=0\Big)=e^{-N_{\rm bin}}\simeq1
\qquad\Longrightarrow\qquad
\chi^2_{{\rm tot},i}\simeq\chi^2_{{\rm inst},i}>25,
\label{eq:resolve-chirp}
\end{equation}
and chirps are resolved one by one against the instrumental noise. Sources that drift by less than one bin, such as the Galactic binaries of LISA and the SMBH binaries of PTAs, share Fourier bins of width $1/\Tobs$ and are confusion limited where $N>1$. This is the case for LISA below about $2\,$mHz~\cite{Bender:1997hs,Timpano:2005gm,Cornish:2017vip,Robson:2018ifk}, and for PTAs, where $N$ reaches thousands at the lowest frequencies~\cite{Ali-Haimoud:2026sbk} and searches for single binaries have placed only upper limits~\cite{NANOGrav:2023pdq,EPTA:2023gyr,Zhao:2025pgg}. The resonance cell of binary laser ranging, Eq.~\eqref{eq:linewidth}, is crossed by $N_{\rm cross}$ binaries, from several to thousands (Figure~\ref{fig:nperbin}), so that it is never empty, $e^{-N_{\rm cross}}\simeq0$. As for PTAs, the GW background is therefore detected before single binaries, but binary laser ranging lacks the sky resolution of a pulsar array and the anisotropy searches that probe the same sources~\cite{Gardiner:2023zzr,Lemke:2024cdu,NANOGrav:2023tcn,Chen:2026mid,Konstandin:2024fyo,Depta:2024ykq,Domcke:2025esw,Zaldarriaga:2026ubp}.

\section{Conclusions}
\label{sec:summary}
We have studied the prospects for probing supermassive black-hole binaries with lunar laser ranging and satellite laser ranging, taking GUEST as benchmark, using four SMBH models, three of them fitted to the NANOGrav 15-year data. We considered both their collective GW background and the individual binaries, accounting for the fluctuations between realisations of the population and for the evolution of the binaries during the observation. Populations that fit the nano-Hertz data equally well predict very different signals at micro-Hertz frequencies, so that binary laser ranging can constrain their mass distribution.

We quote all forecasts in terms of the effective precision $d$, the white-noise level per normal point, the average of the photon returns of one short observing run, that would give the same sensitivity as the real analysis (Section~\ref{sec:experiments}). It absorbs the model error, the part of the signal absorbed by fitting the lunar ephemeris, and the choice of detection threshold, so that it can be much larger than the measured precision of a normal point.

Over the $60$-year archive, LLR detects the GW background with a signal-to-noise ratio above $5$ in half of the posterior draws and universes, Eq.~\eqref{eq:psnr}, at an effective precision of a few centimetres for the models fitted to the PTA data and of a few millimetres for the astro-only prior (Figure~\ref{fig:psnr} and Table~\ref{tab:results}). The fitted models share the nano-Hertz amplitude but differ in how many binaries still radiate at the resonance, so that such a detection would probe the part of the chirp-mass function that the PTA data leave open. Over ten years, GUEST needs a few centimetres for the agnostic model and a centimetre or finer for the others. GUEST is more sensitive at equal time and precision, and it overtakes LLR if only the millimetre-level era of the lunar archive counts (Section~\ref{sec:llr_vs_guest}). These GUEST forecasts hold for any SLR mission with the same orbit and sampling, and depend on its precision and observation time only through $\Tobs^4/d^2$, Eq.~\eqref{eq:snr-d-scaling}.

Individual binaries are much harder to resolve, because the GW background of the same population hides them. Against ranging noise alone, $60$ years of LLR at an effective precision of $3\,$mm would have a sizeable chance of resolving a binary in every model. With the GW background included, this chance drops to the per-cent level or below in all models but the analytical one (Figure~\ref{fig:census} and Table~\ref{tab:results}). One GUEST satellite behaves in the same way at $1\,$cm, and at its reference precision of $10\,$cm it resolves almost no binary even against ranging noise alone. The GW background is therefore the more promising channel.

Reaching small effective precisions on real data is left for future work. It requires fitting the lunar ephemeris, or the satellite orbits, jointly with the GW background, including the tidal dissipation that can mimic it~\cite{Foster:2025csl}, modelling the noise of each station, and calibrating the detection threshold on simulated data. Characterising the SMBH binaries also prepares searches for GWs from new physics. Since the SMBH models predict very few resolvable SMBHB transients at the reference precision of GUEST, transient searches there would operate almost free of SMBHB events, although the unresolved GW background remains a source of noise. A GUEST-like SLR mission is therefore an interesting prospect for new-physics sources of micro-Hertz transients loud enough to be detected at that precision.

\acknowledgments

We thank Gabriele Franciolini for collaboration on the early stages of this work, and Diego Blas and Alberto Sesana for useful discussions. We also thank Hannah Middleton and Siyuan Chen for interesting discussion on the EPTA analyses. 
We acknowledge the use of Claude (Anthropic) and Codex (OpenAI) as research assistance tools for code development, plotting, data analysis, and text editing. All outputs of these tools were reviewed and verified by the authors, who take full responsibility for the scientific ideas, analysis choices, interpretation of the results, and the content of the manuscript.

A.J.I.'s research is funded by Tamkeen under the NYU Abu Dhabi Research Institute grant ADHPG-AD457.
   M.V. is funded by the European Union (ERC, HoloGW, Grant Agreement No. 101141909). S.T. is supported in part by the U.S. Department of Energy (DOE) under Contracts DE-SC0023522, DE-SC0010143, and No. 89243024CSC000002 (QuantISED Program). We acknowledge CERN TH Department for hospitality while this research was being carried out. M.V. also acknowledges financial support from Grant CEX2024-001451-M funded by 
 MICIU/AEI/10.13039/501100011033, from Grant No. PID2022-136224NB-C22 from the Spanish Ministry of Science, Innovation and Universities, and from Grant No. 2021-SGR-872 funded by the Catalan Government.

\appendix
\section*{Appendix}
\section{Population models}
\label{sec:model_details}

Each SMBH model enters the forecasts only through its merger-rate density $\dot n(\Mc,z;\theta)$, Eq.~\eqref{eq:rate-definition}. This appendix gives $\dot n$ for each model, the fit to the nano-Hertz data and the ecc$+$env corrections. Tables~\ref{tab:params} and~\ref{tab:params_chen} collect the priors and posteriors.

\subsection{Fitting the nano-Hertz spectrum}
\label{sec:ng15fit}

All fits use the free-spectrum posterior of the NANOGrav 15-year data~\cite{NANOGrav:2023gor}, which gives, in each frequency bin $f_k=k/T$ of the data span $T$, posterior samples of an independent timing-residual amplitude $\varrho_k$. A population $\theta$ predicts the ensemble mean, not the strain of one universe. It follows from Eq.~\eqref{eq:omega_master} by inverting the second of Eqs.~\eqref{eq:driftrealiser},
\begin{equation}
\big\langle\hc^{2}(f)\big\rangle_\theta=\frac{3H_0^{2}}{2\pi^{2}f^{2}}\,\big\langle\Ogw(f)\big\rangle_\theta,
\label{eq:hcmean}
\end{equation}
and gives in each bin the amplitude
\begin{equation}
\varrho_k^2(\theta)=\frac{\big\langle\hc^2(f_k)\big\rangle_\theta}{12\pi^2f_k^3\,T}.
\label{eq:rho_free}
\end{equation}
The likelihood is the product, over the lowest $14$ bins, of the density of the NG15 samples at this amplitude,
\begin{equation}
\mathcal L(\theta)=\prod_{k=1}^{14}p_k\big(\log_{10}\varrho_k(\theta)\big),
\label{eq:ng15like}
\end{equation}
with $p_k$ a Gaussian kernel density estimate of bin $k$. This form neglects the correlations between bins, and each step of a fit costs one evaluation of the GW background. We sample the posteriors with \texttt{emcee}~\cite{Foreman-Mackey:2012any}, separately for the circular and the ecc$+$env variant of each SMBH model, and the forecasts average over random draws of these chains.

\subsection{Agnostic model}
\label{sec:app_agnostic}

In the agnostic rate of Eq.~\eqref{eq:rate}~\cite{Middleton:2015oda}, $\dot n_0$ sets the rate density at the pivot mass $10^{7}\,\Msun$, $\alpha$ is the slope below the cutoff mass $M_\star$, and $\beta_z$ and $z_0$ set the redshift evolution. The five parameters have the flat priors of Table~\ref{tab:params}.

The data constrain this form less than its five parameters suggest. For circular binaries driven by GW emission the nano-Hertz spectrum is the power law $\hc\propto f^{-2/3}$, since the cutoff $M_\star\le10^{9}\,\Msun$ removes the binaries that reach their ISCO in the PTA band. The circular fit therefore fixes only the amplitude,
\begin{equation}
\hc^2(f)\;\propto\;\dot n_0\,\mathcal I(\alpha,M_\star,\beta_z,z_0)\;f^{-4/3},
\label{eq:agnostic_degeneracy}
\end{equation}
with
\begin{equation}
\mathcal I(\alpha,M_\star,\beta_z,z_0)=\int_0^{5}\!\dd z\,\frac{\dd V_c}{\dd z}\int\!\dd\log_{10}\Mc\;\frac{\dot n(\Mc,z;\theta)}{\dot n_0}\;t_{\rm res}\,A^{2}\,f^{4/3},
\label{eq:shapeintegral}
\end{equation}
independent of $f$. By Eqs.~\eqref{eq:ensembleamp} and~\eqref{eq:residence}, each binary enters $\mathcal I$ with the weight
\begin{equation}
t_{\rm res}\,A^{2}\;\propto\;\frac{\Mc^{5/3}}{\DL^{2}}\,(1+z)^{2/3}\,f^{-4/3},
\label{eq:loudness}
\end{equation}
so that $\mathcal I$ is the $\Mc^{5/3}$ moment of the chirp-mass function integrated out to $z=5$. Many light binaries and few heavy ones give the same nano-Hertz amplitude if they share $\dot n_0\mathcal I$, and only the micro-Hertz band separates them.

The posterior is therefore a thin layer around the surface on which $\dot n_0\mathcal I$ takes its NG15 value. Along it, $\dot n_0$ compensates any change of $\alpha$, $M_\star$, $\beta_z$ and $z_0$, so that each of them spans most of its prior (Table~\ref{tab:params}). The five medians need not lie on this surface, and then miss the NG15 amplitude, so that Figure~\ref{fig:cmf} shows the maximum-depth posterior draw instead. The ecc$+$env variant adds $\langle e_0\rangle$, $\kappa$ and $f_\star$ (Appendix~\ref{sec:eccenv}). Since the bend depends on chirp mass, the spectrum then carries some information on the mass distribution, but the three new parameters are only broadly constrained.

\begin{table}[t]
\centering
\renewcommand{\arraystretch}{1.3}
{\small
\begin{tabular}{@{}lccc@{}}
\toprule
Parameter & Prior & Agnostic & Analytical \\
\midrule
$\log_{10}\big(\dot n_0/{\rm Mpc^{-3}\,Gyr^{-1}}\big)$ & $[-20,\,3]$ & $-2.15^{+2.85}_{-5.76}$ & \\
$\alpha$ & $[-3,\,3]$ & $0.02^{+2.73}_{-2.74}$ & \\
$\log_{10}(M_\star/\Msun)$ & $[6,\,9]$ & $7.50^{+1.36}_{-1.33}$ & \\
$\beta_z$ & $[-2,\,7]$ & $2.49^{+4.12}_{-4.06}$ & \\
$z_0$ & $[0.2,\,5]$ & $2.61^{+2.12}_{-2.19}$ & \\
$\log_{10}p_{\rm BH}$ & $[-1.76,\,0.24]$ & & $-1.11^{+0.13}_{-0.12}$ \\
\midrule
$\langle e_0\rangle$ & $[0,\,0.95]$ & $0.37^{+0.28}_{-0.33}$ & $0.41^{+0.26}_{-0.36}$ \\
$\kappa$ & $[1,\,4.5]$ & $2.92^{+1.43}_{-1.71}$ & $2.85^{+1.49}_{-1.67}$ \\
$\log_{10}(f_\star/{\rm Hz})$ & $[-10,\,-6.5]$ & $-9.04^{+0.99}_{-0.80}$ & $-8.42^{+0.57}_{-1.41}$ \\
\bottomrule
\end{tabular}}
\caption{Priors and posteriors of the agnostic and analytical models. All priors are flat over the quoted ranges, and the last three are shared by the two ecc$+$env variants. Posteriors are medians with $90\%$ intervals, from the circular fits for the rate parameters and from the ecc$+$env fits for the last three rows. The efficiency $p_{\rm BH}$ is quoted in the normalisation of Eq.~\eqref{eq:omega_master} (see Appendix~\ref{sec:app_analytical}).}
\label{tab:params}
\end{table}

\subsection{Semi-empirical and astro-only models}
\label{sec:app_semiemp}

\paragraph{\texorpdfstring{Galaxies and their pairs.}{Galaxies and their pairs.}}
The semi-empirical model~\cite{Chen:2018znx} builds the merger rate $\dot n$ from the stellar-mass function $\Phi(M,z)$ of galaxies, the fraction $F_{\rm pair}$ of them in close pairs and the time $\tau$ a pair takes to merge, and then assigns black holes of mass $M_{\rm BH}$ through the bulge mass $f_{\rm bulge}M$. The galaxy stellar-mass function is a Schechter function whose normalisation and low-mass slope evolve linearly with redshift,
\begin{equation}
\begin{gathered}
\Phi(M,z)\equiv\frac{\dd n_{\rm gal}}{\dd\log_{10}M}=\ln 10\,\Phi_\star\left(\frac{M}{M_0}\right)^{1+\alpha_\Phi}e^{-M/M_0},
\\
\log_{10}\Phi_\star=\Phi_0+\Phi_I z,
\qquad
\alpha_\Phi=\alpha_0+\alpha_I z,
\end{gathered}
\label{eq:gsmf}
\end{equation}
in ${\rm Mpc^{-3}}$ per decade of the stellar mass $M$ of the primary galaxy. The pair fraction per mass ratio $q\le1$ and the merger time are power laws,
\begin{equation}
\frac{\dd F_{\rm pair}}{\dd q}=f_0\left(\frac{M}{10^{11}\Msun}\right)^{\alpha_f}(1+z)^{\beta_f}q^{\gamma_f},
\qquad
\tau=\tau_0\left(\frac{M}{0.4\,h^{-1}10^{11}\Msun}\right)^{\alpha_\tau}(1+z)^{\beta_\tau}q^{\gamma_\tau},
\label{eq:pairtau}
\end{equation}
with $h=0.7$ in the pivot of $\tau$. A pair merges after the time $\tau$, so that the merger rate is the density of pairs divided by $\tau$, Eq.~\eqref{eq:chen_explicit}. We place the merger at the redshift of the pair, whereas Ref.~\cite{Chen:2018znx} places it a time $\tau$ later. This neglects the cosmic evolution during $\tau$ and is accurate when $\tau$ is short compared with the age of the Universe.

\paragraph{Black holes.}
The bulge fraction of Eq.~(19) of Ref.~\cite{Chen:2018znx}, a fit to Ref.~\cite{Bernardi:2012mm},
\begin{equation}
f_{\rm bulge}(M)=
\begin{cases}
0.615, & \log_{10}(M/\Msun)\le10,\\[2pt]
0.615+\sqrt{6.9}\,x^{-3/2}e^{-3.45/x}, & x\equiv\log_{10}(M/\Msun)-10>0,
\end{cases}
\label{eq:bulgefrac}
\end{equation}
sets the black-hole mass through a relation of the type measured in Refs.~\cite{Kormendy:2013dxa,McConnell:2012hz},
\begin{equation}
M_{\rm BH}=M^{\rm BH}_\star\left(\frac{f_{\rm bulge}(M)\,M}{10^{11}\Msun}\right)^{\alpha_\star},
\qquad
q_{\rm BH}=q^{\alpha_\star},
\qquad
\Mc=M_{\rm BH}\,\frac{q_{\rm BH}^{3/5}}{(1+q_{\rm BH})^{1/5}},
\label{eq:mbhbulge}
\end{equation}
where both galaxies of a pair have the same bulge fraction. We assign the mean relation, so that its log-normal scatter $\varepsilon$~\cite{Chen:2018znx} stays in the chains with its prior but does not affect the GW background. Collecting the pairs of equal chirp mass gives the merger rate
\begin{equation}
\dot n(\Mc,z;\theta)=\int\!\dd M\!\int\!\dd q\;\frac{\Phi(M,z)}{M\ln10}\,\frac{\dd F_{\rm pair}}{\dd q}\,\frac{1}{\tau(M,z,q)}\;\delta_{\rm D}\big(\log_{10}\Mc-\log_{10}\Mc(M,q)\big),
\label{eq:chen_explicit}
\end{equation}
integrated over $10^{9}\le M/\Msun\le10^{12.5}$, $0.25\le q\le1$ and pairing redshifts up to $z=5$. The upper limit on the galaxy mass lies beyond the exponential cutoff $e^{-M/M_0}$ of Eq.~\eqref{eq:gsmf}, so that raising it leaves $\hc^2$ unchanged. The lower limit corresponds to the lightest black-hole binaries, of chirp mass a few $10^{5}\,\Msun$. Any lower limit between $10^{8}$ and $10^{10}\,\Msun$ gives the same $\hc^2$ to better than $1\%$ between $2\,$nHz and $3\,\mu$Hz, since each binary contributes in proportion to $\Mc^{5/3}$ and the GW background is carried by the heavy end.

\paragraph{Priors and the astro-only model.}
The seven parameters of the stellar-mass function and of the black-hole relation have split-normal priors, Gaussians whose width differs below and above their peak $x_0$,
\begin{equation}
p(x)\propto\exp\!\left[-\frac{(x-x_0)^2}{2\sigma_\pm^2}\right],
\qquad
\sigma_\pm=\frac{\Delta_\pm}{1.645},
\label{eq:splitnormal}
\end{equation}
with $\sigma_+$ for $x>x_0$ and $\sigma_-$ for $x<x_0$. They reproduce the asymmetric $90\%$ intervals $x_0{}^{+\Delta_+}_{-\Delta_-}$ of the extended model of Ref.~\cite{Chen:2018znx}, as adopted in Ref.~\cite{EPTA:2023xxk}. The pair fraction, the merger time and the scatter have flat priors (Table~\ref{tab:params_chen}). The ecc$+$env variant adds the eccentricity $e_t$ at decoupling and the hardening normalisation $\zeta_0$ of Ref.~\cite{Chen:2016kax} (Appendix~\ref{sec:eccenv}), eighteen parameters in all.

\begin{figure}[t]
\centering
\includegraphics[width=\textwidth]{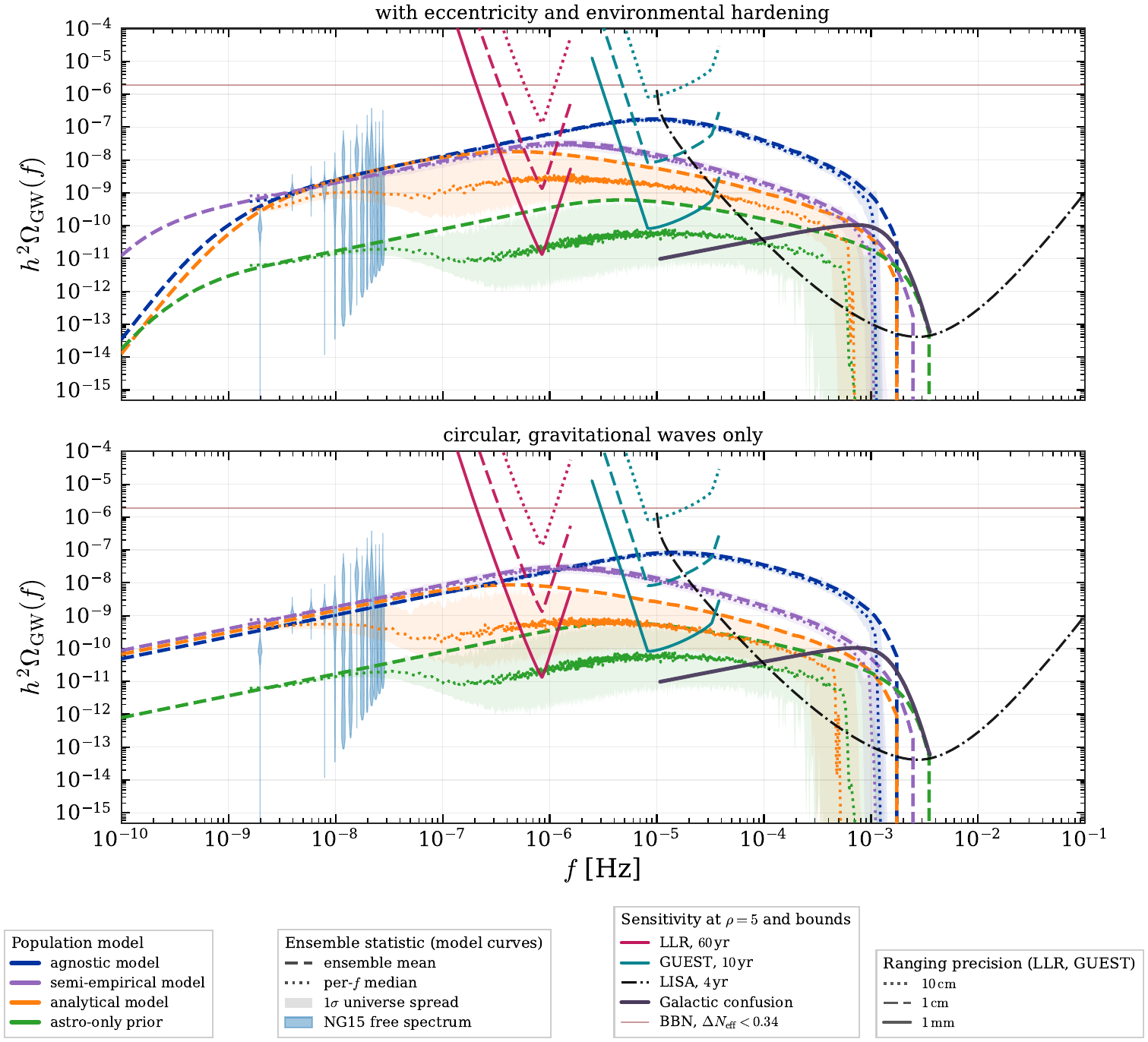}
\caption{The four SMBH models over the whole population, with no cut on $\Mc$, as in Figure~\ref{fig:two_medians}. Top: the ecc$+$env fits used throughout the paper. Bottom: the separate circular fits of the same NG15 free spectrum. The two fits are independent, so that their gap persists at the lunar resonance, where $\Senv\simeq E\simeq1$ in both. The astro-only prior has no circular fit and shows the same realisations in both panels.}
\label{fig:circ_eccenv}
\end{figure}

The astro-only model evaluates the same forward model on this prior, without the NG15 likelihood. It is the prediction of galaxy astronomy for the GW background~\cite{Chen:2018znx,EPTA:2023xxk,NANOGrav:2023hfp}. Fitting the NG15 data shifts three groups of parameters away from this prior (Table~\ref{tab:params_chen}). Mergers become faster, above all at high redshift (smaller $\tau_0$, more negative $\beta_\tau$), the pair fraction grows faster with redshift (larger $\beta_f$), and the black holes become heavier at fixed bulge mass (larger $M^{\rm BH}_\star$). The stellar-mass function stays close to its prior. Each of these shifts raises the GW background. Faster mergers and a larger pair fraction at high redshift raise the merger rate, $\dot n\propto F_{\rm pair}/\tau$ by Eq.~\eqref{eq:chen_explicit}, and heavier black holes raise the contribution of each binary, $\propto\Mc^{5/3}$ by Eq.~\eqref{eq:loudness}. The astro-only model therefore lies far below the semi-empirical one at micro-Hertz frequencies (Figure~\ref{fig:circ_eccenv}). Like the semi-empirical model, its ecc$+$env variant draws $e_t$ and $\zeta_0$ from the flat priors of Table~\ref{tab:params_chen}.

\begin{table}[t]
\centering
\renewcommand{\arraystretch}{1.3}
{\small
\begin{tabular}{@{}llcc@{}}
\toprule
Parameter & Role & Prior (astro-only) & NG15 posterior \\
\midrule
\multicolumn{4}{@{}l}{\textbf{Stellar-mass function}, Eq.~\eqref{eq:gsmf}}\\
$\Phi_0$ & log normalisation at $z=0$ & $-2.77^{+0.27}_{-0.29}$ & $-2.71^{+0.26}_{-0.28}$ \\
$\Phi_I$ & its redshift slope & $-0.27^{+0.23}_{-0.21}$ & $-0.18^{+0.21}_{-0.22}$ \\
$\log_{10}(M_0/\Msun)$ & characteristic mass & $11.24^{+0.20}_{-0.17}$ & $11.30^{+0.19}_{-0.18}$ \\
$\alpha_0$ & low-mass slope at $z=0$ & $-1.24^{+0.16}_{-0.16}$ & $-1.24^{+0.16}_{-0.16}$ \\
$\alpha_I$ & its redshift slope & $-0.03^{+0.16}_{-0.14}$ & $-0.02^{+0.16}_{-0.14}$ \\
\multicolumn{4}{@{}l}{\textbf{Pair fraction}, Eq.~\eqref{eq:pairtau}}\\
$f_0$ & normalisation & $[0.01,\,0.05]$ & $0.036^{+0.013}_{-0.021}$ \\
$\alpha_f$ & mass slope & $[-0.5,\,0.5]$ & $0.09^{+0.37}_{-0.53}$ \\
$\beta_f$ & redshift slope & $[0,\,2]$ & $1.41^{+0.54}_{-1.18}$ \\
$\gamma_f$ & mass-ratio slope & $[-0.2,\,0.2]$ & $-0.01^{+0.19}_{-0.18}$ \\
\multicolumn{4}{@{}l}{\textbf{Merger time}, Eq.~\eqref{eq:pairtau}}\\
$\tau_0\,[{\rm Gyr}]$ & normalisation & $[0.1,\,10]$ & $1.14^{+6.44}_{-1.00}$ \\
$\alpha_\tau$ & mass slope & $[-0.5,\,0.5]$ & $-0.15^{+0.57}_{-0.32}$ \\
$\beta_\tau$ & redshift slope & $[-3,\,1]$ & $-2.29^{+2.08}_{-0.65}$ \\
$\gamma_\tau$ & mass-ratio slope & $[-0.2,\,0.2]$ & $0.01^{+0.17}_{-0.19}$ \\
\multicolumn{4}{@{}l}{\textbf{Black holes}, Eq.~\eqref{eq:mbhbulge}}\\
$\log_{10}(M^{\rm BH}_\star/\Msun)$ & mass at $M_{\rm bulge}=10^{11}\Msun$ & $8.17^{+0.35}_{-0.32}$ & $8.34^{+0.33}_{-0.33}$ \\
$\alpha_\star$ & slope & $1.01^{+0.08}_{-0.10}$ & $1.00^{+0.08}_{-0.10}$ \\
$\varepsilon$ & scatter (not used, see text) & $[0.2,\,0.5]$ & $0.35^{+0.14}_{-0.14}$ \\
\multicolumn{4}{@{}l}{\textbf{Eccentricity and environment}, Eq.~\eqref{eq:ft}}\\
$e_t$ & eccentricity at decoupling & $[0.01,\,0.99]$ & $0.50^{+0.45}_{-0.43}$ \\
$\log_{10}\zeta_0$ & hardening normalisation & $[-2,\,2]$ & $0.01^{+1.77}_{-1.87}$ \\
\bottomrule
\end{tabular}}
\caption{Priors and posteriors of the semi-empirical model, whose prior is the astro-only model. Numbers with errors are split-normal priors (Appendix~\ref{sec:app_semiemp}), given by their peak and $90\%$ interval, from the extended model of Ref.~\cite{Chen:2018znx} as adopted in Ref.~\cite{EPTA:2023xxk}, and square brackets are flat priors. Posteriors are medians with $90\%$ intervals, from the circular fit. The last two rows do not enter the likelihood and reproduce their flat priors (Appendix~\ref{sec:eccenv}).}
\label{tab:params_chen}
\end{table}

\subsection{Analytical model}
\label{sec:app_analytical}

\paragraph{\texorpdfstring{Haloes.}{Haloes.}}
The analytical model starts from the abundance and merger rate of dark-matter haloes~\cite{Ellis:2023dgf,Raidal:2026ezm,Volonteri:2010wz,Bromm:2002hb}, with the Sheth--Tormen forms below, as in the public code of Ref.~\cite{Raidal:2026ezm}, where Ref.~\cite{Ellis:2023dgf} uses the Press--Schechter ones. It is computed, and fitted to the nano-Hertz data, entirely in the Planck 2018 cosmology~\cite{Planck:2018vyg}, with $h=0.674$, $\Omega_m=0.315$, $\Omega_b=0.0493$, $n_s=0.965$ and $\sigma_8=0.811$. The linear power spectrum $P(k)\propto k^{n_s}T^2(k)$, with the transfer function of Ref.~\cite{Eisenstein:1997ik}, sets the variance of the density field smoothed over a sphere of mass $M=4\pi\bar\rho_mR^3/3$,
\begin{equation}
S(M)\equiv\sigma^2(M)=\frac{1}{2\pi^2}\int_0^\infty\dd k\,k^2P(k)\,W^2(kR),
\qquad
W(x)=\frac{3(\sin x-x\cos x)}{x^3}.
\label{eq:sigmaM}
\end{equation}
A region collapses into a halo once its linear overdensity reaches $\delta_c(z)\simeq1.686/D(z)$, with $D$ the growth factor normalised to unity today. The overdensity performs a random walk in $S$, and the rate at which it first crosses this barrier gives the halo mass function of Ref.~\cite{Sheth:1999mn}, with $a=0.8$,
\begin{equation}
\begin{gathered}
\frac{\dd n}{\dd\ln M}=\bar\rho_m\,f_{\rm ST}\big(\delta_c(z),S\big)\left|\frac{\dd S}{\dd M}\right|,
\\
f_{\rm ST}(\delta,S)=0.115\,\frac{\delta}{S^{3/2}}\,e^{-0.4\,\delta^2/S}\left[1+1.07\left(\frac{\delta^2}{S}\right)^{-0.3}\right].
\end{gathered}
\label{eq:st}
\end{equation}
A halo of mass $M$ merges into one of mass $M_0>M$ at the extended Press--Schechter rate~\cite{Press:1973iz,Bond:1990iw,Lacey:1993fec}, here with the moving barrier of ellipsoidal collapse~\cite{Sheth:1999su}, $B(\delta,S)=\sqrt{0.707}\,\delta\,\big[1+0.485\,(0.707\,\delta^2/S)^{-0.615}\big]$,
\begin{equation}
\begin{split}
\frac{\dd^2P}{\dd M_0\,\dd t}={}&\frac{1}{\sqrt{2\pi}}\,\frac{\big[1+(0.707\,\nu)^{-0.3}\big]\big[1+(0.8\,\nu_0)^{-0.3}\big]}{\big[1+(0.707\,\nu_0)^{-0.3}\big]\big[1+(0.8\,\nu)^{-0.3}\big]}\left[\frac{S}{S_0(S-S_0)}\right]^{3/2}
\\
&\times e^{-0.4(\nu_0-\nu)}\left|\frac{\partial B}{\partial t}\right|_{S_0}\left|\frac{\dd S_0}{\dd M_0}\right|,
\end{split}
\label{eq:eps_progenitor}
\end{equation}
with $S=S(M)$, $S_0=S(M_0)$, the peak heights $\nu=\delta_c^2/S$ and $\nu_0=\delta_c^2/S_0$ (not frequencies), and $\partial B/\partial t$ taken through $\delta_c(z)$ at fixed $S_0$. The two values $a=0.8$ and $a=0.707$ of Eqs.~\eqref{eq:st} and~\eqref{eq:eps_progenitor} are those of the code of Ref.~\cite{Raidal:2026ezm}. Two haloes of masses $M_1$ and $M_2$ then merge, per unit volume and per decade of each mass, at the rate
\begin{equation}
R_{\rm hh}(M_1,M_2,z)=(\ln10)^2\,\frac{\dd n}{\dd\ln M}\bigg|_{M_p}\,M_0\,\frac{\dd^2P}{\dd M_0\,\dd t}\bigg|_{M_p\to M_0},
\label{eq:halohalorate}
\end{equation}
with $M_p=\min(M_1,M_2)$ and $M_0=M_1+M_2$, the abundance of the lighter halo times the probability per unit time that it joins a halo of the combined mass.\footnote{Strictly, the factor $M_0$ of Eq.~\eqref{eq:halohalorate} should be the mass $M_0-M_p$ of the heavier halo, which turns the density per unit $M_0$ of Eq.~\eqref{eq:eps_progenitor} into a density per decade of the heavier halo. Our factor weights mergers of comparable haloes up to twice as much as those of unequal ones. Since $p_{\rm BH}$ is fitted to the NG15 data, the correction would raise $\log_{10}p_{\rm BH}$ by $0.1$ and the GW background at the lunar and GUEST lines by a few \%, and we neglect it.}

\paragraph{\texorpdfstring{Black holes in haloes.}{Black holes in haloes.}}
We relate black holes to haloes as Refs.~\cite{Ellis:2023dgf,Raidal:2026ezm} do, a motivated but not unique choice. A halo of mass $M_h$ hosts a galaxy of stellar mass $M_{\rm gal}$, given by the stellar-to-halo relation of Ref.~\cite{Girelli:2020goz} calibrated up to $z=4$. The galaxy hosts a black hole following the fit of Ref.~\cite{Reines:2015nyy} to local elliptical galaxies and classical bulges with dynamically measured black-hole masses, which describes the inactive galaxies that make up most of the local population~\cite{Ellis:2023dgf},
\begin{equation}
\log_{10}\frac{M_{\rm BH}}{\Msun}=a_{\rm BH}+b_{\rm BH}\log_{10}\frac{M_{\rm gal}}{10^{11}\Msun},
\qquad
\frac{M_{\rm gal}}{M_h}=\frac{2\mathcal A_\star(z)}{(M_h/M_a)^{-\beta_\star(z)}+(M_h/M_a)^{\gamma_\star(z)}},
\label{eq:mbh_halo}
\end{equation}
with
\begin{equation}
\begin{gathered}
a_{\rm BH}=8.95,
\qquad
b_{\rm BH}=1.40,
\qquad
\sigma_{\rm BH}=0.47,
\\
\mathcal A_\star(z)=0.046\,(1+z)^{-0.38},
\qquad
\log_{10}\frac{M_a}{\Msun}=11.79+0.2\,z,
\\
\beta_\star(z)=0.043\,z+0.92,
\qquad
\gamma_\star(z)=0.709\,(1+z)^{-0.18}.
\end{gathered}
\label{eq:mbh_halo_consts}
\end{equation}
The slope of $\beta_\star$ is that of the reference fit of Ref.~\cite{Girelli:2020goz} and its intercept that of their fit with intrinsic scatter. The stellar fraction peaks near $M_a$, so that galaxies and their black holes are lightest, relative to their haloes, in the lightest and the heaviest haloes. The fit of Ref.~\cite{Reines:2015nyy} to active galaxies gives black holes thirty times lighter at $M_{\rm gal}=10^{11}\,\Msun$ and barely reaches the NG15 amplitude, even with ${p_{\rm BH}=1}$~\cite{Ellis:2023dgf}. On the other hand, dynamical measurements favour heavy black holes, which biases Eq.~\eqref{eq:mbh_halo} upwards~\cite{Shankar:2016yrf}, and both equations are used up to $z=5$, beyond their calibration. Since $p_{\rm BH}$ is fitted to the NG15 amplitude, these choices change the forecasts not through the number of mergers but through the masses of the merging black holes. The black-hole merger rate is the halo merger rate weighted by the probability that each halo hosts a black hole of the given mass,
\begin{equation}
\begin{split}
\frac{\dd^2\dot n_{\rm BH}}{\dd\log_{10}m_1\,\dd\log_{10}m_2}=p_{\rm BH}\int\!\dd\log_{10}M_1\!\int\!\dd\log_{10}M_2\;&R_{\rm hh}(M_1,M_2,z)
\\
&\times\mathcal N\big(\log_{10}m_1\,\big|\,M_1\big)\,\mathcal N\big(\log_{10}m_2\,\big|\,M_2\big),
\end{split}
\label{eq:bhrate}
\end{equation}
where $\mathcal N$ is the Gaussian distribution of $\log_{10}M_{\rm BH}$ of width $\sigma_{\rm BH}$ around Eq.~\eqref{eq:mbh_halo}, and the double integral over $\log_{10}M_1$ and $\log_{10}M_2$, between $10^{10}$ and $10^{18}\,\Msun$, is evaluated by quasi-Monte Carlo. The integrand is averaged over $2048$ points of a Sobol sequence~\cite{Sobol:1967}, a deterministic sequence that fills the square of the two masses more evenly than random points, so that the average converges faster. We neglect the delay between the merger of two haloes and that of their black holes, so that the black holes merge at the redshift $z$ of Eq.~\eqref{eq:halohalorate}, as the galaxy pairs of the semi-empirical model merge at the redshift of the pair (Appendix~\ref{sec:app_semiemp}). Collecting the pairs of equal chirp mass, with the symmetric mass ratio $\eta=m_1m_2/(m_1+m_2)^2$ and $m_1\ge m_2$, gives
\begin{equation}
\frac{\dd\dot n}{\dd\log_{10}\Mc}
=\int_0^{1/4}\frac{\dd\eta}{\ln10\;\eta\sqrt{1-4\eta}}\,
\frac{\dd^2\dot n_{\rm BH}}{\dd\log_{10}m_1\,\dd\log_{10}m_2}\bigg|_{m_{1,2}(\Mc,\eta)}.
\label{eq:chirpcollect}
\end{equation}
The only free parameter is the efficiency $p_{\rm BH}$, on which the rate depends linearly, so that the chain of Eqs.~\eqref{eq:sigmaM}--\eqref{eq:bhrate} is computed once and rescaled at every step of the fit. Both fits give $p_{\rm BH}<1$, with the circular value of Table~\ref{tab:params} and $\log_{10}p_{\rm BH}=-0.79$ for the ecc$+$env fit.\footnote{The NG15 chain of this model used a spectral kernel four times larger than that of Eq.~\eqref{eq:omega_master} and a rate per $\ln\Mc$ instead of per decade, so that its efficiency is $\ln10/4$ times the one we quote and use. These conversions do not depend on frequency and leave the spectra unchanged. They map the flat prior of the chain, $-2\le\log_{10}p_{\rm BH}\le0$, onto the range of Table~\ref{tab:params}.}

The resulting chirp-mass function is the flattest of the four and extends to several $10^{10}\,\Msun$ (Figure~\ref{fig:cmf}). Binaries heavier than about $2\times10^{9}\,\Msun$ merge before reaching micro-Hertz frequencies, so that this model has the fewest binaries per frequency bin of the three fitted SMBH models. Its ecc$+$env variant adds $\langle e_0\rangle$, $\kappa$ and $f_\star$ with the priors of the agnostic model.

\subsection{Eccentricity and environmental hardening}
\label{sec:eccenv}

\paragraph{Environmental bend.}
At the lowest PTA frequencies a binary still exchanges energy with its host. Stars that scatter off it and the surrounding gas extract energy and angular momentum from its orbit, which therefore shrinks, or hardens, faster than by GW emission alone. This shortens its residence time per logarithmic frequency and bends the spectrum below a characteristic frequency. The prescriptions of Refs.~\cite{Chen:2016kax} and~\cite{Ellis:2023dgf} both multiply the residence time of Eq.~\eqref{eq:residence} by the suppression of Eq.~\eqref{eq:Senv},
\begin{equation}
\begin{gathered}
\Senv(\Mc,z,f)=\frac{1}{1+\big[f_{\rm bend}(\Mc)/f_r\big]^{\kappa}},
\\
f_{\rm bend}(\Mc)=f_\star\left(\frac{\Mc}{10^9\Msun}\right)^{-2/5},
\qquad
f_r=(1+z)f.
\end{gathered}
\label{eq:Senv_app}
\end{equation}
Here $f_\star$ is the bend frequency of a binary of chirp mass $10^9\,\Msun$, the rest-frame frequency below which the environment hardens it faster than GW emission, so that its $\Senv$ equals $1/2$ at $f_r=f_\star$. Lighter binaries bend at higher frequencies. The agnostic and analytical models fit $f_\star$, and the other two derive it from Eq.~\eqref{eq:ft}. An environmental hardening time $t_{\rm env}\propto\Mc^{\mu}f_r^{\lambda}$, added in inverse to the GW time $t_{\rm GW}\propto\Mc^{-5/3}f_r^{-8/3}$, gives
\begin{equation}
\Senv=\frac{1}{1+t_{\rm GW}/t_{\rm env}},
\qquad
\kappa=\frac{8}{3}+\lambda,
\qquad
f_{\rm bend}\propto\Mc^{-\beta},
\qquad
\beta=\frac{\mu+5/3}{\kappa}.
\label{eq:kappabeta}
\end{equation}
Three-body scattering off stars of fixed density $\rho$ and velocity dispersion $\sigma$~\cite{Quinlan:1996vp,Sesana:2006xw}, ${\dd a}/{\dd t}=-HG\rho a^2/\sigma$, has $t_{\rm env}\propto a^{-1}\propto\Mc^{-1/3}f_r^{2/3}$, hence $\kappa=10/3$ and $\beta=2/5$, the mass exponent of Eq.~\eqref{eq:Senv} and the value $\beta_{\rm env}=0.4$ of Ref.~\cite{Ellis:2023dgf}.

\paragraph{The bend in the fits.}
The agnostic and analytical models fit $\kappa$ and $f_\star$ directly, with $\beta=2/5$ fixed. Their $\kappa$ posteriors span most of the flat prior between $1$ and $4.5$, and the scattering value $10/3$ lies within the $90\%$ interval of either (Table~\ref{tab:params}). The semi-empirical and astro-only models keep $\kappa=10/3$ and derive the bend from the eccentricity $e_t$ at decoupling and the hardening normalisation $\zeta_0$, as in Ref.~\cite{Chen:2016kax},
\begin{equation}
\begin{gathered}
f_\star=n_{\rm peak}(e_t)\,(0.356\,{\rm nHz})\left[\frac{\zeta_0}{F(e_t)}\right]^{3/10},
\qquad
n_{\rm peak}(e)=\max\big[2,(1-e^2)^{-3/2}\big],
\\
F(e)=\frac{1+\tfrac{73}{24}e^2+\tfrac{37}{96}e^4}{(1-e^2)^{7/2}},
\end{gathered}
\label{eq:ft}
\end{equation}
where $F(e)$ is the enhancement of GW emission by eccentricity~\cite{Peters:1963ux,Peters:1964zz}, $n_{\rm peak}$ is the harmonic of peak emission in the prescription of Ref.~\cite{Chen:2016kax}, and the stellar density and velocity dispersion of Ref.~\cite{Chen:2016kax} are held at their reference values. A larger eccentricity makes GW emission more efficient and lowers the bend, although above $e_t\simeq0.6$ the shift of power to higher harmonics moves it back up. A denser stellar environment keeps the binary coupled up to higher frequencies. Our NG15 fit of the semi-empirical model uses the circular spectrum, so that $e_t$ and $\zeta_0$ keep their flat priors (Table~\ref{tab:params_chen}).\footnote{A refit with the bend shifts the other parameters by less than $0.2\sigma$ and raises the GW background by a few per cent at the lunar resonance and by about $40\%$ at the GUEST line.}

\paragraph{Harmonics of eccentric binaries.}
An eccentric binary radiates more power than a circular one of the same period, and at higher harmonics. The semi-empirical and astro-only models keep eccentricity only in the position of the bend, through the eccentricity $e_t$ at decoupling of Eq.~\eqref{eq:ft}. The agnostic and analytical models include this redistribution~\cite{Raidal:2024odr}, which multiplies the spectrum by
\begin{equation}
E\big(f,\langle e_0\rangle\big)=\sum_{n=1}^{10}\left(\frac{2}{n}\right)^{2/3}\int_0^1\dd e\;P(e\,|\,f/n,\langle e_0\rangle)\,\frac{g(n,e)}{F(e)},
\label{eq:eharm}
\end{equation}
where $F(e)$ is the enhancement factor of Eq.~\eqref{eq:ft}, the total power of an eccentric binary in units of the circular value at the same period, and the power radiated in its $n$-th harmonic of the orbital frequency, in the same units, is~\cite{Peters:1963ux}
\begin{equation}
\begin{split}
g(n,e)={}&\frac{n^4}{32}\Big\{\big[J_{n-2}(ne)-2eJ_{n-1}(ne)+\tfrac{2}{n}J_n(ne)+2eJ_{n+1}(ne)-J_{n+2}(ne)\big]^2
\\
&+(1-e^2)\big[J_{n-2}(ne)-2J_n(ne)+J_{n+2}(ne)\big]^2+\frac{4}{3n^2}J_n^2(ne)\Big\},
\end{split}
\label{eq:gne}
\end{equation}
with $J_k$ the Bessel functions of the first kind. Summed over all harmonics, $\sum_n g(n,e)=F(e)$, so that $g(n,e)/F(e)$ is the fraction of the power of a binary that goes into its $n$-th harmonic. Only this fraction enters Eq.~\eqref{eq:eharm}, because the energy that a binary radiates while its orbital frequency crosses a given interval is the orbital energy it loses there, which by Kepler's third law depends on the orbital frequency alone and not on the eccentricity. An eccentric binary radiates $F(e)$ times more power than a circular one but also crosses the interval $F(e)$ times faster, so that it releases the same energy there, which is what the energy argument behind Eq.~\eqref{eq:omega_master} counts, and its eccentricity only moves this energy from the second harmonic to the others.

The eccentricities of the binaries are specified at the reference orbital frequency $f_0=2\,$nHz. We call $e_0$ the eccentricity of a binary when its orbital frequency equals $f_0$, and take for it the probability density
\begin{equation}
P_0(e_0)=(\gamma+1)\,e_0^{\gamma},
\qquad
\gamma=-\frac{1-2\langle e_0\rangle}{1-\langle e_0\rangle},
\label{eq:pe0}
\end{equation}
whose mean $\langle e_0\rangle$ is a parameter of the fit (Table~\ref{tab:params}). These $e_0$ and $f_0$ refer to the SMBH binaries and should not be confused with the eccentricity $e_0$ of the unperturbed lunar orbit in Appendix~\ref{sec:fisherformalism}. Each binary then evolves under GW emission along the trajectory~\cite{Peters:1964zz}
\begin{equation}
f_b\propto h(e)=(1-e^2)^{3/2}e^{-18/19}\big(304+121e^2\big)^{-1305/2299},
\label{eq:htraj}
\end{equation}
which relates its orbital frequency $f_b$ to its eccentricity $e$. A binary found at the orbital frequency $f_b$ with eccentricity $e$ therefore had the eccentricity $e_0$ given by $h(e_0)=(f_0/f_b)\,h(e)$ at the reference frequency, and the probability density of $e$ among the binaries of orbital frequency $f_b$ follows from Eq.~\eqref{eq:pe0} by this change of variable,
\begin{equation}
P(e\,|\,f_b,\langle e_0\rangle)=\left|\frac{\dd e_0}{\dd e}\right|P_0(e_0).
\label{eq:pefb}
\end{equation}
Equation~\eqref{eq:eharm} takes it at $f_b=f/n$, since the $n$-th harmonic observed at the GW frequency $f$ comes from the binaries of orbital frequency $f/n$. The eccentricity decreases as the binary climbs in frequency, so that $E$ removes power at the lowest frequencies and tends to unity above them. Equation~\eqref{eq:eharm} makes two approximations, since the sum stops at the harmonic $n=10$, which misses part of the power of the most eccentric binaries and lowers $E$ by about $11\%$ at $1\,$nHz, and $f_b$ is the observed orbital frequency, so that the eccentricity of a binary at redshift $z$ is read at an orbital frequency $1+z$ times lower than its own, where it was larger. Both approximations change $E$ only where it differs from unity, in the nano-Hertz band of the fit, and leave the micro-Hertz band untouched, where $E\simeq1$.

\paragraph{Effect at micro-Hertz frequencies.}
The analytical, semi-empirical and astro-only models apply their corrections to every posterior draw. The universes of the agnostic model are drawn from the circular merger rate of its five rate parameters, and its eccentricity and environment enter them through a single function of frequency, the ratio of the ecc$+$env to the circular ensemble-mean spectrum of Eq.~\eqref{eq:omega_master} at the same rate parameters,
\begin{equation}
R(f)=\frac{\int\dd z\int\dd\log_{10}\Mc\;K(\Mc,z,f)\,\Senv(\Mc,z,f)}{\int\dd z\int\dd\log_{10}\Mc\;K(\Mc,z,f)}\;E\big(f,\langle e_0\rangle\big),
\label{eq:renv_agnostic}
\end{equation}
with $K=(\dd V_c/\dd z)\,\dot n\,t_{\rm res}A^2$ the integrand of Eq.~\eqref{eq:omega_master} without $\Senv$, so that the first factor is the average of $\Senv$ over the binaries that radiate at $f$, each weighted by its contribution to the GW background. We compute $R$ once, at the maximum-depth draw, and multiply the spectrum of every draw of the eight-parameter chain by it. The circular variants are the limit $f_\star\to0$ and $\langle e_0\rangle\to0$, where $\Senv=E=1$. Both effects are confined to the nano-Hertz band. The population-averaged $\Senv$ rises from $0.136$ at $1\,$nHz to $0.9995$ at the lunar resonance, and $E$ stays within $0.3\%$ of unity above $0.3\,\mu$Hz. The circular and ecc$+$env variants of an SMBH model therefore differ at micro-Hertz frequencies only through their separately fitted posteriors (Figure~\ref{fig:circ_eccenv}).

\section{Tidal response and the Fisher information}
\label{sec:fisherformalism}

This appendix shows how a GW changes the Earth--Moon distance, following Refs.~\cite{Foster:2025nzf,Foster:2025csl}, and how this change gives the residual of a single binary, Eq.~\eqref{eq:deltar_census}, and the sensitivity $\sigO(\nu;\Tobs)$ of Eq.~\eqref{eq:fisheromega}.

\subsection{\texorpdfstring{The linearised response}{The linearised response}}
\label{sec:appB_linear}

\paragraph{Linearised Gauss equations.}
We write each of the six osculating elements of Section~\ref{sec:gauss}, $\Upsilon^{\alpha}=(p,e,\iota,\Omega,\omega,\vartheta)$, as its value on the unperturbed Keplerian orbit plus a small perturbation caused by the GW, $\Upsilon^{\alpha}=\Upsilon^{\alpha}_0+\Upsilon^{\alpha}_1$. The Gauss equations~\eqref{eq:gauss} have the structure
\begin{equation}
\dot\Upsilon^{\alpha}=\delta^{\alpha\vartheta}\sqrt{\frac{GM}{p^{3}}}\,D^{2}+g^{\alpha}_{r}\,\mathcal A_r+g^{\alpha}_{\theta}\,\mathcal A_\theta+g^{\alpha}_{z}\,\mathcal A_z,
\label{eq:gauss_structure}
\end{equation}
where the first term is the Keplerian advance of the true anomaly of Eq.~\eqref{eq:kepler}, present only in the equation for $\vartheta$, and $g^{\alpha}_{r}$, $g^{\alpha}_{\theta}$ and $g^{\alpha}_{z}$ are the factors that multiply the three components of the tidal acceleration in the equation for $\dot\Upsilon^{\alpha}$, functions of the elements read off Eq.~\eqref{eq:gauss}. The three components are taken along the unit vectors of cylindrical coordinates centred on the Earth, with the $z$ axis perpendicular to the orbital plane, at the position of the orbiting body. With $\hat x$ along the pericentre, as in Section~\ref{sec:gauss}, these unit vectors are
\begin{equation}
\hat r=(\cos\vartheta,\sin\vartheta,0),
\qquad
\hat\theta=(-\sin\vartheta,\cos\vartheta,0),
\qquad
\hat z=\hat r\times\hat\theta=(0,0,1),
\label{eq:triad_app}
\end{equation}
as in Eq.~\eqref{eq:triad} of the main text. The radial direction $\hat r$ points from the Earth to the body, and $\mathcal A_r$ pushes the body towards or away from the Earth. The azimuthal direction $\hat\theta$ is $\hat r$ turned by $90^\circ$ within the orbital plane, in the sense of the motion. The velocity of the body is $\dot r\,\hat r+r\dot\vartheta\,\hat\theta$, so that $\hat\theta$ carries its motion around the Earth, and on a circular orbit, where $\dot r=0$, the body moves along $\hat\theta$. The azimuthal acceleration $\mathcal A_\theta$ therefore pushes the body forwards or backwards along its orbit. It is the only component whose torque about the Earth, $\vec r\times\vec{\mathcal A}$, has a part along the angular momentum, $r\,\mathcal A_\theta\,\hat z$, and hence the only one that changes the magnitude $\sqrt{GMp}$ of the angular momentum. The out-of-plane direction $\hat z$ is perpendicular to the orbital plane and parallel to the angular momentum, $\vec r\times\dot{\vec r}=r^2\dot\vartheta\,\hat z$, and $\mathcal A_z$ pushes the body out of this plane. Its torque, $-r\,\mathcal A_z\,\hat\theta$, is perpendicular to the angular momentum and rotates it, which tilts and turns the orbital plane, through $\iota$, $\Omega$ and $\omega$, without changing the size or the shape of the ellipse. The equation for $\dot p$, for instance, contains only the azimuthal acceleration, so that $g^{p}_{\theta}=2\sqrt{p^{3}/GM}/D$ and $g^{p}_{r}=g^{p}_{z}=0$. To first order in the perturbation and in the strain, Eq.~\eqref{eq:gauss_structure} becomes
\begin{equation}
\dot\Upsilon^{\alpha}_1=F_0^{\alpha\beta}(t)\,\Upsilon^{\beta}_1+F^{\alpha}_{1\,ij}(t)\,\ddot h^{ij}(t),
\label{eq:linearised}
\end{equation}
where $F_0^{\alpha\beta}$, the derivative of the Keplerian term with respect to $\Upsilon^{\beta}$ on the unperturbed orbit, describes how a perturbation of one element feeds into the others. It is non-zero only in the row of $\vartheta$, since the Keplerian rate of $\vartheta$ is the only one that depends on the elements. The second term is the forcing per unit $\ddot h^{ij}$, which follows from $\mathcal A_k=\tfrac12\,\ddot h_{ij}\,r^j\,\hat k^i$ for $k=r,\theta,z$,
\begin{equation}
F^{\alpha}_{1\,ij}=\frac{r}{2}\left[g^{\alpha}_{r}\,\hat r_i+g^{\alpha}_{\theta}\,\hat\theta_i+g^{\alpha}_{z}\,\hat z_i\right]\hat r_j,
\label{eq:forcing}
\end{equation}
evaluated on the unperturbed orbit, with $r=p_0/D$. Without forcing a perturbation evolves as $\Upsilon_1(t)=\Phi(t)\,\Upsilon_1(0)$, with the fundamental matrix
\begin{equation}
\dot\Phi=F_0\,\Phi,\qquad\Phi(0)=I,
\label{eq:fundamental}
\end{equation}
which differs from the identity only in the row of $\vartheta$, since $F_0$ vanishes outside this row. Equation~\eqref{eq:fundamental} gives $\dot\Phi_{\alpha\beta}=0$ for $\alpha\neq\vartheta$, so that without forcing the perturbations of $p$, $e$, $\iota$, $\Omega$ and $\omega$ stay constant and only that of $\vartheta$ evolves. The entries of this row follow from the mean anomaly $\ell$ introduced below Eq.~\eqref{eq:kepler}, an angle that grows uniformly in time and equals the true anomaly $\vartheta$ at pericentre and apocentre. It advances at the mean motion $\dot\ell=2\pi/P_{\rm orb}$, fixed by Kepler's third law, while the true anomaly advances faster than $\ell$ near pericentre and slower near apocentre, as Eq.~\eqref{eq:kepler} gives
\begin{equation}
\dot\ell=\frac{2\pi}{P_{\rm orb}}=\sqrt{\frac{GM}{p^{3}}}\left(1-e^{2}\right)^{3/2},
\qquad
\frac{\dd\vartheta}{\dd\ell}=\frac{\dot\vartheta}{\dot\ell}=\frac{D^{2}}{\left(1-e^{2}\right)^{3/2}}.
\label{eq:meanmotion}
\end{equation}
A small constant change $\delta p$ or $\delta e$ of the orbit changes the mean motion by the constant amount $\delta\dot\ell=-\dot\ell\,\big[\tfrac32\,\delta p/p+3e\,\delta e/(1-e^{2})\big]$, so that the mean anomaly drifts linearly in time, $\delta\ell=\delta\dot\ell\,t$, and the true anomaly drifts with it, $\delta\vartheta=(\dd\vartheta/\dd\ell)\,\delta\ell$. A change $\delta\vartheta(0)$ of the initial true anomaly shifts the mean anomaly by a constant, $\delta\ell=\delta\vartheta(0)/(\dd\vartheta/\dd\ell)_{t=0}$. These three changes give~\cite{Foster:2025csl}
\begin{equation}
\begin{gathered}
\Phi_{\vartheta p}=-\frac{3\pi D^{2}}{p_0\left(1-e_0^{2}\right)^{3/2}}\,\frac{t}{P_{\rm orb}},
\qquad
\Phi_{\vartheta\vartheta}=\frac{D^{2}}{D(0)^{2}},
\\
\Phi_{\vartheta e}=-\frac{6\pi e_0D^{2}}{\left(1-e_0^{2}\right)^{5/2}}\,\frac{t}{P_{\rm orb}}+\frac{\left(2+e_0\cos\vartheta_0\right)\sin\vartheta_0}{1-e_0^{2}},
\end{gathered}
\label{eq:phicomp}
\end{equation}
with $D$ and $\vartheta_0$ on the unperturbed orbit at time $t$ and $D(0)=1+e_0$. The terms that grow with $t$ describe a clock that runs at a changed rate. On a near-circular orbit, where $D\simeq1$, the first one gives the drift of Eq.~\eqref{eq:clockdrift},
\begin{equation}
\delta\vartheta(t)=\Phi_{\vartheta p}\,\delta p\simeq-3\pi\,\frac{\delta p}{p_0}\,\frac{t}{P_{\rm orb}},
\label{eq:clockdrift_app}
\end{equation}
so that a constant change of the semilatus rectum makes the error on the position of the orbiting body grow linearly in time. The last term of $\Phi_{\vartheta e}$ does not grow and has a geometrical origin, since on a more eccentric ellipse the body moves faster around pericentre and slower around apocentre, so that at the same mean anomaly it is further ahead along the orbit between pericentre and apocentre and further behind between apocentre and pericentre. A change of $e$ therefore moves the body along the ellipse even when the mean anomaly is unchanged, by $\delta\vartheta=(\partial\vartheta/\partial e)_{\ell}\,\delta e$ with $(\partial\vartheta/\partial e)_{\ell}=(2+e_0\cos\vartheta_0)\sin\vartheta_0/(1-e_0^{2})$, which vanishes at pericentre and apocentre and oscillates once per orbit~\cite{Foster:2025csl}. Variation of parameters then gives the perturbation as the sum of the pushes received at all earlier times, each carried forward to $t$ by the Keplerian motion,
\begin{equation}
\Upsilon^{\alpha}_1(t)=\Phi_{\alpha\beta}(t)\int_{0}^{t}\dd t'\,\big[\Phi^{-1}(t')\big]_{\beta\gamma}\,F^{\gamma}_{1\,ij}(t')\,\ddot h^{ij}(t'),
\label{eq:varparams}
\end{equation}
With the elements ordered as $(p,e,\iota,\Omega,\omega,\vartheta)$, the matrix $\Phi$ and its inverse have the block form
\begin{equation}
\Phi=\begin{pmatrix}\mathbf 1_5 & \mathbf 0\\[2pt] \big(\Phi_{\vartheta p}\;\;\Phi_{\vartheta e}\;\;0\;\;0\;\;0\big) & \Phi_{\vartheta\vartheta}\end{pmatrix},
\qquad
\Phi^{-1}=\begin{pmatrix}\mathbf 1_5 & \mathbf 0\\[2pt] -\big(\Phi_{\vartheta p}\;\;\Phi_{\vartheta e}\;\;0\;\;0\;\;0\big)/\Phi_{\vartheta\vartheta} & 1/\Phi_{\vartheta\vartheta}\end{pmatrix},
\label{eq:phiblock}
\end{equation}
with $\mathbf 1_5$ the $5\times5$ identity and $\mathbf 0$ a column of five zeros, as the product $\Phi\,\Phi^{-1}=I$ confirms. The inverse has the same structure as $\Phi$, so that Eq.~\eqref{eq:varparams} needs only the three entries of Eq.~\eqref{eq:phicomp}.

\paragraph{Resonant growth.}
The semilatus rectum shows most simply how the forcing accumulates. Since $F_0$ vanishes in the row of $p$, Eq.~\eqref{eq:varparams} reduces for this element to the integral of the Gauss equation~\eqref{eq:gauss}, $p_1(t)=\int_0^t\dot p\,\dd t'$. On a near-circular orbit, where $D\simeq1$, $r\simeq p_0$ and $\vartheta_0\simeq2\pi f_{\rm orb}t$, the azimuthal acceleration of Eq.~\eqref{eq:fiveaccelerations} gives
\begin{equation}
\dot p=2\sqrt{\frac{p_0^{3}}{GM}}\,\mathcal A_\theta\simeq\sqrt{\frac{p_0^{5}}{GM}}\,\Big[\ddot X(t)\cos2\vartheta_0-\ddot P(t)\sin2\vartheta_0\Big].
\label{eq:pdotcirc}
\end{equation}
The tidal field is a quadrupole, so that the push depends on $2\vartheta_0$ and its pattern repeats every half revolution. For a wave of frequency $f$, with $\ddot X=\tilde X\cos(2\pi ft+\varphi_X)$ and $\ddot P=\tilde P\cos(2\pi ft+\varphi_P)$, each product in Eq.~\eqref{eq:pdotcirc} splits into a term at the sum and a term at the difference of the two frequencies,
\begin{equation}
\dot p\simeq\frac12\sqrt{\frac{p_0^{5}}{GM}}\,\Big[\tilde X\cos\big(2\pi\Delta f\,t+\varphi_X\big)+\tilde P\sin\big(2\pi\Delta f\,t+\varphi_P\big)\Big]+\big(\text{terms at }f+2f_{\rm orb}\big),
\label{eq:pdotslow}
\end{equation}
with $\Delta f\equiv f-2f_{\rm orb}$. The terms at $f+2f_{\rm orb}$ change sign within each orbit and their integral stays bounded. The term at $\Delta f$ is the part of the wave that turns with the Moon. At the resonance, $|\Delta f|\,t\ll1$, it is constant, the push keeps its sign orbit after orbit, and $p_1$ grows linearly with time,
\begin{equation}
p_1(t)\simeq\frac12\sqrt{\frac{p_0^{5}}{GM}}\,\big(\tilde X\cos\varphi_X+\tilde P\sin\varphi_P\big)\,t.
\label{eq:p1linear}
\end{equation}
Away from the resonance the term at $\Delta f$ changes sign after a time of order $1/|\Delta f|$, and $p_1$ stays bounded, Eq.~\eqref{eq:linewidth}.

The true anomaly integrates this change once more. A push $\dot p\,\dd t'$ received at the time $t'$ changes the period of the orbit, so that by Eq.~\eqref{eq:clockdrift} the body runs ahead of or behind its unperturbed position by an angle proportional to the time $t-t'$ elapsed since the push. In Eq.~\eqref{eq:varparams} this is the role of the terms of Eq.~\eqref{eq:phicomp} that grow with time. On a near-circular orbit $\Phi_{\vartheta\vartheta}\simeq1$ and $\Phi_{\vartheta p}\simeq-3\pi t/(p_0P_{\rm orb})$, and the row of $\vartheta$ of Eq.~\eqref{eq:varparams}, with the inverse of Eq.~\eqref{eq:phiblock}, gives
\begin{equation}
\vartheta_1(t)\simeq\int_0^t\big[\Phi_{\vartheta p}(t)-\Phi_{\vartheta p}(t')\big]\,\dot p(t')\,\dd t'=-\frac{3\pi}{p_0P_{\rm orb}}\int_0^t p_1(t')\,\dd t',
\label{eq:theta1}
\end{equation}
up to terms that do not grow with time or are suppressed by the eccentricity~\cite{Foster:2025csl}. The last step uses $\Phi_{\vartheta p}(t)-\Phi_{\vartheta p}(t')\propto t-t'$ and $\int_0^t(t-t')\,\dot p\,\dd t'=\int_0^tp_1\,\dd t'$, so that the phase integrates $p_1$ once more. On resonance $p_1\propto t$ gives $\vartheta_1\propto t^2$, while off resonance $p_1$ is bounded but has in general a non-zero mean, which makes $\vartheta_1$ grow linearly,
\begin{equation}
\text{on resonance:}\quad p_1\propto t,\quad \vartheta_1\propto t^{2},
\qquad\qquad
\text{off resonance:}\quad p_1\ \text{bounded},\quad \vartheta_1\propto t.
\label{eq:growthhierarchy}
\end{equation}
This quadratic growth makes $\sigO$ fall as $\Tobs^{-5}$ on resonance, Eq.~\eqref{eq:sigmascalings}, and the signal-to-noise ratio of a GW background grow as $\Tobs^{4}$, Eq.~\eqref{eq:snr-d-scaling}, where a stationary detector would give $\Tobs^{-1}$ and $\Tobs^{1/2}$, as we derive in Eqs.~\eqref{eq:Tscalings} and~\eqref{eq:Tscalings_stat}.

\paragraph{Range residual.}
The light time of Eq.~\eqref{eq:lighttime}, the time a laser pulse takes to travel from the ranging station to the reflector and back, is $\Delta=2r/c+\Delta^0$, with $r=p/D$ the distance between the Earth and the orbiting body. It depends on $p$, $e$ and $\vartheta$, which fix the size and the shape of the ellipse and the position of the body on it, but not on $\iota$, $\Omega$ and $\omega$, which only orient the ellipse in space. To first order in the perturbation, and with the non-orbital contributions $\Delta^0$ unchanged, the light time therefore changes by
\begin{equation}
\delta\Delta=\frac{2}{c}\,\delta r=T_\alpha\,\Upsilon^\alpha_1,
\qquad
T_\alpha\equiv\frac{2}{c}\,\frac{\partial r}{\partial\Upsilon^\alpha}\bigg|_{\Upsilon_0},
\label{eq:Tdef}
\end{equation}
where the gradient $T_\alpha$ of the light time with respect to the six elements is taken on the unperturbed orbit,
\begin{equation}
T_{p}=\frac{2}{c\,D},
\qquad
T_{e}=-\frac{2p_0\cos\vartheta_0}{c\,D^{2}},
\qquad
T_{\vartheta}=\frac{2p_0e_0\sin\vartheta_0}{c\,D^{2}},
\qquad
T_{\iota}=T_{\Omega}=T_{\omega}=0,
\label{eq:Tvec}
\end{equation}
and Eq.~\eqref{eq:Tdef} gives the range residual $\delta r=\tfrac{c}{2}\,T_\alpha\Upsilon^\alpha_1$ of Eq.~\eqref{eq:deltar_census}. The three zeros arise because a change of $\iota$, $\Omega$ or $\omega$ rotates the whole orbit about the Earth, together with the body on it, and leaves the distance $r$ unchanged. Ranging is therefore blind to these three elements, and so to the out-of-plane acceleration $\mathcal A_z$, the component of the tidal acceleration along the normal $\hat z$ to the orbital plane of Eq.~\eqref{eq:triad_app}, which pushes the body out of this plane and by Eq.~\eqref{eq:gauss} changes only $\iota$, $\Omega$ and $\omega$. The true anomaly enters only through the eccentricity, $T_\vartheta\propto e_0$, since on a circular orbit a displacement along the path leaves the distance unchanged. Its contribution is suppressed by the small lunar eccentricity, but it grows quadratically, while $p_1$ grows only linearly, Eq.~\eqref{eq:growthhierarchy}, and dominates the residuals over long observations.

\paragraph{A single binary.}
A binary of inclination $\iota_{\rm b}$, whose waves travel along $\hat n$, has the strain
\begin{equation}
\begin{gathered}
h_{ij}(t)=h(t)\left[\frac{1+\cos^2\iota_{\rm b}}{2}\,\cos\Psi(t)\,e^{+}_{ij}+\cos\iota_{\rm b}\,\sin\Psi(t)\,e^{\times}_{ij}\right],
\\
e^{+}_{ij}=\hat a_i\hat a_j-\hat b_i\hat b_j,
\qquad
e^{\times}_{ij}=\hat a_i\hat b_j+\hat b_i\hat a_j,
\end{gathered}
\label{eq:binarystrain}
\end{equation}
with $h(t)$ and $\Psi(t)$ the amplitude and phase of the waveform of Section~\ref{sec:census}, and $\hat a$ and $\hat b$ orthogonal unit vectors normal to $\hat n$, rotated about it by the polarisation angle $\psi$. The range residual of the binary follows in three steps. The tidal acceleration of this $\ddot h_{ij}$, projected on the radial, azimuthal and out-of-plane directions of Eq.~\eqref{eq:triad_app}, gives the forcing of each element, Eq.~\eqref{eq:forcing}. Equation~\eqref{eq:varparams} integrates this forcing from the start of the observation, where $\Upsilon_1=0$, to each epoch $t_n$, including the time after a merger, when the forcing has stopped but the change of the orbit persists. The gradient of Eq.~\eqref{eq:Tdef} finally turns the perturbed elements into the residual of Eq.~\eqref{eq:deltar_census},
\begin{equation}
s_n=\delta r(t_n)=\frac{c}{2}\,T_\alpha(t_n)\,\Phi_{\alpha\beta}(t_n)\int_{0}^{t_n}\dd t'\,\big[\Phi^{-1}(t')\big]_{\beta\gamma}\,F^{\gamma}_{1\,ij}(t')\,\ddot h^{ij}(t').
\label{eq:sresidual}
\end{equation}
The coalescence phase $\phi$ of Eq.~\eqref{eq:pdet} adds a constant to the phase, $\Psi(t)\to\Psi(t)+\phi$, so that Eq.~\eqref{eq:binarystrain} gives $h_{ij}(\phi)=\cos\phi\,h_{ij}(0)+\sin\phi\,h_{ij}(\pi/2)$. Since the residual is linear in the strain, $s_n(\phi)=\cos\phi\,s_n(0)+\sin\phi\,s_n(\pi/2)$, and the average of Eq.~\eqref{eq:chi2_census} over a uniform $\phi$ loses the cross term,
\begin{equation}
\big\langle\chisqinst\big\rangle_{\phi}=\frac{1}{2d^{2}}\sum_n\Big[s_n(0)^{2}+s_n(\pi/2)^{2}\Big].
\label{eq:phaseavg}
\end{equation}
Two integrations of Eq.~\eqref{eq:sresidual}, one for each quadrature of the wave, thus give the exact average over the phase. We take $\hat n$ isotropic and $\psi$ and $\cos\iota_{\rm b}$ uniform, as in Eqs.~\eqref{eq:pdet} and~\eqref{eq:horizon_def}.

\subsection{\texorpdfstring{The response to a stochastic GW background}{The response to a stochastic GW background}}
\label{sec:appB_background}

This section derives the Fisher scale $\sigO$ of a line, Eq.~\eqref{eq:fisheromega}, and its scaling with the observation time. To keep the derivation self-contained, we repeat with new numbers the equations of the main text that it uses.

\paragraph{Residuals.}
Ranging measures, at the epochs $t_n$ with $n=1,\dots,N_{\rm NP}$, the light time $\Delta(t_n)$ of Eq.~\eqref{eq:lighttime}, the time a laser pulse takes to travel from the station on Earth to the reflector and back. The residual at $t_n$ is the difference between this measured light time and the one predicted for the unperturbed orbit. To first order in the GW, Eq.~\eqref{eq:Tdef} gives
\begin{equation}
\delta\Delta_n\equiv\Delta(t_n)-\Delta_0(t_n)=T_\alpha(t_n)\,\Upsilon^\alpha_1(t_n)+\epsilon_n,
\qquad
\langle\epsilon_n\,\epsilon_{n'}\rangle=\sigma_{\rm TT}^2\,\delta_{nn'},
\label{eq:residual_app}
\end{equation}
where the first term is the change of the light time caused by the GW, equal to $2/c$ times the range residual $\delta r(t_n)$ of Eq.~\eqref{eq:deltar_census}, and $\epsilon_n$ is the white ranging noise, of two-way light time $\sigma_{\rm TT}=2d/c$. The data are the $N_{\rm NP}$ residuals $\delta\Delta_n$.

\paragraph{Statistics of a line.}
A stochastic GW background is an incoherent superposition of waves from all directions with random phases. It shifts the residuals of Eq.~\eqref{eq:residual_app} by random amounts of zero mean, but the residuals at $t_n$ and $t_{n'}$ respond to the same waves, so that the GW background correlates them. Within a narrow line at $\nu$, an isotropic and unpolarised GW background is
\begin{equation}
\ddot h_{ij}(t)=a_{ij}\cos(2\pi\nu t)+b_{ij}\sin(2\pi\nu t),
\qquad
\langle a_{ij}a_{lm}\rangle=\langle b_{ij}b_{lm}\rangle=S_{\ddot h}\,C_{ij,lm},
\qquad
\langle a_{ij}b_{lm}\rangle=0,
\label{eq:linestats}
\end{equation}
with Gaussian amplitudes $a_{ij}$ and $b_{ij}$ and the correlator
\begin{equation}
C_{ij,lm}=\delta_{il}\delta_{jm}+\delta_{im}\delta_{jl}-\tfrac{2}{3}\,\delta_{ij}\delta_{lm},
\label{eq:ctensor}
\end{equation}
symmetric and traceless on each pair of indices and of rank five (Section~\ref{sec:appB_fivecomponents}). The power of the line is set by its energy density~\cite{Foster:2025nzf},
\begin{equation}
S_{\ddot h}(\nu)=\frac{24\pi^{2}}{5}\,\nu^{2}H_0^{2}\,\Ogw,
\label{eq:linepower}
\end{equation}
with $H_0=70\,{\rm km\,s^{-1}Mpc^{-1}}$ as in Section~\ref{sec:pop_summary}. This is $(2\pi\nu)^{4}\hc^{2}/5$ with $\hc^{2}=3H_0^{2}\Ogw/(2\pi^{2}\nu^{2})$, where the factor $1/5$ follows from $C_{ij,ij}=10$ and from $\langle h_{ij}h_{ij}\rangle=2\hc^{2}$ per unit $\ln\nu$~\cite{Maggiore:1999vm}. Here $\Ogw$ is the energy density of the line integrated over $\ln\nu$, and a frequency bin of width $1/\Tobs$ is a line with $\Ogw(\nu)/(\nu\Tobs)$, Eq.~\eqref{eq:stochsnr-diag}.

\paragraph{Covariance of the residuals.}
By Eq.~\eqref{eq:varparams}, the change of the light time caused by the GW is linear in $\ddot h_{ij}$. For the line of Eq.~\eqref{eq:linestats} it is therefore a linear combination of the Gaussian amplitudes,
\begin{equation}
T_\alpha(t_n)\,\Upsilon^\alpha_1(t_n)=Z^{c}_{ij}(t_n)\,a_{ij}+Z^{s}_{ij}(t_n)\,b_{ij},
\label{eq:zsplit}
\end{equation}
where $Z^{c}_{ij}(t_n)$ and $Z^{s}_{ij}(t_n)$ are the changes of the light time at $t_n$ caused by a unit $\ddot h_{ij}$ that oscillates as $\cos(2\pi\nu t)$ or as $\sin(2\pi\nu t)$ from the start of the observation,
\begin{equation}
Z^{c,s}_{ij}(t_n;\nu)=T_{\alpha}(t_n)\,\Phi_{\alpha\beta}(t_n)\int_{0}^{t_n}\dd t'\,\big[\Phi^{-1}(t')\big]_{\beta\gamma}\,F_{1\,ij}^{\gamma}(t')\begin{Bmatrix}\cos\\ \sin\end{Bmatrix}(2\pi\nu t'),
\label{eq:zresponse}
\end{equation}
Since $a_{ij}$, $b_{ij}$ and $\epsilon_n$ have zero mean, so do the residuals. Their covariance follows from Eqs.~\eqref{eq:residual_app}, \eqref{eq:linestats} and~\eqref{eq:zsplit},
\begin{equation}
\begin{gathered}
\Sigma_{nn'}\equiv\big\langle\delta\Delta_n\,\delta\Delta_{n'}\big\rangle=\sigma_{\rm TT}^{2}\,\delta_{nn'}+S_{\ddot h}\,[\Sigma_{\rm sig}]_{nn'},
\\
[\Sigma_{\rm sig}]_{nn'}=\sum_{q=c,s}C_{ij,lm}\,Z^{q}_{ij}(t_n)\,Z^{q}_{lm}(t_{n'}),
\end{gathered}
\label{eq:sigmasig}
\end{equation}
which with Eq.~\eqref{eq:linepower} is Eq.~\eqref{eq:sigma_of_omega} of the main text,
\begin{equation}
\Sigma(\Ogw)=\sigma_{\rm TT}^{2}\,\mathbf{1}+\frac{24\pi^{2}}{5}\,\nu^{2}H_0^{2}\,\Ogw\,\Sigma_{\rm sig}(\nu;\Tobs).
\label{eq:sigma_of_omega_app}
\end{equation}
The matrix $\Sigma_{\rm sig}$ is the correlation that a line of unit power in $\ddot h_{ij}$ induces between the residuals at $t_n$ and $t_{n'}$. At the resonance both responses of Eq.~\eqref{eq:zresponse} grow as $t_n^2$, Eq.~\eqref{eq:growthhierarchy}, so that $[\Sigma_{\rm sig}]_{nn'}\propto t_n^2\,t_{n'}^2$ keeps increasing during the observation.

\paragraph{Fisher scale.}
The GW background has zero mean, so that only the second term of the Fisher matrix of Eq.~\eqref{eq:fishermaster} depends on it. With $\Ogw$ the only parameter, this term reads
\begin{equation}
I_{\Ogw\Ogw}=\frac12\operatorname{Tr}\!\left[\Sigma^{-1}\frac{\partial\Sigma}{\partial\Ogw}\,\Sigma^{-1}\frac{\partial\Sigma}{\partial\Ogw}\right].
\label{eq:fisher_app}
\end{equation}
At the noise-only null, $\Ogw=0$, the covariance of Eq.~\eqref{eq:sigma_of_omega_app} is $\Sigma=\sigma_{\rm TT}^2\mathbf 1$ and its derivative is $\partial\Sigma/\partial\Ogw=(24\pi^2/5)\,\nu^2H_0^2\,\Sigma_{\rm sig}$. Equation~\eqref{eq:fisher_app} then gives the Fisher scale of Eq.~\eqref{eq:fisheromega},
\begin{equation}
\sigO^{-2}(\nu;\Tobs)\equiv I_{\Ogw\Ogw}\big|_{\Ogw=0}=\frac{1}{2}\left[\frac{24\pi^{2}}{5}\,\frac{\nu^{2}H_0^{2}}{\sigma_{\rm TT}^{2}}\right]^{2}\operatorname{Tr}\big[\Sigma_{\rm sig}^{2}\big].
\label{eq:fisheromega_app}
\end{equation}
The $9\times9$ Gram matrices $\mathcal{G}_{qq'}=Z_q^{\top}Z_{q'}$, summed over epochs, give its trace without the full matrix over epochs,
\begin{equation}
\operatorname{Tr}\left[\Sigma_{\rm sig}^{2}\right]=\operatorname{Tr}\left[(C\mathcal{G}_{cc})^2\right]+2\operatorname{Tr}\left[C\mathcal{G}_{cs}C\mathcal{G}_{cs}^\top\right]+\operatorname{Tr}\left[(C\mathcal{G}_{ss})^2\right],
\label{eq:tracecgc}
\end{equation}
so that the cost grows only linearly with the number of normal points. The result does not depend on $\iota_0$, $\Omega_0$ and $\omega_0$, since a rigid rotation of the orbit changes nothing for an isotropic GW background, and it scales exactly as $d^2$ through $\sigma_{\rm TT}^2\propto d^2$.

\paragraph{Scaling with the observation time.}
The observation divides the band into bins of width $1/\Tobs$, each of which acts as a line, and Eq.~\eqref{eq:stochsnr-diag} of the main text adds them in quadrature into the broadband signal-to-noise ratio of a GW background,
\begin{equation}
\SNR^2=\int\frac{\Ogw^2(\nu)}{\nu\,\Tobs\,\sigO^2(\nu;\Tobs)}\,\dd\ln\nu.
\label{eq:snr_app}
\end{equation}
On resonance $[\Sigma_{\rm sig}]_{nn'}\propto t_n^2\,t_{n'}^2$, and with $N_{\rm NP}\propto\Tobs$ epochs spread over the observation, $\sum_nt_n^4\simeq N_{\rm NP}\Tobs^4/5\propto\Tobs^5$. In Eq.~\eqref{eq:snr_app} each bin loses one power of $\Tobs$ to its width, and only the bins within $1/\Tobs$ of the line contribute fully, a range of $\ln\nu$ that shrinks as $1/\Tobs$. Equations~\eqref{eq:fisheromega_app} and~\eqref{eq:snr_app} therefore give
\begin{equation}
\sigO^{-2}\propto\operatorname{Tr}\big[\Sigma_{\rm sig}^2\big]=\sum_{n,n'}[\Sigma_{\rm sig}]_{nn'}^2\propto\Big(\sum_nt_n^4\Big)^2\propto\Tobs^{10},
\qquad
\SNR^2\propto\underbrace{\Tobs^{10}}_{\sigO^{-2}}\times\underbrace{\Tobs^{-1}}_{\text{bin}}\times\underbrace{\Tobs^{-1}}_{\text{line}}=\Tobs^{8},
\label{eq:Tscalings}
\end{equation}
that is $\sigO\propto\Tobs^{-5}$ and $\SNR\propto\Tobs^{4}$, Eqs.~\eqref{eq:sigmascalings} and~\eqref{eq:snr-d-scaling}. A stationary detector, such as an interferometer, has a response to a line that does not grow with time, $[\Sigma_{\rm sig}]_{nn'}\propto\cos[2\pi\nu(t_n-t_{n'})]$, and it responds to a fixed band of frequencies rather than to a line of width $1/\Tobs$, so that
\begin{equation}
\sigO^{-2}\propto\sum_{n,n'}\cos^2\big[2\pi\nu(t_n-t_{n'})\big]\simeq\frac{N_{\rm NP}^2}{2}\propto\Tobs^{2},
\qquad
\SNR^2\propto\underbrace{\Tobs^{2}}_{\sigO^{-2}}\times\underbrace{\Tobs^{-1}}_{\text{bin}}=\Tobs,
\label{eq:Tscalings_stat}
\end{equation}
that is $\sigO\propto\Tobs^{-1}$ and the familiar $\SNR\propto\Tobs^{1/2}$.

\subsubsection{\texorpdfstring{Two polarisations and five strain components}{Two polarisations and five strain components}}
\label{sec:appB_fivecomponents}
A plane wave travelling along $\hat n$ is transverse to it, $h_{ij}\hat n^j=0$, and traceless, so that it has only two independent components, the polarisations $+$ and $\times$ of Eq.~\eqref{eq:binarystrain}. A GW background sums such waves over all directions,
\begin{equation}
h_{ij}(t)=\int\dd\Omega_{\hat n}\sum_{A=+,\times}e^{A}_{ij}(\hat n)\,h_A(t,\hat n).
\label{eq:skysum}
\end{equation}
In the long-wavelength limit the Earth--Moon system samples this sum at a single point, where it is a symmetric $3\times3$ matrix. The transversality of each wave refers to its own direction and does not survive the sum, since waves from different directions vanish along different directions, so that in general no direction $\hat m$ has $h_{ij}\hat m^j=0$. The summed field still obeys $\partial_jh_{ij}=0$, but this condition constrains how $h_{ij}$ varies in space, not its value at one point. At the detector the sum keeps only the two properties shared by all the waves, the symmetry $h_{ij}=h_{ji}$ and the vanishing trace $h_{ii}=0$. A symmetric matrix has six independent entries and the trace condition removes one, which leaves five independent components, the rank of the correlator of Eq.~\eqref{eq:ctensor}. For an orbit in the $xy$ plane we write them as in Eq.~\eqref{eq:hmatrix},
\begin{equation}
h_{ij}=\begin{pmatrix} B+P & X & U\\ X & B-P & V\\ U & V & -2B\end{pmatrix}.
\label{eq:hmatrix_app}
\end{equation}
The components $P$ and $X$ are the two trace-free deformations within the plane: $P$ stretches the $x$ axis and squeezes the $y$ axis, and $X$ does the same along the two diagonals. The component $B$ stretches both in-plane axes equally and squeezes the normal by twice as much, and $U$ and $V$ couple the plane to its normal. This basis is equivalent to that of Ref.~\cite{Foster:2025csl}.

An interferometer with orthogonal arms in the $xy$ plane, along $\hat u=(\cos\chi,\sin\chi,0)$ and $\hat v=(-\sin\chi,\cos\chi,0)$, measures the difference of the relative changes of length of its arms,
\begin{equation}
\frac{\delta L_u-\delta L_v}{L}=\frac12\,h_{ij}\big(\hat u^i\hat u^j-\hat v^i\hat v^j\big)=P\cos2\chi+X\sin2\chi.
\label{eq:iforesponse}
\end{equation}
It is blind to $B$, which stretches both arms equally, and to $U$ and $V$, which have no component along arms lying in the plane. Its signal is a single combination of $P$ and $X$, fixed by the orientation $\chi$ of the arms. One Gaussian process therefore suffices to simulate an isotropic GW background for one LVK detector or one LISA channel, and two processes for interferometers sharing a plane, such as the two LISA channels.

The tidal acceleration of Eq.~\eqref{eq:tidal} instead contracts only one index of $\ddot h_{ij}$ with the separation, $\mathcal A_k=\tfrac r2\,\ddot h_{ij}\,\hat k^i\hat r^j$ for $k=r,\theta,z$, and so it reaches all five components. With the $x$ axis along the pericentre, as in Eq.~\eqref{eq:twotheta}, its radial, azimuthal and out-of-plane components, along the unit vectors of Eq.~\eqref{eq:triad_app}, at the true anomaly $\vartheta$ are
\begin{equation}
\begin{gathered}
\mathcal A_r=\frac r2\left[\ddot B+\ddot P\cos2\vartheta+\ddot X\sin2\vartheta\right],\qquad
\mathcal A_\theta=\frac r2\left[-\ddot P\sin2\vartheta+\ddot X\cos2\vartheta\right],\\
\mathcal A_z=\frac r2\left[\ddot U\cos\vartheta+\ddot V\sin\vartheta\right].
\end{gathered}
\label{eq:fiveaccelerations}
\end{equation}
The first two are those of Eq.~\eqref{eq:twotheta}. The radial component is the response of Eq.~\eqref{eq:iforesponse} for an interferometer whose first arm lies along $\hat r$ and turns with the Moon, $\chi=\vartheta$, plus the term in $\ddot B$. All five components enter the Gauss equations~\eqref{eq:gauss}, but they reach the range in different ways. The out-of-plane push of $U$ and $V$ changes only $\iota$, $\Omega$ and $\omega$, to which ranging is blind, Eq.~\eqref{eq:Tvec}. The terms in $P$ and $X$ turn with the Moon and drive the resonance at twice the orbital frequency, Eq.~\eqref{eq:pdotslow}. The radial push of $B$ is the same at every point of the orbit and drives mainly the weaker line at the orbital frequency, Eq.~\eqref{eq:fllr}.
\bibliographystyle{JHEP}
\bibliography{paper}

@article{DeLuca:2020agl,
    author = "De Luca, V. and Franciolini, G. and Riotto, A.",
    title = "{NANOGrav Data Hints at Primordial Black Holes as Dark Matter}",
    eprint = "2009.08268",
    archivePrefix = "arXiv",
    primaryClass = "astro-ph.CO",
    doi = "10.1103/PhysRevLett.126.041303",
    journal = "Phys. Rev. Lett.",
    volume = "126",
    number = "4",
    pages = "041303",
    year = "2021"
}

@article{Battat:2023upl,
    author = "Battat, James B. R. and Adelberger, Eric and Colmenares, Nicholas R. and Farrah, Megan and Gonzales, Daniel P. and Hoyle, C. D. and McMillan, Russett J. and Murphy, Thomas W. and Sabhlok, Sanchit and Stubbs, Christopher W.",
    title = "{Fifteen Years of Millimeter Accuracy Lunar Laser Ranging with APOLLO: Data Set Characterization}",
    eprint = "2304.11128",
    archivePrefix = "arXiv",
    primaryClass = "astro-ph.IM",
    doi = "10.1088/1538-3873/aceb2f",
    journal = "Publ. Astron. Soc. Pac.",
    volume = "135",
    number = "1052",
    pages = "104504",
    year = "2023"
}

@article{Franciolini:2022tfm,
    author = "Franciolini, Gabriele and Musco, Ilia and Pani, Paolo and Urbano, Alfredo",
    title = "{From inflation to black hole mergers and back again: Gravitational-wave data-driven constraints on inflationary scenarios with a first-principle model of primordial black holes across the QCD epoch}",
    eprint = "2209.05959",
    archivePrefix = "arXiv",
    primaryClass = "astro-ph.CO",
    doi = "10.1103/PhysRevD.106.123526",
    journal = "Phys. Rev. D",
    volume = "106",
    number = "12",
    pages = "123526",
    year = "2022"
}

@article{Barausse:2012fy,
    author = "Barausse, Enrico",
    title = "{The evolution of massive black holes and their spins in their galactic hosts}",
    eprint = "1201.5888",
    archivePrefix = "arXiv",
    primaryClass = "astro-ph.CO",
    doi = "10.1111/j.1365-2966.2012.21057.x",
    journal = "Mon. Not. Roy. Astron. Soc.",
    volume = "423",
    pages = "2533--2557",
    year = "2012"
}

@article{Barausse:2020mdt,
    author = "Barausse, Enrico and Dvorkin, Irina and Tremmel, Michael and Volonteri, Marta and Bonetti, Matteo",
    title = "{Massive Black Hole Merger Rates: The Effect of Kiloparsec Separation Wandering and Supernova Feedback}",
    eprint = "2006.03065",
    archivePrefix = "arXiv",
    primaryClass = "astro-ph.GA",
    doi = "10.3847/1538-4357/abba7f",
    journal = "Astrophys. J.",
    volume = "904",
    number = "1",
    pages = "16",
    year = "2020"
}

@article{Barausse:2023yrx,
    author = "Barausse, Enrico and Dey, Kallol and Crisostomi, Marco and Panayada, Akshay and Marsat, Sylvain and Basak, Soumen",
    title = "{Implications of the pulsar timing array detections for massive black hole mergers in the LISA band}",
    eprint = "2307.12245",
    archivePrefix = "arXiv",
    primaryClass = "astro-ph.GA",
    doi = "10.1103/PhysRevD.108.103034",
    journal = "Phys. Rev. D",
    volume = "108",
    number = "10",
    pages = "103034",
    year = "2023"
}

@article{Toubiana:2024bil,
    author = "Toubiana, A. and Sberna, L. and Volonteri, M. and Barausse, E. and Babak, S. and Enficiaud, R. and Villalba, D. Izquierdo and Gair, J. R. and Greene, J. E. and Quelquejay Leclere, H.",
    title = "{Reconciling PTA and JWST, and preparing for LISA with POMPOCO: a Parametrisation Of the Massive black hole POpulation for Comparison to Observations}",
    eprint = "2410.17916",
    archivePrefix = "arXiv",
    primaryClass = "astro-ph.GA",
    doi = "10.1051/0004-6361/202453027",
    journal = "Astron. Astrophys.",
    volume = "700",
    pages = "A135",
    year = "2025"
}

@article{Curylo:2021pvf,
    author = "Cury{\l}o, Ma{\l}gorzata and Bulik, Tomasz",
    title = "{Predictions for LISA and PTA based on SHARK galaxy simulations}",
    eprint = "2108.11232",
    archivePrefix = "arXiv",
    primaryClass = "astro-ph.CO",
    doi = "10.1051/0004-6361/202141987",
    journal = "Astron. Astrophys.",
    volume = "660",
    pages = "A68",
    year = "2022",
    note = "[Erratum: Astron.Astrophys. 686, C4 (2024)]"
}

@article{Izquierdo-Villalba:2024bhc,
    author = "Izquierdo-Villalba, David and Sesana, Alberto and Colpi, Monica and Spinoso, Daniele and Bonetti, Matteo and Bonoli, Silvia and Valiante, Rosa",
    title = "{Connecting low-redshift LISA massive black hole mergers to the nHz stochastic gravitational wave background}",
    eprint = "2401.10983",
    archivePrefix = "arXiv",
    primaryClass = "astro-ph.GA",
    doi = "10.1051/0004-6361/202449293",
    journal = "Astron. Astrophys.",
    volume = "686",
    pages = "A183",
    year = "2024"
}

@article{Buttigieg:2026xza,
    author = "Buttigieg, Stephanie and Sijacki, Debora and Moore, Christopher J. and Bourne, Martin A. and Sesana, Alberto",
    title = "{Comparing gravitational wave background predictions from cosmological simulations to pulsar timing observations}",
    eprint = "2607.05208",
    archivePrefix = "arXiv",
    primaryClass = "astro-ph.GA",
    doi = "10.1093/mnras/stag1749",
    month = "7",
    year = "2026"
}

@article{NANOGrav:2023hfp,
    author = "Agazie, Gabriella and others",
    collaboration = "NANOGrav",
    title = "{The NANOGrav 15 yr Data Set: Constraints on Supermassive Black Hole Binaries from the Gravitational-wave Background}",
    eprint = "2306.16220",
    archivePrefix = "arXiv",
    primaryClass = "astro-ph.HE",
    doi = "10.3847/2041-8213/ace18b",
    journal = "Astrophys. J. Lett.",
    volume = "952",
    number = "2",
    pages = "L37",
    year = "2023"
}

@INPROCEEDINGS{2022AGUFM.G25F0260P,
       author = {{Pearlman}, Michael R. and {Carabajal}, Claudia Cristina and {Pavlis}, Erricos C. and {Otsubo}, Toshimichi and {Schreiber}, Ulrich and {Torre}, Jean-Marie and {Steindorfer}, Michael and {Hampf}, Daniel and {Sokolov}, Andrey},
        title = "{International Laser Ranging Service: Recent Progress and Plans.}",
    booktitle = {AGU Fall Meeting Abstracts},
         year = 2022,
       series = {AGU Fall Meeting Abstracts},
       volume = {2022},
        month = dec,
          eid = {G25F-0260},
        pages = {G25F-0260},
       adsurl = {https://ui.adsabs.harvard.edu/abs/2022AGUFM.G25F0260P}
}

@article{Sazhin:1978myk,
    author = "Sazhin, Mikhail V.",
    title = "{Opportunities for detecting ultralong gravitational waves}",
    journal = "Sov. Astron.",
    volume = "22",
    pages = "36--38",
    year = "1978",
    url = "https://articles.adsabs.harvard.edu/pdf/1978SvA....22...36S"
}

@article{Vanvlasselaer:2026ply,
    author = "Vanvlasselaer, Miguel",
    title = "{Inspiralling Binary merger parameter reconstruction with lunar and satellite Laser Ranging}",
    eprint = "2608.28753",
    archivePrefix = "arXiv",
    primaryClass = "gr-qc",
    month = "8",
    year = "2026"
}

@article{Detweiler:1979wn,
    author = "Detweiler, Steven L.",
    title = "{Pulsar timing measurements and the search for gravitational waves}",
    doi = "10.1086/157593",
    journal = "Astrophys. J.",
    volume = "234",
    pages = "1100--1104",
    year = "1979"
}

@article{Mingarelli:2013dsa,
    author = "Mingarelli, Chiara M. F. and Sidery, Trevor and Mandel, Ilya and Vecchio, Alberto",
    title = "{Characterizing gravitational wave stochastic background anisotropy with pulsar timing arrays}",
    eprint = "1306.5394",
    archivePrefix = "arXiv",
    primaryClass = "astro-ph.HE",
    doi = "10.1103/PhysRevD.88.062005",
    journal = "Phys. Rev. D",
    volume = "88",
    number = "6",
    pages = "062005",
    year = "2013"
}

@article{Taylor:2020zpk,
    author = "Taylor, Stephen R. and van Haasteren, Rutger and Sesana, Alberto",
    title = "{From Bright Binaries To Bumpy Backgrounds: Mapping Realistic Gravitational Wave Skies With Pulsar-Timing Arrays}",
    eprint = "2006.04810",
    archivePrefix = "arXiv",
    primaryClass = "astro-ph.IM",
    doi = "10.1103/PhysRevD.102.084039",
    journal = "Phys. Rev. D",
    volume = "102",
    number = "8",
    pages = "084039",
    year = "2020"
}

@article{Pol:2022sjn,
    author = "Pol, Nihan and Taylor, Stephen R. and Romano, Joseph D.",
    title = "{Forecasting Pulsar Timing Array Sensitivity to Anisotropy in the Stochastic Gravitational Wave Background}",
    eprint = "2206.09936",
    archivePrefix = "arXiv",
    primaryClass = "astro-ph.HE",
    doi = "10.3847/1538-4357/ac9836",
    journal = "Astrophys. J.",
    volume = "940",
    number = "2",
    pages = "173",
    year = "2022"
}

@article{Sato-Polito:2023spo,
    author = "Sato-Polito, Gabriela and Kamionkowski, Marc",
    title = "{Exploring the spectrum of stochastic gravitational-wave anisotropies with pulsar timing arrays}",
    eprint = "2305.05690",
    archivePrefix = "arXiv",
    primaryClass = "astro-ph.CO",
    doi = "10.1103/PhysRevD.109.123544",
    journal = "Phys. Rev. D",
    volume = "109",
    number = "12",
    pages = "123544",
    year = "2024"
}

@article{NANOGrav:2023tcn,
    author = "Agazie, Gabriella and others",
    collaboration = "NANOGrav",
    title = "{The NANOGrav 15 yr Data Set: Search for Anisotropy in the Gravitational-wave Background}",
    eprint = "2306.16221",
    archivePrefix = "arXiv",
    primaryClass = "astro-ph.HE",
    doi = "10.3847/2041-8213/acf4fd",
    journal = "Astrophys. J. Lett.",
    volume = "956",
    number = "1",
    pages = "L3",
    year = "2023"
}

@article{Gardiner:2023zzr,
    author = "Gardiner, Emiko C. and Kelley, Luke Zoltan and Lemke, Anna-Malin and Mitridate, Andrea",
    title = "{Beyond the Background: Gravitational-wave Anisotropy and Continuous Waves from Supermassive Black Hole Binaries}",
    eprint = "2309.07227",
    archivePrefix = "arXiv",
    primaryClass = "astro-ph.HE",
    doi = "10.3847/1538-4357/ad2be8",
    journal = "Astrophys. J.",
    volume = "965",
    number = "2",
    pages = "164",
    year = "2024"
}

@article{Lemke:2024cdu,
    author = "Lemke, Anna-Malin and Mitridate, Andrea and Gersbach, Kyle A.",
    title = "{Detecting gravitational wave anisotropies from supermassive black hole binaries}",
    eprint = "2407.08705",
    archivePrefix = "arXiv",
    primaryClass = "astro-ph.HE",
    reportNumber = "DESY-24-097",
    doi = "10.1103/PhysRevD.111.063068",
    journal = "Phys. Rev. D",
    volume = "111",
    number = "6",
    pages = "063068",
    year = "2025"
}

@article{Depta:2024ykq,
    author = "Depta, Paul Frederik and Domcke, Valerie and Franciolini, Gabriele and Pieroni, Mauro",
    title = "{Pulsar timing array sensitivity to anisotropies in the gravitational wave background}",
    eprint = "2407.14460",
    archivePrefix = "arXiv",
    primaryClass = "astro-ph.CO",
    reportNumber = "CERN-TH-2024-116",
    doi = "10.1103/PhysRevD.111.083039",
    journal = "Phys. Rev. D",
    volume = "111",
    number = "8",
    pages = "083039",
    year = "2025"
}

@article{Konstandin:2024fyo,
    author = "Konstandin, Thomas and Lemke, Anna-Malin and Mitridate, Andrea and Perboni, Enrico",
    title = "{The impact of cosmic variance on PTAs anisotropy searches}",
    eprint = "2408.07741",
    archivePrefix = "arXiv",
    primaryClass = "astro-ph.CO",
    reportNumber = "DESY-24-118",
    doi = "10.1088/1475-7516/2025/04/059",
    journal = "JCAP",
    volume = "04",
    pages = "059",
    year = "2025"
}

@article{Raidal:2024tui,
    author = {Raidal, Juhan and Urrutia, Juan and Vaskonen, Ville and Veerm{\"a}e, Hardi},
    title = "{Statistics of supermassive black hole gravitational wave background anisotropy}",
    eprint = "2411.19692",
    archivePrefix = "arXiv",
    primaryClass = "astro-ph.CO",
    doi = "10.1051/0004-6361/202453516",
    journal = "Astron. Astrophys.",
    volume = "706",
    pages = "A159",
    year = "2026"
}

@article{Domcke:2025esw,
    author = "Domcke, Valerie and Franciolini, Gabriele and Pieroni, Mauro",
    title = "{Cosmic Variance in Anisotropy Searches at Pulsar Timing Arrays}",
    eprint = "2508.21131",
    archivePrefix = "arXiv",
    primaryClass = "astro-ph.CO",
    reportNumber = "CERN-TH-2025-159",
    doi = "10.1103/5jmr-4dj7",
    journal = "Phys. Rev. Lett.",
    volume = "137",
    number = "6",
    pages = "061003",
    year = "2026"
}

@article{Gersbach:2025mhj,
    author = "Gersbach, Kyle A. and Taylor, Stephen R. and B{\'e}csy, Bence and Lemke, Anna-Malin and Mitridate, Andrea and Pol, Nihan",
    title = "{Mapping the gravitational-wave background across the spectrum with a next-generation anisotropic per-frequency optimal statistic}",
    eprint = "2509.07090",
    archivePrefix = "arXiv",
    primaryClass = "astro-ph.IM",
    doi = "10.1103/d55k-75p9",
    journal = "Phys. Rev. D",
    volume = "113",
    number = "10",
    pages = "103031",
    year = "2026"
}

@article{Zaldarriaga:2026ubp,
    author = "Zaldarriaga, Matias and Sato-Polito, Gabriela",
    title = "{Anisotropies in the PTA gravitational wave background: what can they teach us about supermassive black hole binaries?}",
    eprint = "2608.22164",
    archivePrefix = "arXiv",
    primaryClass = "astro-ph.CO",
    month = "8",
    year = "2026"
}

@article{Ravi:2012bz,
    author = "Ravi, V. and Wyithe, J. S. B. and Hobbs, G. and Shannon, R. M. and Manchester, R. N. and Yardley, D. R. B. and Keith, M. J.",
    title = "{Does a 'stochastic' background of gravitational waves exist in the pulsar timing band?}",
    eprint = "1210.3854",
    archivePrefix = "arXiv",
    primaryClass = "astro-ph.CO",
    doi = "10.1088/0004-637X/761/2/84",
    journal = "Astrophys. J.",
    volume = "761",
    pages = "84",
    year = "2012"
}

@article{Cornish:2013aba,
    author = "Cornish, Neil J. and Sesana, A.",
    title = "{Pulsar Timing Array Analysis for Black Hole Backgrounds}",
    eprint = "1305.0326",
    archivePrefix = "arXiv",
    primaryClass = "gr-qc",
    doi = "10.1088/0264-9381/30/22/224005",
    journal = "Class. Quant. Grav.",
    volume = "30",
    pages = "224005",
    year = "2013"
}

@article{Xue:2024qtx,
    author = "Xue, Xiao and Pan, Zhen and Dai, Liang",
    title = "{Non-Gaussian statistics of nanohertz stochastic gravitational waves}",
    eprint = "2409.19516",
    archivePrefix = "arXiv",
    primaryClass = "astro-ph.CO",
    doi = "10.1103/PhysRevD.111.043022",
    journal = "Phys. Rev. D",
    volume = "111",
    number = "4",
    pages = "043022",
    year = "2025"
}

@article{Falxa:2025qxr,
    author = "Falxa, Mikel and Sesana, Alberto",
    title = "{Modeling non-Gaussianities in pulsar timing array data analysis using Gaussian mixture models}",
    eprint = "2508.08365",
    archivePrefix = "arXiv",
    primaryClass = "astro-ph.IM",
    doi = "10.1103/9jdd-6ct8",
    journal = "Phys. Rev. D",
    volume = "113",
    number = "4",
    pages = "043047",
    year = "2026"
}

@article{Lamb:2025niq,
    author = "Lamb, William G. and Wachter, Jeremy M. and Mitridate, Andrea and Sardesai, Shashwat C. and B{\'e}csy, Bence and Hagen, Emily L. and Taylor, Stephen R. and Kelley, Luke Zoltan",
    title = "{Finite populations and finite time: The non-Gaussianity of a gravitational wave background}",
    eprint = "2511.09659",
    archivePrefix = "arXiv",
    primaryClass = "gr-qc",
    doi = "10.1103/96zk-qtck",
    journal = "Phys. Rev. D",
    volume = "113",
    number = "12",
    pages = "123065",
    year = "2026"
}

@article{Kuntz:2026usl,
    author = "Kuntz, Adrien and Smarra, Clemente and Vaglio, Massimo",
    title = "{Looking for non-Gaussianity in pulsar timing arrays through the four point correlator}",
    eprint = "2603.12311",
    archivePrefix = "arXiv",
    primaryClass = "gr-qc",
    doi = "10.1103/h82p-yyf5",
    journal = "Phys. Rev. D",
    volume = "114",
    number = "8",
    pages = "084020",
    year = "2026"
}

@article{Raidal:2026ezm,
    author = {Raidal, Juhan and Urrutia, Juan and Vaskonen, Ville and Veerm{\"a}e, Hardi},
    title = "{Heavy tailed non-Gaussianity of the supermassive black hole gravitational wave background}",
    eprint = "2604.08506",
    archivePrefix = "arXiv",
    primaryClass = "astro-ph.CO",
    doi = "10.1103/kjg1-mwpx",
    journal = "Phys. Rev. D",
    volume = "114",
    number = "4",
    pages = "043550",
    year = "2026"
}

@article{Ali-Haimoud:2026sbk,
    author = {Ali-Ha{\"\i}moud, Yacine},
    title = "{A practical theorem on gravitational-wave background statistics}",
    eprint = "2604.19701",
    archivePrefix = "arXiv",
    primaryClass = "astro-ph.CO",
    month = "4",
    year = "2026"
}

@article{Cecchini:2026cru,
    author = "Cecchini, Chiara and El Gammal, Jonas and Franciolini, Gabriele and Pieroni, Mauro",
    title = "{Are PTA measurements sensitive to gravitational wave non-Gaussianities?}",
    eprint = "2605.05157",
    archivePrefix = "arXiv",
    primaryClass = "astro-ph.CO",
    reportNumber = "CERN-TH-2025-241",
    month = "5",
    year = "2026"
}

@article{Foreman-Mackey:2012any,
    author = "Foreman-Mackey, Daniel and Hogg, David W. and Lang, Dustin and Goodman, Jonathan",
    title = "{emcee: The MCMC Hammer}",
    eprint = "1202.3665",
    archivePrefix = "arXiv",
    primaryClass = "astro-ph.IM",
    doi = "10.1086/670067",
    journal = "Publ. Astron. Soc. Pac.",
    volume = "125",
    pages = "306--312",
    year = "2013"
}

@article{Hellings:1983fr,
    author = "Hellings, R. W. and Downs, G. S.",
    title = "{Upper limits on the isotropic gravitational radiation background from pulsar timing analysis}",
    doi = "10.1086/183954",
    journal = "Astrophys. J. Lett.",
    volume = "265",
    pages = "L39--L42",
    year = "1983"
}

@article{Burke-Spolaor:2018bvk,
    author = "Burke-Spolaor, Sarah and others",
    title = "{The Astrophysics of Nanohertz Gravitational Waves}",
    eprint = "1811.08826",
    archivePrefix = "arXiv",
    primaryClass = "astro-ph.HE",
    doi = "10.1007/s00159-019-0115-7",
    journal = "Astron. Astrophys. Rev.",
    volume = "27",
    pages = "5",
    year = "2019"
}

@article{Taylor:2021yjx,
    author = "Taylor, Stephen R.",
    title = "{The Nanohertz Gravitational Wave Astronomer}",
    eprint = "2105.13270",
    archivePrefix = "arXiv",
    primaryClass = "astro-ph.HE",
    month = "5",
    year = "2021"
}

@article{Mingarelli:2026pur,
    author = "Mingarelli, C. M. F. and others",
    title = "{Pulsar timing arrays: the emerging gravitational-wave landscape}",
    eprint = "2603.13643",
    archivePrefix = "arXiv",
    primaryClass = "astro-ph.HE",
    year = "2026"
}

@article{NANOGrav:2023gor,
    author = "Agazie, Gabriella and others",
    collaboration = "NANOGrav",
    title = "{The NANOGrav 15 yr Data Set: Evidence for a Gravitational-wave Background}",
    eprint = "2306.16213",
    archivePrefix = "arXiv",
    primaryClass = "astro-ph.HE",
    doi = "10.3847/2041-8213/acdac6",
    journal = "Astrophys. J. Lett.",
    volume = "951",
    pages = "L8",
    year = "2023"
}

@article{NANOGrav:2023hde,
    author = "Agazie, Gabriella and others",
    collaboration = "NANOGrav",
    title = "{The NANOGrav 15 yr Data Set: Observations and Timing of 68 Millisecond Pulsars}",
    eprint = "2306.16217",
    archivePrefix = "arXiv",
    primaryClass = "astro-ph.HE",
    doi = "10.3847/2041-8213/acda9a",
    journal = "Astrophys. J. Lett.",
    volume = "951",
    number = "1",
    pages = "L9",
    year = "2023"
}

@article{NANOGrav:2023ctt,
    author = "Agazie, Gabriella and others",
    collaboration = "NANOGrav",
    title = "{The NANOGrav 15 yr Data Set: Detector Characterization and Noise Budget}",
    eprint = "2306.16218",
    archivePrefix = "arXiv",
    primaryClass = "astro-ph.HE",
    doi = "10.3847/2041-8213/acda88",
    journal = "Astrophys. J. Lett.",
    volume = "951",
    number = "1",
    pages = "L10",
    year = "2023"
}

@article{EPTA:2023sfo,
    author = "Antoniadis, J. and others",
    collaboration = "EPTA",
    title = "{The second data release from the European Pulsar Timing Array - I. The dataset and timing analysis}",
    eprint = "2306.16224",
    archivePrefix = "arXiv",
    primaryClass = "astro-ph.HE",
    doi = "10.1051/0004-6361/202346841",
    journal = "Astron. Astrophys.",
    volume = "678",
    pages = "A48",
    year = "2023"
}

@article{EPTA:2023akd,
    author = "Antoniadis, J. and others",
    collaboration = "EPTA, InPTA",
    title = "{The second data release from the European Pulsar Timing Array - II. Customised pulsar noise models for spatially correlated gravitational waves}",
    eprint = "2306.16225",
    archivePrefix = "arXiv",
    primaryClass = "astro-ph.HE",
    doi = "10.1051/0004-6361/202346842",
    journal = "Astron. Astrophys.",
    volume = "678",
    pages = "A49",
    year = "2023"
}

@article{EPTA:2023fyk,
    author = "Antoniadis, J. and others",
    collaboration = "EPTA, InPTA",
    title = "{The second data release from the European Pulsar Timing Array - III. Search for gravitational wave signals}",
    eprint = "2306.16214",
    archivePrefix = "arXiv",
    primaryClass = "astro-ph.HE",
    doi = "10.1051/0004-6361/202346844",
    journal = "Astron. Astrophys.",
    volume = "678",
    pages = "A50",
    year = "2023"
}

@article{Zic:2023gta,
    author = "Zic, Andrew and others",
    title = "{The Parkes Pulsar Timing Array third data release}",
    eprint = "2306.16230",
    archivePrefix = "arXiv",
    primaryClass = "astro-ph.HE",
    doi = "10.1017/pasa.2023.36",
    journal = "Publ. Astron. Soc. Austral.",
    volume = "40",
    pages = "e049",
    year = "2023"
}

@article{Reardon:2023zen,
    author = "Reardon, Daniel J. and others",
    title = "{The Gravitational-wave Background Null Hypothesis: Characterizing Noise in Millisecond Pulsar Arrival Times with the Parkes Pulsar Timing Array}",
    eprint = "2306.16229",
    archivePrefix = "arXiv",
    primaryClass = "astro-ph.HE",
    doi = "10.3847/2041-8213/acdd03",
    journal = "Astrophys. J. Lett.",
    volume = "951",
    number = "1",
    pages = "L7",
    year = "2023"
}

@article{Reardon:2023gzh,
    author = "Reardon, Daniel J. and others",
    collaboration = "PPTA",
    title = "{Search for an Isotropic Gravitational-wave Background with the Parkes Pulsar Timing Array}",
    eprint = "2306.16215",
    archivePrefix = "arXiv",
    primaryClass = "astro-ph.HE",
    doi = "10.3847/2041-8213/acdd02",
    journal = "Astrophys. J. Lett.",
    volume = "951",
    pages = "L6",
    year = "2023"
}

@article{Xu:2023wog,
    author = "Xu, Heng and others",
    collaboration = "CPTA",
    title = "{Searching for the Nano-Hertz Stochastic Gravitational Wave Background with the Chinese Pulsar Timing Array Data Release I}",
    eprint = "2306.16216",
    archivePrefix = "arXiv",
    primaryClass = "astro-ph.HE",
    doi = "10.1088/1674-4527/acdfa5",
    journal = "Res. Astron. Astrophys.",
    volume = "23",
    pages = "075024",
    year = "2023"
}

@article{InternationalPulsarTimingArray:2023mzf,
    author = "Agazie, G. and others",
    collaboration = "International Pulsar Timing Array",
    title = "{Comparing Recent Pulsar Timing Array Results on the Nanohertz Stochastic Gravitational-wave Background}",
    eprint = "2309.00693",
    archivePrefix = "arXiv",
    primaryClass = "astro-ph.HE",
    doi = "10.3847/1538-4357/ad36be",
    journal = "Astrophys. J.",
    volume = "966",
    number = "1",
    pages = "105",
    year = "2024"
}

@article{Miles:2024rjc,
    author = "Miles, Matthew T. and others",
    title = "{The MeerKAT Pulsar Timing Array: the 4.5-yr data release and the noise and stochastic signals of the millisecond pulsar population}",
    eprint = "2412.01148",
    archivePrefix = "arXiv",
    primaryClass = "astro-ph.HE",
    doi = "10.1093/mnras/stae2572",
    journal = "Mon. Not. Roy. Astron. Soc.",
    volume = "536",
    number = "2",
    pages = "1467--1488",
    year = "2024"
}

@article{Miles:2024seg,
    author = "Miles, Matthew T. and others",
    title = "{The MeerKAT Pulsar Timing Array: The first search for gravitational waves with the MeerKAT radio telescope}",
    eprint = "2412.01153",
    archivePrefix = "arXiv",
    primaryClass = "astro-ph.HE",
    doi = "10.1093/mnras/stae2571",
    journal = "Mon. Not. Roy. Astron. Soc.",
    volume = "536",
    number = "2",
    pages = "1489--1500",
    year = "2024"
}

@article{Tarafdar:2022toa,
    author = "Tarafdar, Pratik and others",
    title = "{The Indian Pulsar Timing Array: First data release}",
    eprint = "2206.09289",
    archivePrefix = "arXiv",
    primaryClass = "astro-ph.IM",
    doi = "10.1017/pasa.2022.46",
    journal = "Publ. Astron. Soc. Austral.",
    volume = "39",
    pages = "e053",
    year = "2022"
}

@article{Rana:2025ano,
    author = "Rana, Prerna and others",
    title = "{The Indian Pulsar Timing Array Data Release 2: I. Dataset and Timing Analysis}",
    eprint = "2506.16769",
    archivePrefix = "arXiv",
    primaryClass = "astro-ph.IM",
    doi = "10.1017/pasa.2025.10066",
    journal = "Publ. Astron. Soc. Austral.",
    volume = "42",
    pages = "e108",
    month = "7",
    year = "2025"
}

@article{Tahbildar:2026sqj,
    author = "Tahbildar, Hemanga and others",
    title = "{The Indian Pulsar Timing Array Data Release 2: III. Search for a Stochastic Gravitational Wave Background}",
    eprint = "2608.02808",
    archivePrefix = "arXiv",
    primaryClass = "astro-ph.HE",
    year = "2026"
}

@article{Yu:2025dor,
    author = "Yu, Wang-Wei and Allen, Bruce",
    title = "{Stochastic gravitational-wave background search using data from five pulsar timing arrays}",
    eprint = "2512.08666",
    archivePrefix = "arXiv",
    primaryClass = "astro-ph.CO",
    year = "2025"
}

@article{Shaifullah:2026xcq,
    author = "Shaifullah, G. M.",
    collaboration = "IPTA",
    title = "{From a Rumble to a Roar: The International Pulsar Timing Array's Third Data Release}",
    doi = "10.1088/1742-6596/3177/1/012065",
    journal = "J. Phys. Conf. Ser.",
    volume = "3177",
    number = "1",
    pages = "012065",
    year = "2026"
}

@article{Allen:1997ad,
    author = "Allen, Bruce and Romano, Joseph D.",
    title = "{Detecting a stochastic background of gravitational radiation: Signal processing strategies and sensitivities}",
    eprint = "gr-qc/9710117",
    archivePrefix = "arXiv",
    reportNumber = "WISC-MILW-97-TH-14",
    doi = "10.1103/PhysRevD.59.102001",
    journal = "Phys. Rev. D",
    volume = "59",
    pages = "102001",
    year = "1999"
}

@article{Maggiore:1999vm,
    author = "Maggiore, Michele",
    title = "{Gravitational wave experiments and early universe cosmology}",
    eprint = "gr-qc/9909001",
    archivePrefix = "arXiv",
    reportNumber = "IFUP-TH-20-99",
    doi = "10.1016/S0370-1573(99)00102-7",
    journal = "Phys. Rept.",
    volume = "331",
    pages = "283--367",
    year = "2000"
}

@article{Romano:2016dpx,
    author = "Romano, Joseph D. and Cornish, Neil J.",
    title = "{Detection methods for stochastic gravitational-wave backgrounds: a unified treatment}",
    eprint = "1608.06889",
    archivePrefix = "arXiv",
    primaryClass = "gr-qc",
    doi = "10.1007/s41114-017-0004-1",
    journal = "Living Rev. Rel.",
    volume = "20",
    number = "1",
    pages = "2",
    year = "2017"
}

@article{Rajagopal:1994zj,
    author = "Rajagopal, Mohan and Romani, Roger W.",
    title = "{Ultralow frequency gravitational radiation from massive black hole binaries}",
    eprint = "astro-ph/9412038",
    archivePrefix = "arXiv",
    doi = "10.1086/175813",
    journal = "Astrophys. J.",
    volume = "446",
    pages = "543--549",
    year = "1995"
}

@article{Jaffe:2002rt,
    author = "Jaffe, Andrew H. and Backer, Donald C.",
    title = "{Gravitational waves probe the coalescence rate of massive black hole binaries}",
    eprint = "astro-ph/0210148",
    archivePrefix = "arXiv",
    doi = "10.1086/345443",
    journal = "Astrophys. J.",
    volume = "583",
    pages = "616--631",
    year = "2003"
}

@article{Wyithe:2002ep,
    author = "Wyithe, J. Stuart B. and Loeb, Abraham",
    title = "{Low - frequency gravitational waves from massive black hole binaries: Predictions for LISA and pulsar timing arrays}",
    eprint = "astro-ph/0211556",
    archivePrefix = "arXiv",
    doi = "10.1086/375187",
    journal = "Astrophys. J.",
    volume = "590",
    pages = "691--706",
    year = "2003"
}

@article{Sesana:2004sp,
    author = "Sesana, Alberto and Haardt, Francesco and Madau, Piero and Volonteri, Marta",
    title = "{Low - frequency gravitational radiation from coalescing massive black hole binaries in hierarchical cosmologies}",
    eprint = "astro-ph/0401543",
    archivePrefix = "arXiv",
    doi = "10.1086/422185",
    journal = "Astrophys. J.",
    volume = "611",
    pages = "623--632",
    year = "2004"
}

@article{Sesana:2008mz,
    author = "Sesana, Alberto and Vecchio, Alberto and Colacino, Carlo Nicola",
    title = "{The stochastic gravitational-wave background from massive black hole binary systems: implications for observations with Pulsar Timing Arrays}",
    eprint = "0804.4476",
    archivePrefix = "arXiv",
    primaryClass = "astro-ph",
    doi = "10.1111/j.1365-2966.2008.13682.x",
    journal = "Mon. Not. Roy. Astron. Soc.",
    volume = "390",
    pages = "192--209",
    year = "2008"
}

@article{Sesana:2012ak,
    author = "Sesana, A.",
    title = "{Systematic investigation of the expected gravitational wave signal from supermassive black hole binaries in the pulsar timing band}",
    eprint = "1211.5375",
    archivePrefix = "arXiv",
    primaryClass = "astro-ph.CO",
    doi = "10.1093/mnrasl/slt034",
    journal = "Mon. Not. Roy. Astron. Soc.",
    volume = "433",
    pages = "L1--L5",
    year = "2013"
}

@article{Ravi:2014nua,
    author = "Ravi, V. and Wyithe, J. S. B. and Shannon, R. M. and Hobbs, G.",
    title = "{Prospects for gravitational-wave detection and supermassive black hole astrophysics with pulsar timing arrays}",
    eprint = "1406.5297",
    archivePrefix = "arXiv",
    primaryClass = "astro-ph.CO",
    doi = "10.1093/mnras/stu2659",
    journal = "Mon. Not. Roy. Astron. Soc.",
    volume = "447",
    pages = "2772--2783",
    year = "2015"
}

@article{Kelley:2017lek,
    author = "Kelley, Luke Zoltan and Blecha, Laura and Hernquist, Lars and Sesana, Alberto and Taylor, Stephen R.",
    title = "{The Gravitational Wave Background from Massive Black Hole Binaries in Illustris: spectral features and time to detection with pulsar timing arrays}",
    eprint = "1702.02180",
    archivePrefix = "arXiv",
    primaryClass = "astro-ph.HE",
    doi = "10.1093/mnras/stx1638",
    journal = "Mon. Not. Roy. Astron. Soc.",
    volume = "471",
    number = "4",
    pages = "4508--4526",
    year = "2017"
}

@article{Begelman:1980vb,
    author = "Begelman, M. C. and Blandford, R. D. and Rees, M. J.",
    title = "{Massive black hole binaries in active galactic nuclei}",
    doi = "10.1038/287307a0",
    journal = "Nature",
    volume = "287",
    pages = "307--309",
    year = "1980"
}

@article{Quinlan:1996vp,
    author = "Quinlan, Gerald D.",
    title = "{The dynamical evolution of massive black hole binaries - I. hardening in a fixed stellar background}",
    eprint = "astro-ph/9601092",
    archivePrefix = "arXiv",
    reportNumber = "RUTGERS-ASTROPHYSICS-PREPRINT-SERIES-NO-187",
    doi = "10.1016/S1384-1076(96)00003-6",
    journal = "New Astron.",
    volume = "1",
    pages = "35--56",
    year = "1996"
}

@article{Milosavljevic:2002bn,
    author = "Milosavljevic, Milos and Merritt, David",
    title = "{Long term evolution of massive black hole binaries}",
    eprint = "astro-ph/0212459",
    archivePrefix = "arXiv",
    doi = "10.1086/378086",
    journal = "Astrophys. J.",
    volume = "596",
    pages = "860--878",
    year = "2003"
}

@article{Sesana:2006xw,
    author = "Sesana, Alberto and Haardt, Francesco and Madau, Piero",
    title = "{Interaction of massive black hole binaries with their stellar environment. 1. Ejection of hypervelocity stars}",
    eprint = "astro-ph/0604299",
    archivePrefix = "arXiv",
    doi = "10.1086/507596",
    journal = "Astrophys. J.",
    volume = "651",
    pages = "392--400",
    year = "2006"
}

@article{Kocsis:2010xa,
    author = "Kocsis, Bence and Sesana, Alberto",
    title = "{Gas driven massive black hole binaries: signatures in the nHz gravitational wave background}",
    eprint = "1002.0584",
    archivePrefix = "arXiv",
    primaryClass = "astro-ph.CO",
    doi = "10.1111/j.1365-2966.2010.17782.x",
    journal = "Mon. Not. Roy. Astron. Soc.",
    volume = "411",
    pages = "1467--1479",
    year = "2011"
}

@article{Kelley:2016gse,
    author = "Kelley, Luke Zoltan and Blecha, Laura and Hernquist, Lars",
    title = "{Massive Black Hole Binary Mergers in Dynamical Galactic Environments}",
    eprint = "1606.01900",
    archivePrefix = "arXiv",
    primaryClass = "astro-ph.HE",
    doi = "10.1093/mnras/stw2452",
    journal = "Mon. Not. Roy. Astron. Soc.",
    volume = "464",
    number = "3",
    pages = "3131--3157",
    year = "2017"
}

@article{Phinney:2001di,
    author = "Phinney, E. S.",
    title = "{A Practical theorem on gravitational wave backgrounds}",
    eprint = "astro-ph/0108028",
    archivePrefix = "arXiv",
    year = "2001"
}

@article{Chen:2016kax,
    author = "Chen, Siyuan and Middleton, Hannah and Sesana, Alberto and Del Pozzo, Walter and Vecchio, Alberto",
    title = "{Probing the assembly history and dynamical evolution of massive black hole binaries with pulsar timing arrays}",
    eprint = "1612.02826",
    archivePrefix = "arXiv",
    primaryClass = "astro-ph.HE",
    doi = "10.1093/mnras/stx475",
    journal = "Mon. Not. Roy. Astron. Soc.",
    volume = "468",
    number = "1",
    pages = "404--417",
    note = "[Erratum: Mon. Not. Roy. Astron. Soc. 469, 2455 (2017)]",
    year = "2017"
}

@article{Raidal:2024odr,
    author = "Raidal, Juhan and Urrutia, Juan and Vaskonen, Ville and Veerm{\"a}e, Hardi",
    title = "{Eccentricity effects on the supermassive black hole gravitational wave background}",
    eprint = "2406.05125",
    archivePrefix = "arXiv",
    primaryClass = "astro-ph.CO",
    doi = "10.1051/0004-6361/202451345",
    journal = "Astron. Astrophys.",
    volume = "691",
    pages = "A212",
    year = "2024"
}

@article{EPTA:2023xxk,
    author = "Antoniadis, J. and others",
    collaboration = "EPTA, InPTA",
    title = "{The second data release from the European Pulsar Timing Array - IV. Implications for massive black holes, dark matter, and the early Universe}",
    eprint = "2306.16227",
    archivePrefix = "arXiv",
    primaryClass = "astro-ph.CO",
    doi = "10.1051/0004-6361/202347433",
    journal = "Astron. Astrophys.",
    volume = "685",
    pages = "A94",
    year = "2024"
}

@article{Middleton:2015oda,
    author = "Middleton, Hannah and Del Pozzo, Walter and Farr, Will M. and Sesana, Alberto and Vecchio, Alberto",
    title = "{Astrophysical constraints on massive black hole binary evolution from Pulsar Timing Arrays}",
    eprint = "1507.00992",
    archivePrefix = "arXiv",
    primaryClass = "astro-ph.CO",
    doi = "10.1093/mnrasl/slv150",
    journal = "Mon. Not. Roy. Astron. Soc.",
    volume = "455",
    number = "1",
    pages = "L72--L76",
    year = "2016"
}

@article{Middleton:2020asl,
    author = "Middleton, H. and Sesana, A. and Chen, S. and Vecchio, A. and Del Pozzo, W. and Rosado, P. A.",
    title = "{Massive black hole binary systems and the NANOGrav 12.5 yr results}",
    eprint = "2011.01246",
    archivePrefix = "arXiv",
    primaryClass = "astro-ph.HE",
    doi = "10.1093/mnrasl/slab008",
    journal = "Mon. Not. Roy. Astron. Soc.",
    volume = "502",
    number = "1",
    pages = "L99--L103",
    note = "[Erratum: Mon. Not. Roy. Astron. Soc. 526, L34 (2023)]",
    year = "2021"
}

@article{Chen:2018znx,
    author = "Chen, Siyuan and Sesana, Alberto and Conselice, Christopher J.",
    title = "{Constraining astrophysical observables of Galaxy and Supermassive Black Hole Binary Mergers using Pulsar Timing Arrays}",
    eprint = "1810.04184",
    archivePrefix = "arXiv",
    primaryClass = "astro-ph.GA",
    doi = "10.1093/mnras/stz1722",
    journal = "Mon. Not. Roy. Astron. Soc.",
    volume = "488",
    number = "1",
    pages = "401--418",
    year = "2019"
}

@article{Ellis:2023dgf,
    author = "Ellis, John and Fairbairn, Malcolm and H{\"u}tsi, Gert and Raidal, Juhan and Urrutia, Juan and Vaskonen, Ville and Veerm{\"a}e, Hardi",
    title = "{Gravitational waves from supermassive black hole binaries in light of the NANOGrav 15-year data}",
    eprint = "2306.17021",
    archivePrefix = "arXiv",
    primaryClass = "astro-ph.CO",
    doi = "10.1103/PhysRevD.109.L021302",
    journal = "Phys. Rev. D",
    volume = "109",
    number = "2",
    pages = "L021302",
    year = "2024"
}

@article{Ellis:2023oxs,
    author = {Ellis, John and Fairbairn, Malcolm and Franciolini, Gabriele and H{\"u}tsi, Gert and Iovino, Antonio and Lewicki, Marek and Raidal, Martti and Urrutia, Juan and Vaskonen, Ville and Veerm{\"a}e, Hardi},
    title = "{What is the source of the PTA GW signal?}",
    eprint = "2308.08546",
    archivePrefix = "arXiv",
    primaryClass = "astro-ph.CO",
    reportNumber = "KCL-PH-TH/2023-43, CERN-TH-2023-153, AION-REPORT/2023-08",
    doi = "10.1103/PhysRevD.109.023522",
    journal = "Phys. Rev. D",
    volume = "109",
    number = "2",
    pages = "023522",
    year = "2024"
}

@article{Bi:2023tib,
    author = "Bi, Yan-Chen and Wu, Yu-Mei and Chen, Zu-Cheng and Huang, Qing-Guo",
    title = "{Implications for the supermassive black hole binaries from the NANOGrav 15-year data set}",
    eprint = "2307.00722",
    archivePrefix = "arXiv",
    primaryClass = "astro-ph.CO",
    doi = "10.1007/s11433-023-2252-4",
    journal = "Sci. China Phys. Mech. Astron.",
    volume = "66",
    number = "12",
    pages = "120402",
    year = "2023"
}

@article{Izquierdo-Villalba:2021prf,
    author = "Izquierdo-Villalba, David and Sesana, Alberto and Bonoli, Silvia and Colpi, Monica",
    title = "{Massive black hole evolution models confronting the n-Hz amplitude of the stochastic gravitational wave background}",
    eprint = "2108.11671",
    archivePrefix = "arXiv",
    primaryClass = "astro-ph.GA",
    doi = "10.1093/mnras/stab3239",
    journal = "Mon. Not. Roy. Astron. Soc.",
    volume = "509",
    number = "3",
    pages = "3488--3503",
    year = "2021"
}

@article{Casey-Clyde:2021xro,
    author = "Casey-Clyde, J. Andrew and Mingarelli, Chiara M. F. and Greene, Jenny E. and Pardo, Kris and Na{\~n}ez, Morgan and Goulding, Andy D.",
    title = "{A Quasar-based Supermassive Black Hole Binary Population Model: Implications for the Gravitational Wave Background}",
    eprint = "2107.11390",
    archivePrefix = "arXiv",
    primaryClass = "astro-ph.HE",
    doi = "10.3847/1538-4357/ac32de",
    journal = "Astrophys. J.",
    volume = "924",
    number = "2",
    pages = "93",
    year = "2022"
}

@article{Sykes:2022rzh,
    author = "Sykes, Bailey and Middleton, Hannah and Melatos, Andrew and Di Matteo, Tiziana and DeGraf, Colin and Bhowmick, Aklant",
    title = "{An estimate of the stochastic gravitational wave background from the MassiveBlackII simulation}",
    eprint = "2202.05410",
    archivePrefix = "arXiv",
    primaryClass = "astro-ph.GA",
    doi = "10.1093/mnras/stac388",
    journal = "Mon. Not. Roy. Astron. Soc.",
    volume = "511",
    number = "4",
    pages = "5241--5250",
    year = "2022"
}

@article{Siwek:2020adv,
    author = "Siwek, Magdalena S. and Kelley, Luke Zoltan and Hernquist, Lars",
    title = "{The effect of differential accretion on the Gravitational Wave Background and the present day MBH Binary population}",
    eprint = "2005.09010",
    archivePrefix = "arXiv",
    primaryClass = "astro-ph.GA",
    doi = "10.1093/mnras/staa2361",
    journal = "Mon. Not. Roy. Astron. Soc.",
    volume = "498",
    number = "1",
    pages = "537--547",
    year = "2020"
}

@article{Becsy:2022pnr,
    author = "B{\'e}csy, Bence and Cornish, Neil J. and Kelley, Luke Zoltan",
    title = "{Exploring Realistic Nanohertz Gravitational-wave Backgrounds}",
    eprint = "2207.01607",
    archivePrefix = "arXiv",
    primaryClass = "astro-ph.HE",
    doi = "10.3847/1538-4357/aca1b2",
    journal = "Astrophys. J.",
    volume = "941",
    number = "2",
    pages = "119",
    year = "2022"
}

@article{Chen:2025wel,
    author = "Chen, Nianyi and Di Matteo, Tiziana and Zhou, Yihao and Kelley, Luke Zoltan and Blecha, Laura and Ni, Yueying and Bird, Simeon and Yang, Yanhui and Croft, Rupert",
    title = "{The Gravitational Wave Background from Massive Black Holes in the ASTRID Simulation}",
    eprint = "2502.01024",
    archivePrefix = "arXiv",
    primaryClass = "astro-ph.GA",
    doi = "10.3847/2041-8213/adefe2",
    journal = "Astrophys. J. Lett.",
    volume = "991",
    number = "1",
    pages = "L19",
    year = "2025"
}

@article{Bonoli:2025qml,
    author = "Bonoli, Silvia and Izquierdo-Villalba, David and Spinoso, Daniele and Colpi, Monica and Sesana, Alberto and Polkas, Markos and Springel, Volker",
    title = "{Constraints on the early growth of massive black holes from PTA and JWST with L-GalaxiesBH}",
    eprint = "2509.12325",
    archivePrefix = "arXiv",
    primaryClass = "astro-ph.GA",
    year = "2025"
}

@article{Sato-Polito:2023gym,
    author = "Sato-Polito, Gabriela and Zaldarriaga, Matias and Quataert, Eliot",
    title = "{Where are the supermassive black holes measured by PTAs?}",
    eprint = "2312.06756",
    archivePrefix = "arXiv",
    primaryClass = "astro-ph.CO",
    doi = "10.1103/PhysRevD.110.063020",
    journal = "Phys. Rev. D",
    volume = "110",
    number = "6",
    pages = "063020",
    year = "2024"
}

@article{Sato-Polito:2024lew,
    author = "Sato-Polito, Gabriela and Zaldarriaga, Matias",
    title = "{Distribution of the gravitational-wave background from supermassive black holes}",
    eprint = "2406.17010",
    archivePrefix = "arXiv",
    primaryClass = "astro-ph.CO",
    doi = "10.1103/PhysRevD.111.023043",
    journal = "Phys. Rev. D",
    volume = "111",
    number = "2",
    pages = "023043",
    year = "2025"
}

@article{Kormendy:2013dxa,
    author = "Kormendy, John and Ho, Luis C.",
    title = "{Coevolution (Or Not) of Supermassive Black Holes and Host Galaxies}",
    eprint = "1304.7762",
    archivePrefix = "arXiv",
    primaryClass = "astro-ph.CO",
    doi = "10.1146/annurev-astro-082708-101811",
    journal = "Ann. Rev. Astron. Astrophys.",
    volume = "51",
    pages = "511--653",
    year = "2013"
}

@article{McConnell:2012hz,
    author = "McConnell, Nicholas J. and Ma, Chung-Pei",
    title = "{Revisiting the Scaling Relations of Black Hole Masses and Host Galaxy Properties}",
    eprint = "1211.2816",
    archivePrefix = "arXiv",
    primaryClass = "astro-ph.CO",
    doi = "10.1088/0004-637X/764/2/184",
    journal = "Astrophys. J.",
    volume = "764",
    pages = "184",
    year = "2013"
}

@article{Reines:2015nyy,
    author = "Reines, Amy E. and Volonteri, Marta",
    title = "{Relations Between Central Black Hole Mass and Total Galaxy Stellar Mass in the Local Universe}",
    eprint = "1508.06274",
    archivePrefix = "arXiv",
    primaryClass = "astro-ph.GA",
    doi = "10.1088/0004-637X/813/2/82",
    journal = "Astrophys. J.",
    volume = "813",
    number = "2",
    pages = "82",
    note = "[Erratum: Astrophys. J. 879, 133 (2019)]",
    year = "2015"
}

@article{Mingarelli:2025skf,
    author = "Mingarelli, C. M. F. and others",
    title = "{Insights into Supermassive Black Hole Mergers from the Gravitational Wave Background}",
    eprint = "2501.08956",
    archivePrefix = "arXiv",
    primaryClass = "astro-ph.HE",
    doi = "10.1038/s41550-025-02482-1",
    journal = "Nature Astron.",
    volume = "9",
    pages = "183--184",
    year = "2025"
}

@article{Lapi:2025wxt,
    author = "Lapi, Andrea and Shankar, Francesco and Bosi, Michele and Roberts, Daniel and Fu, Hao and Varadarajan, Karthik M. and Boco, Lumen",
    title = "{Semi-empirical Framework of Supermassive Black Hole Evolution: Highlighting a possible tension between Demographics and Gravitational Wave Background}",
    eprint = "2507.15436",
    archivePrefix = "arXiv",
    primaryClass = "astro-ph.CO",
    doi = "10.1088/1475-7516/2026/02/001",
    journal = "JCAP",
    volume = "02",
    pages = "001",
    year = "2026"
}

@article{NANOGrav:2023hvm,
    author = "Afzal, Adeela and others",
    collaboration = "NANOGrav",
    title = "{The NANOGrav 15 yr Data Set: Search for Signals from New Physics}",
    eprint = "2306.16219",
    archivePrefix = "arXiv",
    primaryClass = "astro-ph.HE",
    doi = "10.3847/2041-8213/acdc91",
    journal = "Astrophys. J. Lett.",
    volume = "951",
    pages = "L11",
    year = "2023"
}

@article{Figueroa:2023zhu,
    author = "Figueroa, Daniel G. and Pieroni, Mauro and Ricciardone, Angelo and Simakachorn, Peera",
    title = "{Cosmological Background Interpretation of Pulsar Timing Array Data}",
    eprint = "2307.02399",
    archivePrefix = "arXiv",
    primaryClass = "astro-ph.CO",
    reportNumber = "CERN-TH-2023-132",
    doi = "10.1103/PhysRevLett.132.171002",
    journal = "Phys. Rev. Lett.",
    volume = "132",
    number = "17",
    pages = "171002",
    year = "2024"
}

@article{Franciolini:2023pbf,
    author = "Franciolini, Gabriele and Iovino, Antonio Junior and Vaskonen, Ville and Veermae, Hardi",
    title = "{Recent Gravitational Wave Observation by Pulsar Timing Arrays and Primordial Black Holes: The Importance of Non-Gaussianities}",
    eprint = "2306.17149",
    archivePrefix = "arXiv",
    primaryClass = "astro-ph.CO",
    doi = "10.1103/PhysRevLett.131.201401",
    journal = "Phys. Rev. Lett.",
    volume = "131",
    number = "20",
    pages = "201401",
    year = "2023"
}

@article{Franciolini:2023wjm,
    author = "Franciolini, Gabriele and Racco, Davide and Rompineve, Fabrizio",
    title = "{Footprints of the QCD Crossover on Cosmological Gravitational Waves at Pulsar Timing Arrays}",
    eprint = "2306.17136",
    archivePrefix = "arXiv",
    primaryClass = "astro-ph.CO",
    reportNumber = "CERN-TH-2023-080",
    doi = "10.1103/PhysRevLett.132.081001",
    journal = "Phys. Rev. Lett.",
    volume = "132",
    number = "8",
    pages = "081001",
    year = "2024",
    note = "[Erratum: Phys.Rev.Lett. 133, 189901 (2024)]"
}

@article{Ellis:2020ena,
    author = "Ellis, John and Lewicki, Marek",
    title = "{Cosmic String Interpretation of NANOGrav Pulsar Timing Data}",
    eprint = "2009.06555",
    archivePrefix = "arXiv",
    primaryClass = "astro-ph.CO",
    reportNumber = "KCL-PH-TH/2020-53, CERN-TH-2020-150",
    doi = "10.1103/PhysRevLett.126.041304",
    journal = "Phys. Rev. Lett.",
    volume = "126",
    number = "4",
    pages = "041304",
    year = "2021"
}

@article{Blasi:2020mfx,
    author = "Blasi, Simone and Brdar, Vedran and Schmitz, Kai",
    title = "{Has NANOGrav found first evidence for cosmic strings?}",
    eprint = "2009.06607",
    archivePrefix = "arXiv",
    primaryClass = "astro-ph.CO",
    reportNumber = "CERN-TH-2020-151",
    doi = "10.1103/PhysRevLett.126.041305",
    journal = "Phys. Rev. Lett.",
    volume = "126",
    number = "4",
    pages = "041305",
    year = "2021"
}

@article{Chen:2026mid,
    author = "Chen, Yiqin and others",
    title = "{Searching for Anisotropy in the Gravitational Wave Background Using the Parkes Pulsar Timing Array}",
    eprint = "2602.11529",
    archivePrefix = "arXiv",
    primaryClass = "astro-ph.HE",
    doi = "10.1103/czxp-zrd6",
    journal = "Phys. Rev. D",
    volume = "113",
    number = "4",
    pages = "043042",
    year = "2026"
}

@article{Sesana:2008xk,
    author = "Sesana, A. and Vecchio, A. and Volonteri, M.",
    title = "{Gravitational waves from resolvable massive black hole binary systems and observations with Pulsar Timing Arrays}",
    eprint = "0809.3412",
    archivePrefix = "arXiv",
    primaryClass = "astro-ph",
    doi = "10.1111/j.1365-2966.2009.14499.x",
    journal = "Mon. Not. Roy. Astron. Soc.",
    volume = "394",
    pages = "2255--2265",
    year = "2009"
}

@article{Babak:2011mr,
    author = "Babak, Stanislav and Sesana, Alberto",
    title = "{Resolving multiple supermassive black hole binaries with pulsar timing arrays}",
    eprint = "1112.1075",
    archivePrefix = "arXiv",
    primaryClass = "astro-ph.CO",
    doi = "10.1103/PhysRevD.85.044034",
    journal = "Phys. Rev. D",
    volume = "85",
    pages = "044034",
    year = "2012"
}

@article{Rosado:2015epa,
    author = "Rosado, Pablo A. and Sesana, Alberto and Gair, Jonathan",
    title = "{Expected properties of the first gravitational wave signal detected with pulsar timing arrays}",
    eprint = "1503.04803",
    archivePrefix = "arXiv",
    primaryClass = "gr-qc",
    doi = "10.1093/mnras/stv1098",
    journal = "Mon. Not. Roy. Astron. Soc.",
    volume = "451",
    pages = "2417--2433",
    year = "2015"
}

@article{Kelley:2017vox,
    author = "Kelley, Luke Zoltan and Blecha, Laura and Hernquist, Lars and Sesana, Alberto and Taylor, Stephen R.",
    title = "{Single Sources in the Low-Frequency Gravitational Wave Sky: properties and time to detection by pulsar timing arrays}",
    eprint = "1711.00075",
    archivePrefix = "arXiv",
    primaryClass = "astro-ph.HE",
    doi = "10.1093/mnras/sty689",
    journal = "Mon. Not. Roy. Astron. Soc.",
    volume = "477",
    number = "1",
    pages = "964--976",
    year = "2018"
}

@article{NANOGrav:2023pdq,
    author = "Agazie, Gabriella and others",
    collaboration = "NANOGrav",
    title = "{The NANOGrav 15 yr Data Set: Bayesian Limits on Gravitational Waves from Individual Supermassive Black Hole Binaries}",
    eprint = "2306.16222",
    archivePrefix = "arXiv",
    primaryClass = "astro-ph.HE",
    doi = "10.3847/2041-8213/ace18a",
    journal = "Astrophys. J. Lett.",
    volume = "951",
    pages = "L50",
    year = "2023"
}

@article{EPTA:2023gyr,
    author = "Antoniadis, J. and others",
    collaboration = "EPTA, InPTA",
    title = "{The second data release from the European Pulsar Timing Array: V. Search for continuous gravitational wave signals}",
    eprint = "2306.16226",
    archivePrefix = "arXiv",
    primaryClass = "astro-ph.HE",
    doi = "10.1051/0004-6361/202348568",
    journal = "Astron. Astrophys.",
    volume = "690",
    pages = "A118",
    year = "2024"
}

@article{NANOGrav:2025gqp,
    author = "Agarwal, Nikita and others",
    collaboration = "NANOGrav",
    title = "{The NANOGrav 15 yr Data Set: Targeted Searches for Supermassive Black Hole Binaries}",
    eprint = "2508.16534",
    archivePrefix = "arXiv",
    primaryClass = "astro-ph.HE",
    doi = "10.3847/2041-8213/ae3719",
    journal = "Astrophys. J. Lett.",
    volume = "998",
    number = "1",
    pages = "L11",
    year = "2026"
}

@article{Zhao:2025pgg,
    author = "Zhao, Shi-Yi and others",
    title = "{Searching for continuous gravitational waves in the Parkes Pulsar Timing Array Data Release 3}",
    eprint = "2508.13944",
    archivePrefix = "arXiv",
    primaryClass = "gr-qc",
    doi = "10.3847/1538-4357/ae0719",
    journal = "Astrophys. J.",
    volume = "992",
    number = "2",
    pages = "181",
    year = "2025"
}

@article{Klein:2015hvg,
    author = "Klein, Antoine and others",
    title = "{Science with the space-based interferometer eLISA: Supermassive black hole binaries}",
    eprint = "1511.05581",
    archivePrefix = "arXiv",
    primaryClass = "gr-qc",
    doi = "10.1103/PhysRevD.93.024003",
    journal = "Phys. Rev. D",
    volume = "93",
    number = "2",
    pages = "024003",
    year = "2016"
}

@article{Babak:2021mhe,
    author = "Babak, Stanislav and Petiteau, Antoine and Hewitson, Martin",
    title = "{LISA Sensitivity and SNR Calculations}",
    eprint = "2108.01167",
    archivePrefix = "arXiv",
    primaryClass = "astro-ph.IM",
    reportNumber = "LISA-LCST-SGS-TN-001",
    month = "8",
    year = "2021"
}

@article{Robson:2018ifk,
    author = "Robson, Travis and Cornish, Neil J. and Liu, Chang",
    title = "{The construction and use of LISA sensitivity curves}",
    eprint = "1803.01944",
    archivePrefix = "arXiv",
    primaryClass = "astro-ph.HE",
    doi = "10.1088/1361-6382/ab1101",
    journal = "Class. Quant. Grav.",
    volume = "36",
    number = "10",
    pages = "105011",
    year = "2019"
}

@article{Mashhoon:1981wn,
    author = "Mashhoon, Bahram and Carr, Bernard J. and Hu, B. L.",
    title = "{The Influence of Cosmological Gravitational Waves on a Newtonian Binary System}",
    doi = "10.1086/158957",
    journal = "Astrophys. J.",
    volume = "246",
    pages = "569--591",
    year = "1981"
}

@article{Hui:2012yp,
    author = "Hui, Lam and McWilliams, Sean T. and Yang, I-Sheng",
    title = "{Binary systems as resonance detectors for gravitational waves}",
    eprint = "1212.2623",
    archivePrefix = "arXiv",
    primaryClass = "gr-qc",
    doi = "10.1103/PhysRevD.87.084009",
    journal = "Phys. Rev. D",
    volume = "87",
    number = "8",
    pages = "084009",
    year = "2013"
}

@article{Blas:2021mpc,
    author = "Blas, Diego and Jenkins, Alexander C.",
    title = "{Detecting stochastic gravitational waves with binary resonance}",
    eprint = "2107.04063",
    archivePrefix = "arXiv",
    primaryClass = "gr-qc",
    reportNumber = "KCL-PH-TH/2021-34",
    doi = "10.1103/PhysRevD.105.064021",
    journal = "Phys. Rev. D",
    volume = "105",
    number = "6",
    pages = "064021",
    year = "2022"
}

@article{Blas:2021mqw,
    author = "Blas, Diego and Jenkins, Alexander C.",
    title = "{Bridging the $\mu$Hz Gap in the Gravitational-Wave Landscape with Binary Resonances}",
    eprint = "2107.04601",
    archivePrefix = "arXiv",
    primaryClass = "astro-ph.CO",
    reportNumber = "KCL-PH-TH/2021-33",
    doi = "10.1103/PhysRevLett.128.101103",
    journal = "Phys. Rev. Lett.",
    volume = "128",
    number = "10",
    pages = "101103",
    year = "2022"
}

@inproceedings{Blas:2025lzc,
    author = "Blas, Diego and Bourgoin, Adrien and Foster, Joshua W. and Hees, Aurelien and Herrero-Valea, M{\'\i}riam and Jenkins, Alexander C. and Xue, Xiao",
    title = "{Binary systems as gravitational wave detectors}",
    booktitle = "{59th Rencontres de Moriond on Gravitation}",
    eprint = "2506.11802",
    archivePrefix = "arXiv",
    primaryClass = "gr-qc",
    reportNumber = "FERMILAB-CONF-25-0404-T",
    month = "6",
    year = "2025"
}

@article{Foster:2025nzf,
    author = "Foster, Joshua W. and Blas, Diego and Bourgoin, Adrien and Hees, Aurelien and Herrero-Valea, M{\'\i}riam and Jenkins, Alexander C. and Xue, Xiao",
    title = "{Discovering $\mu$Hz Gravitational Waves and Ultralight Dark Matter with Binary Resonances}",
    eprint = "2504.15334",
    archivePrefix = "arXiv",
    primaryClass = "astro-ph.CO",
    reportNumber = "FERMILAB-PUB-25-0091-T",
    doi = "10.1103/qyvw-kb4d",
    journal = "Phys. Rev. Lett.",
    volume = "137",
    number = "9",
    pages = "091401",
    year = "2026"
}

@article{Foster:2025csl,
    author = "Foster, Joshua W. and Blas, Diego and Bourgoin, Adrien and Hees, Aurelien and Herrero-Valea, M{\'\i}riam and Jenkins, Alexander C. and Xue, Xiao",
    title = "{Prospects for gravitational wave and ultralight dark matter detection with binary resonances beyond the secular approximation}",
    eprint = "2504.16988",
    archivePrefix = "arXiv",
    primaryClass = "gr-qc",
    reportNumber = "FERMILAB-PUB-25-0092-T",
    doi = "10.1103/g2d9-b4s9",
    journal = "Phys. Rev. D",
    volume = "114",
    number = "4",
    pages = "044068",
    year = "2026"
}

@article{Blas:2026xol,
    author = "Blas, Diego and others",
    title = "{GUEST: Gravitational Universe Exploration with Satellite Tracking. A passive satellite laser-ranging mission for the dark gravitational Universe}",
    eprint = "2607.18390",
    archivePrefix = "arXiv",
    primaryClass = "astro-ph.CO",
    year = "2026"
}

@article{Turyshev:2026qus,
    author = "Turyshev, Slava G.",
    title = "{High-Power AM-CW Lunar Laser Ranging as a $\mu$Hz SGWB Detector}",
    eprint = "2605.04110",
    archivePrefix = "arXiv",
    primaryClass = "gr-qc",
    month = "5",
    year = "2026"
}

@article{Blas:2026xws,
    author = "Blas, D. and Foster, J. W. and Gouttenoire, Y. and Iovino, A. J. and Musco, I. and Trifinopoulos, S. and Vanvlasselaer, M.",
    title = "{The Dark Side of the Moon: Listening to Scalar-Induced Gravitational Waves}",
    eprint = "2602.12252",
    archivePrefix = "arXiv",
    primaryClass = "astro-ph.CO",
    reportNumber = "CERN-TH-2026-021",
    doi = "10.1016/j.physletb.2026.140635",
    journal = "Phys. Lett. B",
    volume = "879",
    pages = "140635",
    year = "2026"
}

@article{Murphy:2007ed,
    author = "Murphy, Jr., T. W. and others",
    title = "{APOLLO: The Apache Point Observatory Lunar Laser-ranging Operation. Instrument Description and First Detections}",
    eprint = "0710.0890",
    archivePrefix = "arXiv",
    primaryClass = "astro-ph",
    doi = "10.1086/526428",
    journal = "Publ. Astron. Soc. Pac.",
    volume = "120",
    pages = "20--37",
    year = "2008"
}

@article{Murphy:2013qya,
    author = "Murphy, T. W.",
    title = "{Lunar laser ranging: the millimeter challenge}",
    eprint = "1309.6294",
    archivePrefix = "arXiv",
    primaryClass = "gr-qc",
    doi = "10.1088/0034-4885/76/7/076901",
    journal = "Rept. Prog. Phys.",
    volume = "76",
    pages = "076901",
    year = "2013"
}

@article{Vaskonen:2020lbd,
    author = {Vaskonen, Ville and Veerm{\"a}e, Hardi},
    title = "{Did NANOGrav see a signal from primordial black hole formation?}",
    eprint = "2009.07832",
    archivePrefix = "arXiv",
    primaryClass = "astro-ph.CO",
    doi = "10.1103/PhysRevLett.126.051303",
    journal = "Phys. Rev. Lett.",
    volume = "126",
    number = "5",
    pages = "051303",
    year = "2021"
}

@article{Dandoy:2023jot,
    author = "Dandoy, Virgile and Domcke, Valerie and Rompineve, Fabrizio",
    title = "{Search for scalar induced gravitational waves in the international pulsar timing array data release 2 and NANOgrav 12.5 years datasets}",
    eprint = "2302.07901",
    archivePrefix = "arXiv",
    primaryClass = "astro-ph.CO",
    reportNumber = "CERN-TH-2023-027",
    doi = "10.21468/SciPostPhysCore.6.3.060",
    journal = "SciPost Phys. Core",
    volume = "6",
    pages = "060",
    year = "2023"
}

@article{Vagnozzi:2020gtf,
    author = "Vagnozzi, Sunny",
    title = "{Implications of the NANOGrav results for inflation}",
    eprint = "2009.13432",
    archivePrefix = "arXiv",
    primaryClass = "astro-ph.CO",
    doi = "10.1093/mnrasl/slaa203",
    journal = "Mon. Not. Roy. Astron. Soc.",
    volume = "502",
    number = "1",
    pages = "L11--L15",
    year = "2021"
}

@article{Williams:2004qba,
    author = "Williams, James G. and Turyshev, Slava G. and Boggs, Dale H.",
    title = "{Progress in lunar laser ranging tests of relativistic gravity}",
    eprint = "gr-qc/0411113",
    archivePrefix = "arXiv",
    doi = "10.1103/PhysRevLett.93.261101",
    journal = "Phys. Rev. Lett.",
    volume = "93",
    pages = "261101",
    year = "2004"
}

@article{Williams:2012nc,
    author = "Williams, James G. and Turyshev, Slava G. and Boggs, Dale",
    title = "{Lunar Laser Ranging Tests of the Equivalence Principle}",
    eprint = "1203.2150",
    archivePrefix = "arXiv",
    primaryClass = "gr-qc",
    doi = "10.1088/0264-9381/29/18/184004",
    journal = "Class. Quant. Grav.",
    volume = "29",
    pages = "184004",
    year = "2012"
}

@article{Merkowitz:2010kka,
    author = "Merkowitz, Stephen M.",
    title = "{Tests of Gravity Using Lunar Laser Ranging}",
    doi = "10.12942/lrr-2010-7",
    journal = "Living Rev. Rel.",
    volume = "13",
    pages = "7",
    year = "2010"
}

@article{Hofmann:2018myc,
    author = {Hofmann, F. and M{\"u}ller, J.},
    title = "{Relativistic tests with lunar laser ranging}",
    doi = "10.1088/1361-6382/aa8f7a",
    journal = "Class. Quant. Grav.",
    volume = "35",
    number = "3",
    pages = "035015",
    year = "2018"
}

@article{Biskupek:2020fem,
    author = {Biskupek, Liliane and M{\"u}ller, J{\"u}rgen and Torre, Jean-Marie},
    title = "{Benefit of New High-Precision LLR Data for the Determination of Relativistic Parameters}",
    eprint = "2012.12032",
    archivePrefix = "arXiv",
    primaryClass = "gr-qc",
    doi = "10.3390/universe7020034",
    journal = "Universe",
    volume = "7",
    number = "2",
    pages = "34",
    year = "2021"
}

@article{Viswanathan:2017vob,
    author = "Viswanathan, V. and Fienga, A. and Minazzoli, O. and Bernus, L. and Laskar, J. and Gastineau, M.",
    title = "{The new lunar ephemeris INPOP17a and its application to fundamental physics}",
    eprint = "1710.09167",
    archivePrefix = "arXiv",
    primaryClass = "gr-qc",
    doi = "10.1093/mnras/sty096",
    journal = "Mon. Not. Roy. Astron. Soc.",
    volume = "476",
    number = "2",
    pages = "1877--1888",
    year = "2018"
}

@inproceedings{Currie:2013pfa,
    author = "Currie, Douglas G. and Dell'Agnello, Simone and Delle Monache, Giovanni O. and Behr, Bradford and Williams, James G.",
    title = "{A Lunar Laser Ranging Retroreflector Array for the 21$^{st}$ Century}",
    booktitle = "{Proceedings, 4th International Conference on Particle and Fundamental Physics in Space (SpacePart12)}",
    doi = "10.1016/j.nuclphysbps.2013.09.007",
    journal = "Nucl. Phys. B Proc. Suppl.",
    volume = "243-244",
    pages = "218--228",
    year = "2013"
}

@article{Hogg:1999ad,
    author = "Hogg, David W.",
    title = "{Distance measures in cosmology}",
    eprint = "astro-ph/9905116",
    archivePrefix = "arXiv",
    month = "5",
    year = "1999"
}

@article{Schechter:1976iz,
    author = "Schechter, P.",
    title = "{An analytic expression for the luminosity function for galaxies}",
    doi = "10.1086/154079",
    journal = "Astrophys. J.",
    volume = "203",
    pages = "297--306",
    year = "1976"
}

@article{Conselice:2003,
    author = "Conselice, Christopher J. and Bershady, Matthew A. and Dickinson, Mark and Papovich, Casey",
    title = "{A Direct Measurement of Major Galaxy Mergers at $z \lesssim 3$}",
    eprint = "astro-ph/0306106",
    archivePrefix = "arXiv",
    doi = "10.1086/377318",
    journal = "Astron. J.",
    volume = "126",
    pages = "1183--1207",
    year = "2003"
}

@article{Lotz:2011,
    author = "Lotz, Jennifer M. and Jonsson, Patrik and Cox, Thomas J. and Croton, Darren and Primack, Joel R. and Somerville, Rachel S. and Stewart, Kyle",
    title = "{The Major and Minor Galaxy Merger Rates at $z < 1.5$}",
    eprint = "1108.2508",
    archivePrefix = "arXiv",
    primaryClass = "astro-ph.CO",
    doi = "10.1088/0004-637X/742/2/103",
    journal = "Astrophys. J.",
    volume = "742",
    pages = "103",
    year = "2011"
}

@article{Rodriguez-Gomez:2015,
    author = "Rodriguez-Gomez, Vicente and others",
    title = "{The merger rate of galaxies in the Illustris simulation: a comparison with observations and semi-empirical models}",
    eprint = "1502.01339",
    archivePrefix = "arXiv",
    primaryClass = "astro-ph.GA",
    doi = "10.1093/mnras/stv264",
    journal = "Mon. Not. Roy. Astron. Soc.",
    volume = "449",
    number = "1",
    pages = "49--64",
    year = "2015"
}

@article{Bernardi:2012mm,
    author = "Bernardi, M. and Meert, A. and Vikram, V. and Huertas-Company, M. and Mei, S. and Shankar, F. and Sheth, R. K.",
    title = "{Systematic effects on the size--luminosity relations of early- and late-type galaxies: dependence on model fitting and morphology}",
    eprint = "1211.6122",
    archivePrefix = "arXiv",
    primaryClass = "astro-ph.CO",
    doi = "10.1093/mnras/stu1106",
    journal = "Mon. Not. Roy. Astron. Soc.",
    volume = "443",
    number = "1",
    pages = "874--897",
    year = "2014"
}

@article{Eisenstein:1997ik,
    author = "Eisenstein, Daniel J. and Hu, Wayne",
    title = "{Baryonic features in the matter transfer function}",
    eprint = "astro-ph/9709112",
    archivePrefix = "arXiv",
    doi = "10.1086/305424",
    journal = "Astrophys. J.",
    volume = "496",
    pages = "605--614",
    year = "1998"
}

@article{Press:1973iz,
    author = "Press, William H. and Schechter, Paul",
    title = "{Formation of galaxies and clusters of galaxies by selfsimilar gravitational condensation}",
    doi = "10.1086/152650",
    journal = "Astrophys. J.",
    volume = "187",
    pages = "425--438",
    year = "1974"
}

@article{Bond:1990iw,
    author = "Bond, J. R. and Cole, S. and Efstathiou, G. and Kaiser, Nick",
    title = "{Excursion set mass functions for hierarchical Gaussian fluctuations}",
    reportNumber = "CFPA-TH-90-015",
    doi = "10.1086/170520",
    journal = "Astrophys. J.",
    volume = "379",
    pages = "440",
    year = "1991"
}

@article{Lacey:1993fec,
    author = "Lacey, Cedric G. and Cole, Shaun",
    title = "{Merger rates in hierarchical models of galaxy formation}",
    doi = "10.1093/mnras/262.3.627",
    journal = "Mon. Not. Roy. Astron. Soc.",
    volume = "262",
    number = "3",
    pages = "627--649",
    year = "1993"
}

@article{Sheth:1999mn,
    author = "Sheth, Ravi K. and Tormen, Giuseppe",
    title = "{Large scale bias and the peak background split}",
    eprint = "astro-ph/9901122",
    archivePrefix = "arXiv",
    doi = "10.1046/j.1365-8711.1999.02692.x",
    journal = "Mon. Not. Roy. Astron. Soc.",
    volume = "308",
    pages = "119--126",
    year = "1999"
}

@article{Sheth:1999su,
    author = "Sheth, Ravi K. and Mo, H. J. and Tormen, Giuseppe",
    title = "{Ellipsoidal collapse and an improved model for the number and spatial distribution of dark matter haloes}",
    eprint = "astro-ph/9907024",
    archivePrefix = "arXiv",
    doi = "10.1046/j.1365-8711.2001.04006.x",
    journal = "Mon. Not. Roy. Astron. Soc.",
    volume = "323",
    pages = "1--12",
    year = "2001"
}

@article{Girelli:2020goz,
    author = "Girelli, Giacomo and Pozzetti, Lucia and Bolzonella, Micol and Giocoli, Carlo and Marulli, Federico and Baldi, Marco",
    title = "{The stellar-to-halo mass relation over the past 12 Gyr: I. Standard $\Lambda$CDM model}",
    eprint = "2001.02230",
    archivePrefix = "arXiv",
    primaryClass = "astro-ph.CO",
    doi = "10.1051/0004-6361/201936329",
    journal = "Astron. Astrophys.",
    volume = "634",
    pages = "A135",
    year = "2020"
}

@article{Peters:1963ux,
    author = "Peters, P. C. and Mathews, J.",
    title = "{Gravitational radiation from point masses in a Keplerian orbit}",
    doi = "10.1103/PhysRev.131.435",
    journal = "Phys. Rev.",
    volume = "131",
    pages = "435--440",
    year = "1963"
}

@article{LopezPintado:2009,
    author = "L{\'o}pez-Pintado, Sara and Romo, Juan",
    title = "{On the Concept of Depth for Functional Data}",
    doi = "10.1198/jasa.2009.0108",
    journal = "J. Am. Stat. Assoc.",
    volume = "104",
    number = "486",
    pages = "718--734",
    year = "2009"
}

@article{Sun:2011,
    author = "Sun, Ying and Genton, Marc G.",
    title = "{Functional Boxplots}",
    doi = "10.1198/jcgs.2011.09224",
    journal = "J. Comput. Graph. Stat.",
    volume = "20",
    number = "2",
    pages = "316--334",
    year = "2011"
}

@article{Bonetti:2020jku,
    author = "Bonetti, Matteo and Sesana, Alberto",
    title = "{Gravitational wave background from extreme mass ratio inspirals}",
    eprint = "2007.14403",
    archivePrefix = "arXiv",
    primaryClass = "astro-ph.GA",
    doi = "10.1103/PhysRevD.102.103023",
    journal = "Phys. Rev. D",
    volume = "102",
    number = "10",
    pages = "103023",
    year = "2020"
}

@article{Thrane:2013oya,
    author = "Thrane, Eric and Romano, Joseph D.",
    title = "{Sensitivity curves for searches for gravitational-wave backgrounds}",
    eprint = "1310.5300",
    archivePrefix = "arXiv",
    primaryClass = "astro-ph.IM",
    doi = "10.1103/PhysRevD.88.124032",
    journal = "Phys. Rev. D",
    volume = "88",
    number = "12",
    pages = "124032",
    year = "2013"
}

@article{Schmitz:2020syl,
    author       = "Schmitz, Kai",
    title        = "{New Sensitivity Curves for Gravitational-Wave Signals from Cosmological Phase Transitions}",
    eprint       = "2002.04615",
    archivePrefix= "arXiv",
    primaryClass = "hep-ph",
    doi          = "10.1007/JHEP01(2021)097",
    journal      = "JHEP",
    volume       = "01",
    pages        = "097",
    year         = "2021"
}

@article{Bender:1997hs,
    author = "Bender, P. L. and Hils, D.",
    title = "{Confusion noise level due to galactic and extragalactic binaries}",
    doi = "10.1088/0264-9381/14/6/008",
    journal = "Class. Quant. Grav.",
    volume = "14",
    pages = "1439--1444",
    year = "1997"
}

@article{Timpano:2005gm,
    author = "Timpano, Seth E. and Rubbo, Louis J. and Cornish, Neil J.",
    title = "{Characterizing the galactic gravitational wave background with LISA}",
    eprint = "gr-qc/0504071",
    archivePrefix = "arXiv",
    doi = "10.1103/PhysRevD.73.122001",
    journal = "Phys. Rev. D",
    volume = "73",
    pages = "122001",
    year = "2006"
}

@article{Cornish:2017vip,
    author = "Cornish, Neil and Robson, Travis",
    title = "{Galactic binary science with the new LISA design}",
    booktitle = "{Proceedings, 11th International LISA Symposium}",
    eprint = "1703.09858",
    archivePrefix = "arXiv",
    primaryClass = "astro-ph.IM",
    doi = "10.1088/1742-6596/840/1/012024",
    journal = "J. Phys. Conf. Ser.",
    volume = "840",
    number = "1",
    pages = "012024",
    year = "2017"
}

@book{Poisson_Will_2014,
    place = {Cambridge},
    title = {Gravity: Newtonian, Post-Newtonian, Relativistic},
    publisher = {Cambridge University Press},
    author = {Poisson, Eric and Will, Clifford M.},
    doi = {10.1017/CBO9781139507486},
    year = {2014}
}

@article{Buonanno:2009zt,
    author = "Buonanno, Alessandra and Iyer, Bala and Ochsner, Evan and Pan, Yi and Sathyaprakash, B. S.",
    title = "{Comparison of post-Newtonian templates for compact binary inspiral signals in gravitational-wave detectors}",
    eprint = "0907.0700",
    archivePrefix = "arXiv",
    primaryClass = "gr-qc",
    doi = "10.1103/PhysRevD.80.084043",
    journal = "Phys. Rev. D",
    volume = "80",
    pages = "084043",
    year = "2009"
}

@article{Blanchet:2013haa,
    author = "Blanchet, Luc",
    title = "{Gravitational Radiation from Post-Newtonian Sources and Inspiralling Compact Binaries}",
    eprint = "1310.1528v2",
    archivePrefix = "arXiv",
    primaryClass = "gr-qc",
    doi = "10.12942/lrr-2014-2",
    journal = "Living Rev. Rel.",
    volume = "17",
    pages = "2",
    year = "2014"
}

@article{Husa:2015iqa,
    author = {Husa, Sascha and Khan, Sebastian and Hannam, Mark and P{\"u}rrer, Michael and Ohme, Frank and Jim{\'e}nez Forteza, Xisco and Boh{\'e}, Alejandro},
    title = "{Frequency-domain gravitational waves from nonprecessing black-hole binaries. I. New numerical waveforms and anatomy of the signal}",
    eprint = "1508.07250",
    archivePrefix = "arXiv",
    primaryClass = "gr-qc",
    doi = "10.1103/PhysRevD.93.044006",
    journal = "Phys. Rev. D",
    volume = "93",
    number = "4",
    pages = "044006",
    year = "2016"
}

@article{Khan:2015jqa,
    author = {Khan, Sebastian and Husa, Sascha and Hannam, Mark and Ohme, Frank and P{\"u}rrer, Michael and Jim{\'e}nez Forteza, Xisco and Boh{\'e}, Alejandro},
    title = "{Frequency-domain gravitational waves from nonprecessing black-hole binaries. II. A phenomenological model for the advanced detector era}",
    eprint = "1508.07253",
    archivePrefix = "arXiv",
    primaryClass = "gr-qc",
    doi = "10.1103/PhysRevD.93.044007",
    journal = "Phys. Rev. D",
    volume = "93",
    number = "4",
    pages = "044007",
    year = "2016"
}

@article{Wette:2020air,
    author = "Wette, Karl",
    title = "{SWIGLAL: Python and Octave interfaces to the LALSuite gravitational-wave data analysis libraries}",
    eprint = "2012.09552",
    archivePrefix = "arXiv",
    primaryClass = "astro-ph.IM",
    doi = "10.1016/j.softx.2020.100634",
    journal = "SoftwareX",
    volume = "12",
    pages = "100634",
    year = "2020"
}

@article{Planck:2018vyg,
    author = "Aghanim, N. and others",
    collaboration = "Planck",
    title = "{Planck 2018 results. VI. Cosmological parameters}",
    eprint = "1807.06209",
    archivePrefix = "arXiv",
    primaryClass = "astro-ph.CO",
    doi = "10.1051/0004-6361/201833910",
    journal = "Astron. Astrophys.",
    volume = "641",
    pages = "A6",
    year = "2020",
    note = "[Erratum: Astron.Astrophys. 652, C4 (2021)]"
}

@article{Berti:2005ys,
    author = "Berti, Emanuele and Cardoso, Vitor and Will, Clifford M.",
    title = "{On gravitational-wave spectroscopy of massive black holes with the space interferometer LISA}",
    eprint = "gr-qc/0512160",
    archivePrefix = "arXiv",
    doi = "10.1103/PhysRevD.73.064030",
    journal = "Phys. Rev. D",
    volume = "73",
    pages = "064030",
    year = "2006"
}

@article{Berti:2009kk,
    author = "Berti, Emanuele and Cardoso, Vitor and Starinets, Andrei O.",
    title = "{Quasinormal modes of black holes and black branes}",
    eprint = "0905.2975",
    archivePrefix = "arXiv",
    primaryClass = "gr-qc",
    doi = "10.1088/0264-9381/26/16/163001",
    journal = "Class. Quant. Grav.",
    volume = "26",
    pages = "163001",
    year = "2009"
}

@article{Peters:1964zz,
    author = "Peters, P. C.",
    title = "{Gravitational Radiation and the Motion of Two Point Masses}",
    doi = "10.1103/PhysRev.136.B1224",
    journal = "Phys. Rev.",
    volume = "136",
    pages = "B1224--B1232",
    year = "1964"
}

@article{Bromm:2002hb,
    author = "Bromm, Volker and Loeb, Abraham",
    title = "{Formation of the first supermassive black holes}",
    eprint = "astro-ph/0212400",
    archivePrefix = "arXiv",
    doi = "10.1086/377529",
    journal = "Astrophys. J.",
    volume = "596",
    pages = "34--46",
    year = "2003"
}

@article{LIGOScientific:2016aoc,
    author = "Abbott, B. P. and others",
    collaboration = "LIGO Scientific, Virgo",
    title = "{Observation of Gravitational Waves from a Binary Black Hole Merger}",
    eprint = "1602.03837",
    archivePrefix = "arXiv",
    primaryClass = "gr-qc",
    reportNumber = "LIGO-P150914",
    doi = "10.1103/PhysRevLett.116.061102",
    journal = "Phys. Rev. Lett.",
    volume = "116",
    number = "6",
    pages = "061102",
    year = "2016"
}

@article{KAGRA:2021duu,
    author = "Abbott, R. and others",
    collaboration = "KAGRA, VIRGO, LIGO Scientific",
    title = "{Population of Merging Compact Binaries Inferred Using Gravitational Waves through GWTC-3}",
    eprint = "2111.03634",
    archivePrefix = "arXiv",
    primaryClass = "astro-ph.HE",
    reportNumber = "LIGO-P2100239",
    doi = "10.1103/PhysRevX.13.011048",
    journal = "Phys. Rev. X",
    volume = "13",
    number = "1",
    pages = "011048",
    year = "2023"
}

@article{Hager:1989,
    author = "Hager, William W.",
    title = "{Updating the Inverse of a Matrix}",
    journal = "SIAM Rev.",
    volume = "31",
    number = "2",
    pages = "221--239",
    doi = "10.1137/1031049",
    year = "1989"
}

@article{Raidal:2026yef,
    author = {Raidal, Juhan and Vaskonen, Ville and Urrutia, Juan and Veerm{\"a}e, Hardi},
    title = "{The Loud Tail of the Supermassive Black Hole Binary Population: Multimessenger Candidates and Prospects for SKAO}",
    eprint = "2609.13363",
    archivePrefix = "arXiv",
    primaryClass = "astro-ph.CO",
    month = "9",
    year = "2026"
}

@article{Volonteri:2010wz,
    author = "Volonteri, Marta",
    title = "{Formation of Supermassive Black Holes}",
    eprint = "1003.4404",
    archivePrefix = "arXiv",
    primaryClass = "astro-ph.CO",
    doi = "10.1007/s00159-010-0029-x",
    journal = "Astron. Astrophys. Rev.",
    volume = "18",
    pages = "279--315",
    year = "2010"
}

@article{Becsy:2019dim,
    author = "B{\'e}csy, Bence and Cornish, Neil J.",
    title = "{Joint search for isolated sources and an unresolved confusion background in pulsar timing array data}",
    eprint = "1912.08807",
    archivePrefix = "arXiv",
    primaryClass = "gr-qc",
    doi = "10.1088/1361-6382/ab8bbd",
    journal = "Class. Quant. Grav.",
    volume = "37",
    number = "13",
    pages = "135011",
    year = "2020"
}

@article{Becsy:2025yzj,
    author = "B{\'e}csy, Bence and Cornish, Neil J. and Petrov, Polina and Siemens, Xavier and Taylor, Stephen R. and Vigeland, Sarah J. and Witt, Caitlin A.",
    title = "{Towards robust gravitational wave detections from individual supermassive black hole binaries}",
    eprint = "2502.18114",
    archivePrefix = "arXiv",
    primaryClass = "gr-qc",
    doi = "10.1088/1361-6382/adfd36",
    journal = "Class. Quant. Grav.",
    volume = "42",
    number = "17",
    pages = "175016",
    year = "2025"
}

@article{vanHaasteren:2014qva,
    author = "van Haasteren, Rutger and Vallisneri, Michele",
    title = "{New advances in the Gaussian-process approach to pulsar-timing data analysis}",
    eprint = "1407.1838",
    archivePrefix = "arXiv",
    primaryClass = "gr-qc",
    doi = "10.1103/PhysRevD.90.104012",
    journal = "Phys. Rev. D",
    volume = "90",
    number = "10",
    pages = "104012",
    year = "2014"
}

@article{vanHaasteren:2014faa,
    author = "van Haasteren, Rutger and Vallisneri, Michele",
    title = "{Low-rank approximations for large stationary covariance matrices, as used in the Bayesian and generalized-least-squares analysis of pulsar-timing data}",
    eprint = "1407.6710",
    archivePrefix = "arXiv",
    primaryClass = "astro-ph.IM",
    doi = "10.1093/mnras/stu2157",
    journal = "Mon. Not. Roy. Astron. Soc.",
    volume = "446",
    pages = "1170--1174",
    year = "2015"
}

@article{Gouttenoire:2025jxe,
    author = "Gouttenoire, Yann and Trifinopoulos, Sokratis and Vanvlasselaer, Miguel",
    title = "{Implications for pulsar timing arrays of sub-solar black hole detections: from LVK to Einstein Telescope and Cosmic Explorer}",
    eprint = "2508.19328",
    archivePrefix = "arXiv",
    primaryClass = "astro-ph.CO",
    reportNumber = "CERN-TH-2025-169, MIT-CTP/5904, MITP-25-056",
    doi = "10.1088/1475-7516/2026/02/072",
    journal = "JCAP",
    volume = "02",
    pages = "072",
    year = "2026"
}

@article{Gouttenoire:2023bqy,
    author = "Gouttenoire, Yann",
    title = "{First-Order Phase Transition Interpretation of Pulsar Timing Array Signal Is Consistent with Solar-Mass Black Holes}",
    eprint = "2307.04239",
    archivePrefix = "arXiv",
    primaryClass = "hep-ph",
    doi = "10.1103/PhysRevLett.131.171404",
    journal = "Phys. Rev. Lett.",
    volume = "131",
    number = "17",
    pages = "171404",
    year = "2023"
}

@article{Gouttenoire:2023ftk,
    author = "Gouttenoire, Yann and Vitagliano, Edoardo",
    title = "{Domain wall interpretation of the PTA signal confronting black hole overproduction}",
    eprint = "2306.17841",
    archivePrefix = "arXiv",
    primaryClass = "gr-qc",
    doi = "10.1103/PhysRevD.110.L061306",
    journal = "Phys. Rev. D",
    volume = "110",
    number = "6",
    pages = "L061306",
    year = "2024"
}

@article{Vallisneri:2007ev,
    author = "Vallisneri, Michele",
    title = "{Use and abuse of the Fisher information matrix in the assessment of gravitational-wave parameter-estimation prospects}",
    eprint = "gr-qc/0703086",
    archivePrefix = "arXiv",
    reportNumber = "LIGO-P070009-00-Z",
    doi = "10.1103/PhysRevD.77.042001",
    journal = "Phys. Rev. D",
    volume = "77",
    pages = "042001",
    year = "2008"
}

@book{Last:2017,
    author = "Last, G{\"u}nter and Penrose, Mathew",
    title = "{Lectures on the Poisson Process}",
    series = "Institute of Mathematical Statistics Textbooks",
    volume = "7",
    publisher = "Cambridge University Press",
    address = "Cambridge",
    year = "2017",
    doi = "10.1017/9781316104477"
}

@article{Sobol:1967,
    author = "{Sobol'}, I. M.",
    title = "{On the distribution of points in a cube and the approximate evaluation of integrals}",
    journal = "USSR Comput. Math. Math. Phys.",
    volume = "7",
    number = "4",
    pages = "86--112",
    year = "1967",
    doi = "10.1016/0041-5553(67)90144-9"
}

@article{Shankar:2016yrf,
    author = {Shankar, Francesco and Bernardi, Mariangela and Sheth, Ravi K. and Ferrarese, Laura and Graham, Alister W. and Savorgnan, Giulia and Allevato, Viola and Marconi, Alessandro and L{\"a}sker, Ronald and Lapi, Andrea},
    title = "{Selection bias in dynamically measured supermassive black hole samples: its consequences and the quest for the most fundamental relation}",
    eprint = "1603.01276",
    archivePrefix = "arXiv",
    primaryClass = "astro-ph.GA",
    doi = "10.1093/mnras/stw678",
    journal = "Mon. Not. Roy. Astron. Soc.",
    volume = "460",
    number = "3",
    pages = "3119--3142",
    year = "2016"
}

\end{document}